\documentclass[aps,prx,twocolumn,nofootinbib,tightenlines,superscriptaddress,nopacs,amsmath,amssymb,final,letterpaper]{revtex4-2}

\usepackage[utf8]{inputenc}
\usepackage{calc}
\usepackage{graphicx}
\usepackage{amsmath,amssymb,amsthm}
\usepackage{bm}
\usepackage{color}
\usepackage[dvipsnames]{xcolor}
\usepackage{enumitem}
\usepackage{tikz}
\usepackage{float}
\usepackage[percent]{overpic}

\DeclareMathOperator*{\argmin}{arg\,min}

\def\multiset#1#2{\ensuremath{\left(\kern-.3em\left(\genfrac{}{}{0pt}{}{#1}{#2}\right)\kern-.3em\right)}}
\newcommand{\RMI}{\operatorname{RMI}}

\usepackage{xcolor}
\usepackage{bm}
\DeclareMathOperator{\EX}{\mathbb{E}}

\usepackage[normalem]{ulem}
\newcommand{\rev}[1]{\textcolor{red}{#1}}

\makeatletter
\newcommand{\HideMainTOC}{%
  \begingroup
  \let\l@part\@gobbletwo
  \let\l@section\@gobbletwo
  \let\l@subsection\@gobbletwo
  \let\l@subsubsection\@gobbletwo
  \let\l@paragraph\@gobbletwo
  \let\l@subparagraph\@gobbletwo
}
\newcommand{\ShowSupplementaryTOC}{%
  \endgroup
}
\makeatother

\usepackage[colorlinks=true,linkcolor=blue,urlcolor=blue,citecolor=blue,anchorcolor=blue]{hyperref}

\begin{document}

\title{Network reconstructability from dynamical correlations}

\author{Federico Malizia}
\affiliation{Department of Network and Data Science, Central European University, Vienna, Austria}
\author{Federico Battiston}
\email{fbattiston@luiss.it}
\thanks{These authors jointly supervised this work.}
\affiliation{Center for Networks \& Complexity, Luiss University of Rome, Rome, Italy}
\affiliation{Department of AI, Data and Decision Sciences, Luiss University of Rome, Rome, Italy}
\affiliation{Department of Network and Data Science, Central European University, Vienna, Austria}

\author{Alec Kirkley}
\email{alec.w.kirkley@gmail.com}
\thanks{These authors jointly supervised this work.}
\affiliation{School of Computing and Data Science, University of Hong Kong, Hong Kong SAR, China}

\date{\today}

\begin{abstract}
Interactions among the components of complex systems shape their collective behavior, yet are rarely accessible to direct observation. Whether this interaction structure can be recovered from the dynamics it generates is not fully understood. Here, we develop a minimal information theoretic, dynamics-agnostic theory of network reconstructability from stationary fluctuations. We show that reconstructability is controlled by how correlations generated by the dynamics spread across the network, and by how the inference model distinguishes direct interactions from correlations propagated along indirect paths. This competition predicts both a minimum number of observations needed to recover the network and a maximum beyond which indirect correlations are mistaken for direct interactions. For equilibrium Ising and non-equilibrium susceptible–infected–susceptible dynamics, we derive analytical reconstruction regimes controlled by the physical parameters of each process and confirm them numerically. Extensions to spin dynamics with multiple states and continuous orientations show that the same mechanism persists beyond binary dynamics, while measurement resolution introduces an additional constraint on reconstruction. Our results show how a system’s dynamics limits the recovery of its interactions from pairwise dependence alone.
\end{abstract}
\maketitle
\addtocontents{toc}{\protect\HideMainTOC}
\section{Introduction}
Recovering a latent interaction structure from observations of a system's dynamics is a fundamental inverse problem across the natural and social sciences~\cite{peel2022statistical}, with applications ranging from neuroscience~\cite{kobayashi2019reconstructing} and molecular biology~\cite{kaderali2008inferring} to social systems \cite{eagle2009inferring}. A broad range of approaches has been developed to address this problem that utilize statistical dependencies, Bayesian inference, maximum-entropy models, optimization, and machine learning~\cite{schreiber2000measuring,peixoto2019network,schneidman2006weak,casadiego2017model,kipf2018neural}. Despite their methodological differences, these approaches share the goal of recovering a static interaction network from a finite set of observed dynamics. The central difficulty in recovering this unobserved network structure from dynamics is that statistical dependence among a pair of node time series does not necessarily imply a direct interaction between the two nodes. Since the physical process evolving on a network propagates correlations along paths, this causes nodes that never interact directly to become statistically dependent, such that the same dynamics generates both the information required to identify direct interactions and the indirect correlations that confound their reconstruction. Removing such indirect dependencies has motivated reconstruction heuristics based on the data processing inequality, network deconvolution and global silencing~\cite{margolin2006aracne,feizi2013network,barzel2013network}. Meanwhile, it is also known that simple dependence-based estimators can fail under strong couplings, where correlations decay slowly~\cite{bento2009graphical,anandkumar2012high}. 

Network reconstructability therefore depends on two influencing factors. The first is the statistical information generated by the dynamics, whose strength and spatial distribution are determined by the physical process and its control parameters. The second is the set of assumptions imposed by the inference model, which may enter explicitly through structural priors~\cite{newman2018network,newman2018estimating,peixoto2018reconstructing,peixoto2025network}, or through a parametric model of the dynamics~\cite{nguyen2017inverse,aurell2012inverse,ravikumar2010high}. Structural assumptions may also enter implicitly through the score, threshold, or optimization rule used to select interactions. Statistical learning theory has established sample complexity thresholds for recovering graphical models~\cite{santhanam2012information,tandon2014information}, while statistical physics has identified transitions separating recoverable and non-recoverable regimes in inference problems~\cite{decelle2011asymptotic}. More recently, information-theoretic approaches have formalized reconstruction limits by bounding the amount of structural information that can be recovered from data and by quantifying the reliability of reconstructed networks~\cite{murphy2024duality,murphy2024reconstruction}, showing that some structural information is lost in the observations themselves, regardless of how many there are and what algorithm is used for inference. For example, in Glauber and SIS dynamics, the structural information contained in the observations increases with the number of observations and is maximized near the dynamical transition, showing that critical regimes can be highly informative about the underlying structure~\cite{murphy2024duality}. However, the amount of structural information contained in the observations does not determine whether direct interactions can be distinguished from indirect dependencies generated by the same dynamics. The physical principles governing this distinction, and hence the reconstructability of the underlying interaction structure, remain poorly understood.

Here, using a minimal information theoretic framework for correlation-based network reconstruction, we investigate how the physical properties of the dynamics, observation window, and inference model jointly determine network reconstructability. Within this framework, reconstructability from pairwise dependencies is governed by the distribution of mutual information across graph distances, with direct neighbours recoverable only if they remain distinguishable from the strongest indirect dependencies generated by the same dynamics. In our analytical setting, we use the minimal structural code that fixes only the number of edges and assigns no preference to where the edges are placed, to remove the influence of structural priors on the reconstructability so the effect of the dynamics itself can be isolated. Candidate interactions are then selected for the reconstructed network by balancing the compression gained from empirical dynamical dependencies against this cost. This balance yields a reconstructability criterion in which direct interactions must be informative enough to be selected, while indirect dependencies must remain below the scale at which they would be encoded as spurious edges.

As a consequence, reconstructability can be restricted to a finite sampling window for dynamics-agnostic estimators based on unconditional pairwise dependencies. Too few observations do not resolve direct interactions, while too many observations make indirect dependencies statistically worth encoding as edges. Once the dependence of mutual information on graph distance is known for a given physical process, the criterion predicts how the reconstructability window varies with its dynamical parameters. We derive the windows for equilibrium Ising dynamics and non-equilibrium Susceptible--Infected--Susceptible (SIS) dynamics, and validate the predicted regimes numerically, showing that these different dynamics generate distinct regimes of reconstructability. Finally, we extend the analytical framework beyond binary-state dynamics by deriving reconstruction bounds for Potts and classical Heisenberg dynamics, and show numerically that the same mechanism also persists on heterogeneous networks.

\section{A minimal framework for correlation-based reconstruction}

We consider a dynamical process $\mathcal{D}$ evolving on an undirected network $G=(\mathcal V,\mathcal E)$ with $N=|\mathcal V|$ nodes and $E=|\mathcal E|$ edges. From its stationary regime, we collect $T$ configurations of the node states, arranged in a matrix $\mathbf X\in\{1,\ldots,S\}^{N\times T}$, where continuous variables, when present, are discretized into $S$ unordered symbols. The sequence $\bm x_i=(X_i^{(1)},\ldots,X_i^{(T)})$ records the observed fluctuations of node $i$. The interactions themselves are not observed, and the network $G$ is unknown. Its structure must therefore be inferred from the statistical dependencies among the node states in the collected data $\mathbf X$.

We formulate this inverse problem using the minimum description length principle~\cite{rissanen1978modeling,peixoto2025network}. Each candidate graph $G'=(\mathcal V,\mathcal E')$ is assigned a total description length $\mathcal L(G',\mathbf X) = \mathcal L(\mathbf X\mid G') + \mathcal L(G')$, where $\mathcal L(\mathbf X\mid G')$ is the cost of describing the observations using the candidate graph, while $\mathcal L(G')$ is the cost of describing the graph itself. The reconstructed network is the graph that provides the shortest joint description of data and structure.

The choice of $\mathcal L(\mathbf X\mid G')$ is the modelling step of the reconstruction framework. In a likelihood-based approach, this term is specified by a probabilistic model for the data, conditional on the candidate graph, often through assumptions about the dynamical process or stationary distribution that generated the observations. Here, instead, we make no assumptions on the underlying dynamical process generating $\mathbf X$, beyond stationarity of the observed configurations, and evaluate a candidate graph by the compression it provides for the observed data rather than by its likelihood under a specified dynamical model.

We implement this idea through a minimal correlation-based description of the data in which we retain only empirical one-node and two-node statistics of the observed trajectories and approximate the joint description on a candidate graph using the Bethe form~\cite{mezard2009information}. When the candidate graph is a tree, this coincides exactly with the maximum entropy description consistent with the empirical one-node statistics and the pairwise marginals selected by the candidate graph. (On loopy graphs it is the standard Bethe approximation to this entropy, see Supplementary Section S1.) This gives
\begin{align}
\mathcal L(\mathbf X\mid G')
=
\mathcal L_0(\mathbf X)
-
\sum_{(i,j)\in\mathcal E'}
\operatorname{RMI}(\bm x_i,\bm x_j),
\label{eq:bethe-data-description}
\end{align}
where $\mathcal L_0(\mathbf X)$ is independent of the candidate graph and $\operatorname{RMI}(\bm x_i,\bm x_j)$ is the finite-sample compression gained by encoding the two node trajectories jointly rather than independently~\cite{newman2020improved,kirkley2025transfer}. The explicit combinatorial entropies and derivation of Eq.~\eqref{eq:bethe-data-description} from the Bethe approximation are given in Appendix~\ref{methods:appendixB}. Because the entropy can be decomposed over pairs, every statistically dependent pair contributes independently, whether or not the pair's dependence is already implied by other edges in the candidate graph. This property is shared by reconstruction methods that score pairs by an unconditional pairwise dependence measure, and it results in the upper sampling bound derived below (Supplementary Section S6.1).

\begin{figure*}
    \centering
    \includegraphics[width=\textwidth]{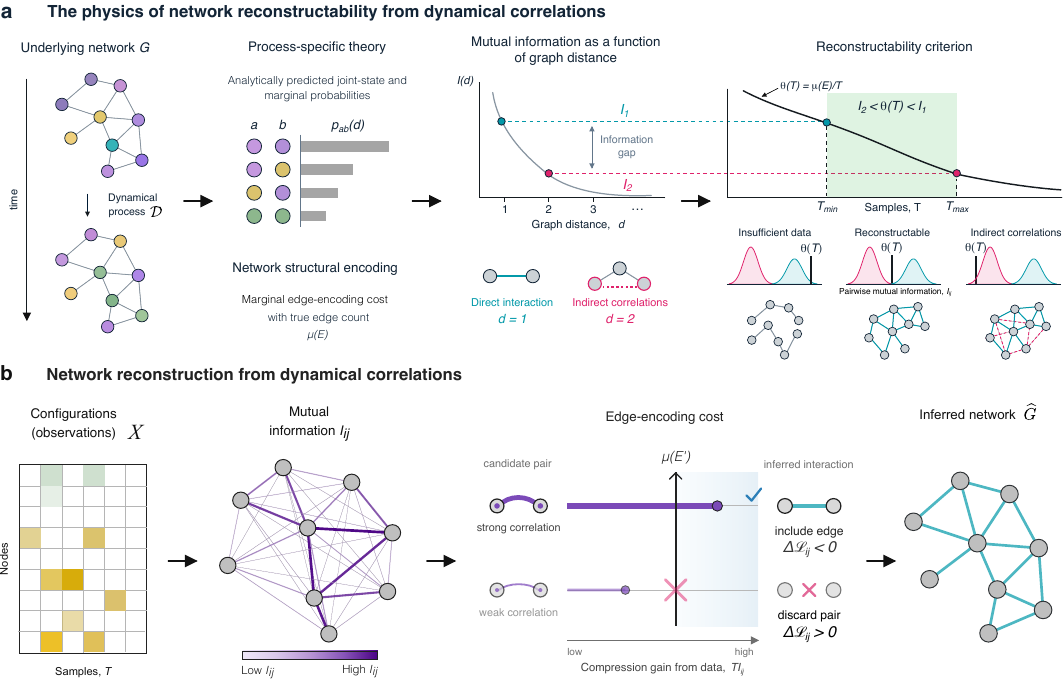}
\caption{\textbf{Network reconstructability from dynamical correlations.}
\textbf{a,} Theoretical construction of the reconstructability criterion. We consider an underlying network $G$ and a dynamical process $\mathcal D$ evolving on it. A process-specific theory predicts the stationary statistics of node states and therefore the pairwise mutual information $I(d)$ associated with pairs at graph distance $d$. Direct interactions carry a characteristic information scale $I_1$, while the closest indirect dependencies, associated with pairs at distance $d=2$, carry a characteristic scale $I_2$. Network reconstructability is governed by the comparison between these dynamical information scales and the resolution scale of the inference model used for reconstruction. In our setting, the relevant scale is $\theta(T)=\mu(E)/T$, where $\mu(E)$ is the marginal cost of encoding an additional edge when $E$ edges are present and $T$ is the number of observations. For reconstruction, the inference resolution must be able to separate direct from indirect dependencies, giving the condition $I_2<\theta(T)<I_1$. If this condition is satisfied, direct interactions are informative enough to be encoded, while indirect dependencies do not carry enough dependence to be selected as edges. This condition defines a finite sampling window in which true interactions are unresolved below $T_{\min}$, while above $T_{\max}$ indirect correlations become statistically worth encoding as spurious edges.
\textbf{b,} Reconstruction procedure from observed dynamical data. From a matrix of observed node configurations $\mathbf X$, we first estimate the empirical mutual information between all node pairs. The inferred network is then obtained by balancing the compression gain provided by each candidate interaction, proportional to $T I_{ij}$ to leading order, against the density-dependent structural cost $\mu(E')$. A pair is included when it decreases the total description length, $\Delta\mathcal L_{ij}=\mu(E')-T I_{ij}<0$, and discarded otherwise. The final output is the graph $\widehat G$ that provides the shortest joint description of the observed dynamics and the interaction structure.}
    \label{fig:fig1}
\end{figure*}

For the structural term $\mathcal L(G')$, we consider a maximum-entropy prior that assigns equal probability to all graphs with the same number of edges, without imposing constraints on degree sequence, communities, or other structural features. Such constraints cause the effective cost of adding an edge to differ across node pairs and depend on specific existing edges, making it difficult to isolate the impact of the dynamics on reconstructability from that of the structural prior. Denoting by $E'=|\mathcal E'|$ the number of edges in the candidate graph and by $\Omega=\binom{N}{2}$ the number of possible node pairs, the corresponding graph description length is
\begin{align}
\mathcal L(G')
=
\log
\binom{\Omega}{E'}.
\label{eq:graph-description-length}
\end{align}
Thus, all graphs $G'$ with the same edge count $E'$ have the same structural cost, allowing the effects of the dynamical correlations to be isolated at each network density. Since the baseline term $\mathcal L_0(\mathbf X)$ in Eq.~\eqref{eq:bethe-data-description} is independent of the candidate graph, the reconstructed network is obtained by minimizing the graph-dependent terms of the total description length,
\begin{align}
\widehat G
=
\argmin_{G'}
\left[
\log\binom{\Omega}{E'}
-
\sum_{(i,j)\in\mathcal E'}
\operatorname{RMI}(\bm x_i,\bm x_j)
\right].
\label{eq:minimal-mdl-solution}
\end{align}
This equation defines a global reconstruction criterion in which, for a fixed number of edges $E'$, the structural cost is constant and the optimal graph is obtained by selecting the $E'$ node pairs with the largest reduced mutual information. The remaining optimization is therefore one-dimensional, as after ordering all candidate pairs by their reduced mutual information, the MDL solution is found by choosing the edge count at which the gain in data compression from the network interactions best compensates for the cost of encoding this structure.

With the structural prior in Eq.~\eqref{eq:graph-description-length}, the marginal cost of adding one interaction is independent of the identity of the candidate pair and depends only on the current number of edges. As shown in Appendix~\ref{methods:appendixD}, for any $(i,j)\notin\mathcal E'$ this cost is
\begin{align}
\mu(E')
=
\log\left(
\frac{\Omega-E'}{E'+1}
\right).
\label{eq:marginal-structural-cost}
\end{align}
Thus, although the reconstructed graph is selected by the global minimization in Eq.~\eqref{eq:minimal-mdl-solution}, the Bethe data description and the flat structural prior enable a local interpretation of whether or not to encode a candidate interaction.

In the large-sample limit and for binary-state dynamics, the reduced mutual information is extensive in the number of observations, $\operatorname{RMI}(\bm x_i,\bm x_j) \approx T I_{ij}$, where $I_{ij}$ is the mutual information per observation (Appendix~\ref{methods:appendixD} and  Supplementary Section~S1.1). In this regime, adding the pair $(i,j)$ to a candidate graph with $E'$ edges changes the description length by
\begin{align}
\Delta \mathcal L_{ij}(E')
=
\mu(E')
-
T I_{ij}.
\label{eq:local-edge-cost-large-sample-main}
\end{align}

The inference model therefore compares an encoding cost ($\mu(E')$) with a compression gain ($T I_{ij}$). A candidate pair is added to the graph when this variation is negative, or equivalently when
\begin{align}
I_{ij}
>
\frac{\mu(E')}{T}.
\label{eq:local-edge-threshold-main}
\end{align}
The ratio $\mu(E')/T$ is the information scale that a dynamical dependence must exceed in order to be encoded as an edge.

Having established a minimal information theoretic framework for reconstructing a graph from dynamical correlations, we now ask which properties of the dynamics determine whether the underlying network can be recovered. We fix the underlying graph $G$ with $E$ edges and consider how the mutual information between pairs of nodes depends on their shortest path distance $d_{ij}$. We denote by $I_1$ the characteristic information scale associated with directly connected pairs, with $d_{ij}=1$, and by $I_2$ the characteristic scale associated with the closest non-adjacent pairs, with $d_{ij}=2$ (Appendix~\ref{methods:appendixE}). More generally, we write $I_d\equiv I(d)$ for the characteristic information at graph distance $d$. While reconstruction uses the density-dependent threshold $\mu(E')/T$, reconstructability of the given graph $G$ depends on the same marginal cost evaluated at the true edge count. We therefore define the corresponding resolution scale as
\begin{align}
\theta(T)
=
\frac{\mu(E)}{T},
\label{eq:reconstructability_threshold}
\end{align}
which quantifies the amount of dynamical information per observation required to resolve an interaction once the graph $G$ has been fixed.

Reconstruction requires direct interactions to be informative enough to overcome the encoding cost, while indirect dependencies must remain below the scale at which they would be selected as edges. When the distance-conditioned information distributions are represented by the characteristic scales $I_1$ and $I_2$, this condition becomes
\begin{align}
I_2
<
\theta(T)
<
I_1.
\label{eq:I1-I2-window-main}
\end{align}
Reconstructability therefore requires the inference resolution to separate the information carried by direct interactions from that generated by indirect paths. Equation~\eqref{eq:I1-I2-window-main} approximates the single-edge stability condition when the
distance-conditioned information distributions are narrowly concentrated
around $I_1$ and $I_2$.

Since $\theta(T)$ decreases monotonically with the number of observations, the two boundaries of the reconstruction window are fixed by $\theta(T_{\min})=I_1$ and $\theta(T_{\max})=I_2$. This gives
\begin{align}
T_{\min}
&=
\frac{\mu(E)}{I_1},
&
T_{\max}
&=
\frac{\mu(E)}{I_2}.
\label{eq:general_sampling_bounds_flat_prior-main}
\end{align}
Equation~\eqref{eq:general_sampling_bounds_flat_prior-main} separates the physical and inferential parts of reconstructability. The information scales $I_1$ and $I_2$ are determined by the dynamics, as they depend on how correlations are generated and propagated through the network. Meanwhile, the structural cost determines the resolution at which these correlations are interpreted as interactions. In finite networks, the information values are distributed around $I_1$ and $I_2$, so the transition in reconstruction accuracy occurs over a finite range of sample sizes around these estimates.

The bounds in Eq.~\eqref{eq:general_sampling_bounds_flat_prior-main} are the leading large-sample form used for binary-state dynamics. In this case, the reduced mutual information satisfies $\operatorname{RMI}_{ij}=T I_{ij}+\mathcal O(\log T)$, and the logarithmic correction does not change the leading sampling scales. For multistate dynamics or continuous-state dynamics after discretization, this finite correction grows with the number of states and cannot be neglected in general. In these cases, the same information cost criterion still applies, but the sampling boundaries are shifted by the finite alphabet term. The corresponding multistate bounds are derived in Supplementary Section~S5.

The reconstruction window depends on the inference model through two properties, made explicit in Supplementary Section~S6.1. The structural prior enters through a finite positive marginal cost $\mu(E)$ that does not depend on $T$, while the dependence score enters through its per-observation density $I_{ij}$, which is positive for any statistically dependent pair (adjacent or not). Any prior depending only on the edge count, combined with a pairwise score extensive in $T$, therefore yields a window of the same form as Eq.~\eqref{eq:general_sampling_bounds_flat_prior-main}. The prior fixes the position of the window through the structural cost, while the dynamics fixes the width of the window through the information gap $\mathcal G=\log(I_1/I_2)$.

For unconditional pairwise scores, preventing indirect dependencies from being
encoded as edges at large $T$ requires a structural cost that grows at least
linearly with the sample size, rather than depending on only the network.
Conditional methods, such as the graphical lasso~\cite{friedman2008sparse} and sparse node-wise regression for neighbourhood selection~\cite{meinshausen2006high,ravikumar2010high}, instead score pairs by partial dependence, allowing the analogue of $I_2$ to vanish, but only when the assumed conditional model is correct (Supplementary Section~S6.1).

Similarly, likelihood-based methods remove the upper reconstructability limit when the assumed model is correctly specified. Under misspecification, however, the maximum-likelihood estimate converges to the closest model in the assumed family~\cite{white1982maximum}, whose couplings between non-adjacent nodes are in general non-zero, allowing an upper limit to potentially reappear. The finite reconstructability window therefore arises from inferring interactions from pairwise dependencies without knowing the process that generates them. Accordingly, the upper sampling bound does not arise for correctly specified methods assuming a particular dynamics~\cite{murphy2024reconstruction,peixoto2025network}.

Figure~\ref{fig:fig1} summarizes the two levels of the framework. Panel \textbf{a} shows the reconstructability criterion obtained after fixing the target graph, where the inference resolution scale must separate direct dependencies from indirect ones. Panel \textbf{b} shows the corresponding reconstruction procedure, where candidate edges are selected by balancing the compression gained from empirical dynamical dependencies against the structural cost of encoding interactions.

Within this minimal framework, analytical reconstructability conditions can be obtained whenever the dynamics predicts the information carried by direct pairs and by their closest indirect competitors. In this case, $I_1$ and $I_2$ directly determine the sampling window through Eq.~\eqref{eq:general_sampling_bounds_flat_prior-main}. Network reconstruction is thus reduced to a physical question of how a dynamical process distributes statistical dependence between true interactions and indirect paths when the structural prior is constant across the network.

In the following, we compute these information scales for two binary-state processes, equilibrium Ising dynamics and non-equilibrium susceptible--infected--susceptible dynamics, and verify the resulting reconstructability predictions numerically.

\section{Equilibrium dynamics: Ising}

We first consider equilibrium dynamics described by the Ising model \cite{ising1925beitrag}, with Hamiltonian $H(\mathbf{s})=-J\sum_{(i,j)\in\mathcal{E}}s_i s_j$, where $s_i=\pm1$ and $J$ is the coupling strength. At inverse temperature $\beta$, the observed configurations are drawn from the equilibrium distribution $P(\mathbf{s})=Z^{-1}e^{-\beta H(\mathbf{s})}$. The system undergoes a transition from a paramagnetic to a ferromagnetic regime, quantified by the magnetization $m=N^{-1}\sum_i s_i$. We estimate the finite-size crossover scale by measuring the reduced magnetic susceptibility $\chi=N\left(\langle m^2\rangle-\langle |m|\rangle^2\right)$, whose peak provides a numerical estimate of $\beta_c$ for each simulated network. The observation matrix $\mathbf X$ is obtained by sampling equilibrium spin configurations from the Boltzmann distribution using single-spin Metropolis--Hastings updates. After discarding an initial thermalization transient, we retain one
configuration every $\tau_{\rm thin}=20$ Monte Carlo sweeps, where one sweep
consists of $N$ attempted single-spin updates.

For the reconstruction problem, the relevant quantities are the information carried by directly interacting spins and by the strongest indirect dependencies. These scales can be computed analytically in the paramagnetic regime on sparse, locally tree-like networks. In this regime, the correlations are weak with leading contributions that are transmitted along the shortest path connecting two nodes. Each interaction in this case contributes a factor $\tanh(\beta J)$, so correlations decay with graph distance $d$ as $C(d)\simeq\tanh^d(\beta J)$. To leading order, the mutual information carried by directly connected pairs and by distance-two pairs is then
\begin{align}
I_1^{(\mathrm{Ising})}
&\simeq
\frac{1}{2}\tanh^2(\beta J),
&
I_2^{(\mathrm{Ising})}
&\simeq
\frac{1}{2}\tanh^4(\beta J).
\label{eq:ising-information-scales-main}
\end{align}
The derivation of these information scales is given in Appendix~\ref{methods:appendixF} and Supplementary Information Secs.~1 and 2. Substituting Eq.~\eqref{eq:ising-information-scales-main} into Eq.~\eqref{eq:general_sampling_bounds_flat_prior-main} then gives the process-specific sampling window
\begin{align}
T_{\min}^{(\mathrm{Ising})}
&\simeq
\frac{2\mu(E)}
{\tanh^2(\beta J)},
&
T_{\max}^{(\mathrm{Ising})}
&\simeq
\frac{2\mu(E)}
{\tanh^4(\beta J)}.
\label{eq:ising-sampling-window-main}
\end{align}
At high temperature, where $\tanh(\beta J)\simeq\beta J$, the number of observations required to resolve direct interactions diverges as $(\beta J)^{-2}$, while indirect dependencies become detectable only on the larger scale $(\beta J)^{-4}$. The different dependence of these two scales on the coupling determines how reconstructability changes with temperature. At weak coupling, direct interactions are difficult to resolve, but indirect correlations are parametrically weaker. As the coupling increases, fewer observations are needed to resolve direct interactions, while indirect correlations become detectable increasingly rapidly. The reconstruction window therefore shifts towards smaller sample sizes and simultaneously narrows.

\begin{figure}
    \centering
    \includegraphics[width=\linewidth]{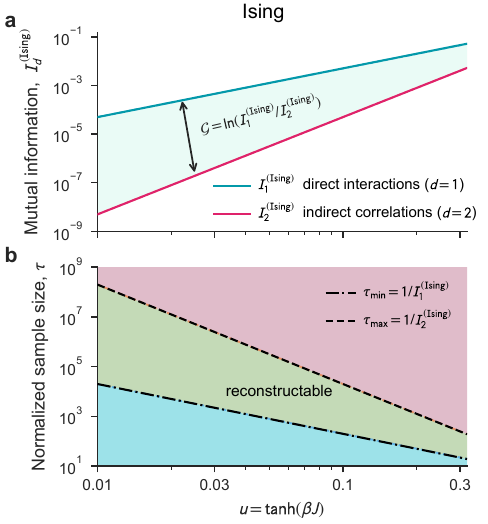}
\caption{\textbf{Analytical reconstruction window for equilibrium Ising dynamics.}
\textbf{a,} In the paramagnetic regime of the Ising model on sparse, locally tree-like networks, the mutual information carried by pairs depends on their graph distance. Direct interactions, at distance $d=1$, carry the information scale $I_1^{(\mathrm{Ising})}$, whereas the strongest indirect dependencies, at distance $d=2$, carry $I_2^{(\mathrm{Ising})}$. Both scales increase with the coupling variable $u=\tanh(\beta J)$, but $I_2$ grows faster relative to $I_1$. The shaded region between the two curves defines the information gap $\mathcal G=\ln\left(I_1^{(\mathrm{Ising})}/I_2^{(\mathrm{Ising})}\right)$ that makes reconstruction possible. The gap decreases as the coupling increases, reflecting the increasing relative strength of indirect correlations.
\textbf{b,} The same information scales determine the structure-normalized sampling window. We use the normalized sample size $\tau=T/\mu(E)$, so that the reconstruction boundaries are $\tau_{\min}=1/I_1^{(\mathrm{Ising})}$ and $\tau_{\max}=1/I_2^{(\mathrm{Ising})}$. This normalization factors out the edge-count contribution of the structural code, leaving the shape of the window determined only by the Ising information scales. Reconstruction is possible only in the finite region between these two curves. Below $\tau_{\min}$, direct interactions are not resolved strongly enough to overcome the encoding cost. Above $\tau_{\max}$, indirect dependencies become statistically worth encoding as edges.}
    \label{fig:fig2}
\end{figure}

Figure~\ref{fig:fig2} shows the analytical prediction in a structure-normalized form through the information scales in Fig.~\ref{fig:fig2}a and the resulting sampling window in Fig.~\ref{fig:fig2}b. We introduce $u=\tanh(\beta J)$ and the normalized sample size $\tau=T/\mu(E)$ for brevity. With this choice, the structural cost fixes only the overall scale of the sample size, while the shape of the reconstruction window is determined by the Ising information scales. The sampling bounds can be written as $\tau_{\min}=1/I_1$ and $\tau_{\max}=1/I_2$. Thus, for small $u$, direct interactions require $\tau_{\min}\sim u^{-2}$ samples to be resolved, whereas indirect dependencies are encoded only at the larger scale $\tau_{\max}\sim u^{-4}$. The logarithmic width of the reconstructability window is therefore $\mathcal G=\log(I_1/I_2)=-2\log u$, and decreases as the coupling increases.

This representation separates the analytical reconstruction mechanism from the network-dependent location of the magnetic transition. The critical point $\beta_c$ depends on the underlying topology~\cite{dorogovtsev2008critical}, whereas Eq.~\eqref{eq:ising-sampling-window-main} describes the paramagnetic regime, $\beta<\beta_c$. Figure~\ref{fig:fig2} should therefore be read as the structure-normalized reconstruction window before the onset of collective order. On locally tree-like networks the paramagnetic regime ends at $u_c=1/(\kappa-1)$, where $\kappa-1=\langle k^2\rangle/\langle k\rangle-1$ is the branching factor (Supplementary Section S2). For the ER networks used below, $u_c\simeq1/6$. The topology therefore determines where the magnetic transition interrupts the weak-correlation regime described by the analytical reconstruction window.

\begin{figure*}
    \centering
    \includegraphics[width=\textwidth]{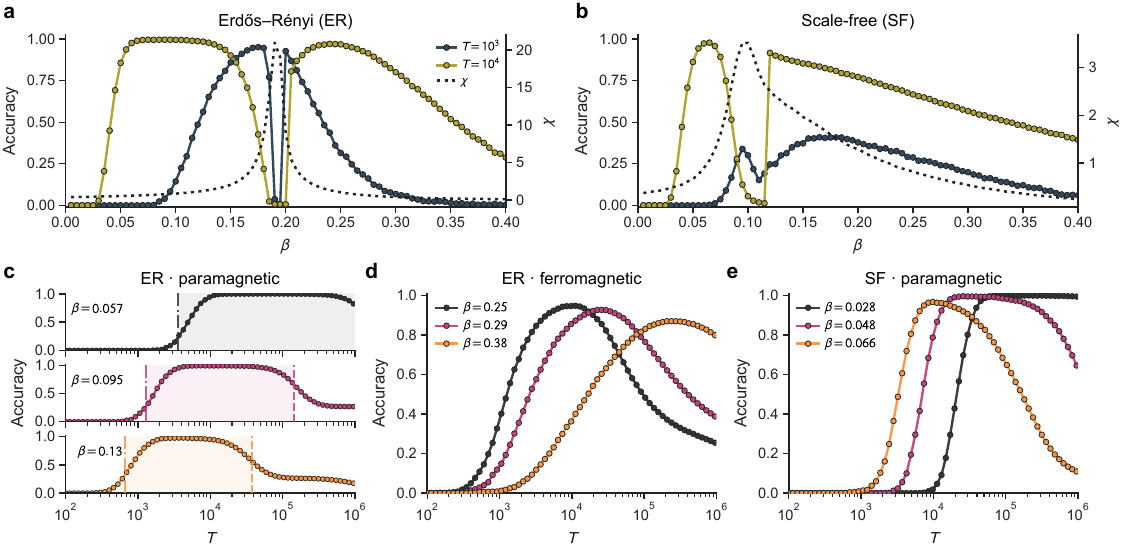}
\caption{\textbf{Dynamical correlations, sampling and topology govern reconstructability in equilibrium Ising dynamics.}
\textbf{a,b,} Reconstruction accuracy as a function of the inverse temperature $\beta$ for Ising dynamics on Erd\H{o}s--R\'enyi (ER; \textbf{a}) and scale-free (SF; \textbf{b}) interaction networks, for sample sizes $T=10^3$ and $T=10^4$. The dotted black curves show the reduced magnetic susceptibility $\chi$, with maxima locating the finite-size critical points, $\beta_c\simeq0.19$ for ER and $\beta_c\simeq0.095$ for SF. At weak coupling, the signal from direct interactions is too small for the available data, whereas near criticality the collective fluctuations amplify indirect dependencies and sharply suppress network reconstruction. These competing factors produce a topology- and sample-dependent range of reconstructable dynamics.
\textbf{c,} Reconstruction accuracy as a function of sample size $T$ in the paramagnetic regime of the ER network, for three values of $\beta$. The dash-dotted and dashed vertical lines represent the analytical bounds $T_{\min}^{(\mathrm{Ising})}$ and $T_{\max}^{(\mathrm{Ising})}$, respectively, while the shaded regions delimit the corresponding reconstruction windows. The numerical results show good agreement with the analytical bounds in Eq.~\eqref{eq:ising-sampling-window-main}, reproducing both the finite reconstruction window and its systematic shift with $\beta$. (For $\beta=0.057$, $T_{\max}^{(\mathrm{Ising})}\simeq10^{6}$ lies outside the edge of the plotted range.)
\textbf{d,} In the ferromagnetic regime of the ER network, where the paramagnetic approximation no longer applies, reconstruction retains a non-monotonic dependence on sample size, with the optimal window shifting towards larger $T$ as $\beta$ increases.
\textbf{e,} The same finite reconstruction window persists in the paramagnetic regime of the SF network. Its robustness to degree heterogeneity shows that the underlying reconstructability mechanism is not restricted to homogeneous random topologies.}
    \label{fig:fig3}
\end{figure*}

We test these predictions numerically on networks with $N=2000$, $\langle k \rangle \approx 6$, and different levels of structural heterogeneity. To this end, we use the model introduced in Ref.~\cite{gomez2006scale}, which generates networks with fixed average degree while tuning the degree heterogeneity from Erd\H{o}s--R\'enyi (ER) to scale-free (SF) topology. In the main text, we focus on these two limiting cases, while in Supplementary Section S4 we report results across the full interpolation between homogeneous and heterogeneous topologies. For each topology, we keep the same network realization across values of $\beta$, so that changes in reconstructability can be attributed to the dynamics rather than to changes in the underlying structure. For every value of $\beta$, we simulate the Ising dynamics with $J=1$, discard the transient, sample stationary configurations, and infer the interaction network using the MDL reconstruction procedure.

We quantify reconstruction performance by comparing the adjacency matrix $A$ of the underlying network with its inferred counterpart $\widehat A$,
\begin{align}
\mathrm{Acc}(A,\widehat A)
=
1-
\frac{
\sum_{i<j}\left|a_{ij}-\widehat a_{ij}\right|
}{
\sum_{i<j}\left(a_{ij}+\widehat a_{ij}\right)
}.
\label{eq:accuracy-main}
\end{align}
This quantity corresponds to the F1 (S{\o}rensen--Dice) score $2\,\mathrm{TP}/(2\,\mathrm{TP}+\mathrm{FP}+\mathrm{FN})$ between the true and inferred edge sets. Since pairs that are absent in both graphs do not contribute, it remains informative for sparse networks, where standard classification accuracy would be dominated by true negatives. Henceforth, we refer to Eq.~\eqref{eq:accuracy-main} simply as the reconstruction accuracy, or Accuracy in the figures.

Figure~\ref{fig:fig3} shows the reconstruction accuracy obtained from stationary Ising fluctuations. Panels \textbf{a} and \textbf{b} report the accuracy as a function of $\beta$ for ER and SF topologies, respectively, for two sample sizes, $T=10^3$ and $T=10^4$. The dotted curve shows the reduced magnetic susceptibility $\chi$, whose peak identifies the finite-size critical point $\beta_c$. The results show that reconstructability is controlled by two competing effects of increasing the coupling. Stronger coupling makes direct interactions easier to resolve, but also strengthens indirect correlations. In the paramagnetic phase, $\beta<\beta_c$, increasing $\beta$ strengthens direct correlations and therefore reduces the number of samples needed to resolve true interactions. This is visible in the ER case, where the $T=10^3$ curve rises as the system approaches $\beta_c$, while the larger $T$ reconstructs the network over a wider range of weak couplings.

Close to $\beta_c$, however, collective fluctuations generate strong dependencies between nodes that are not directly connected. Contributions from longer paths become increasingly important, and the information carried by direct and indirect pairs becomes more difficult to separate. Reconstruction accuracy consequently collapses around the transition. The MDL criterion still applies pair by pair, but the tree-level distance-dependent scales in Eq.~\eqref{eq:ising-information-scales-main} are no longer sufficient. Near the transition, the correlations have contributions from longer paths, whose collective effect grows with the susceptibility and broadens the information distributions of direct and indirect pairs (see Supplementary Section S2.2). The loss of reconstructability near criticality therefore does not result from weak correlations, but instead from collective fluctuations that make the observed correlations less specific to the dynamical interactions.

The same mechanism is observed in the SF topology, but shifted by structural heterogeneity. As expected for heterogeneous networks, the broad degree distribution promotes the magnetic transition, which occurs at smaller $\beta$~\cite{dorogovtsev2008critical}. Consequently, the paramagnetic reconstructable region is displaced towards weaker couplings. Reconstruction nevertheless remains possible, even though the structural prior in Eq.~\eqref{eq:graph-description-length} is uniform over graphs with the same number of edges and therefore does not encode degree heterogeneity. This indicates that the dynamical information carried by direct interactions can be sufficient to recover heterogeneous structure without imposing heterogeneous structure as a prior. Structural heterogeneity nevertheless changes the range of couplings where direct interactions remain distinguishable from indirect correlations generated by the dynamics.

At fixed $T=10^4$, reconstruction also remains substantial in the ferromagnetic regime of the SF network, although the accuracy decreases as $\beta$ increases. This decrease suggests that, deep in the ordered phase, degree heterogeneity continues to shape the residual fluctuations and makes the separation between different classes of interactions progressively harder. In Supplementary Section S4, we analyse this effect by decomposing the reconstruction accuracy in the SF case into hub--hub, hub--non-hub and non-hub--non-hub links.

Figure~\ref{fig:fig3}c tests the predicted sampling window directly in the paramagnetic regime of the ER network. For three values of $\beta<\beta_c$, we plot the reconstruction accuracy as a function of the number of sampled configurations $T$ and compare it with the analytical bounds $T_{\min}^{(\mathrm{Ising})}$ and $T_{\max}^{(\mathrm{Ising})}$ from Eq.~\eqref{eq:ising-sampling-window-main}, shown as vertical dashed and dotted lines. The numerical reconstruction windows are in good agreement with the analytical prediction. As $\beta$ increases, direct correlations become stronger and the window shifts towards smaller sample sizes, reflecting the smaller amount of data needed to resolve true interactions. At the same time, $T_{\max}$ decreases faster than $T_{\min}$, as predicted by their different dependence on $\tanh(\beta J)$, and the reconstruction window narrows. The simulations therefore recover both effects predicted by the analytical information scales.

Figure~\ref{fig:fig3}d shows accuracy as a function of $T$ in the ferromagnetic regime of the ER network, $\beta>\beta_c$. This regime is outside the paramagnetic approximation used to derive Eq.~\eqref{eq:ising-sampling-window-main}, and no analytical bounds are shown. Nevertheless, reconstruction remains possible over a finite range of sample sizes. In contrast to the paramagnetic regime, reconstruction is only partial, and its peak decreases as $\beta$ increases deeper into the ordered phase. The reconstruction window also shifts towards larger $T$, indicating that the residual fluctuations of the ordered state become progressively weaker and less informative about the interaction structure. This loss of reconstructability has a different physical origin from the one observed near the transition. Near criticality, correlations are strong but increasingly collective. Deep in the ordered phase, the residual fluctuations that distinguish individual interactions become weak.

Finally, Fig.~\ref{fig:fig3}e shows the corresponding sampling curves for the SF topology in the paramagnetic regime, $\beta<\beta_c$. Despite the strong degree heterogeneity, the same finite-window phenomenology observed for ER networks persists. Degree heterogeneity leaves the lower edge of the reconstructability window close to the homogeneous prediction, but brings the upper edge of the window well below the homogeneous prediction, consistent with the larger number of node pairs at distance two and the broader distribution of indirect correlations created by hubs. This shows how structural heterogeneity can reduce the range of sample sizes over which direct interactions remain distinguishable from indirect dependencies.
    
\section{Non-equilibrium dynamics: SIS}

We next ask whether the same reconstructability mechanism extends beyond equilibrium dynamics. We consider the susceptible--infected--susceptible (SIS) process, in which each node has a binary state $x_i(t)\in\{0,1\}$ denoting whether it is susceptible or infected. In the model, infected nodes recover independently at rate $\gamma$, while susceptible nodes become infected at rate $\beta_{\mathrm I}$ per infected neighbour. The process has an absorbing disease-free state and, above the epidemic threshold $\lambda_c$, an endemic active regime with persistent fluctuations. The transition is described by the endemic prevalence $\rho^*$, the stationary fraction of infected nodes, which is zero below threshold and positive in the endemic state.

To obtain a closed analytical expression for the mutual information as a function of graph distance, we need a tractable description of the stationary fluctuations generated by the SIS process. To this end, we use a homogeneous pair-based mean-field approximation~\cite{keeling1999effects,kiss2017mathematics}, which tracks the stationary probabilities of nearest-neighbour joint states rather than only single-node infection probabilities. It therefore provides the minimal level of description needed to compute the pairwise dependencies entering the reconstructability criterion. We then supplement the pair description with a path closure to propagate these correlations beyond nearest neighbours (Appendix~\ref{methods:appendixG}). These assumptions enter only the process-specific calculation of the information scales, and are not required by the reconstruction framework itself.

We reduce the parameter space by introducing the rescaled infectivity $\lambda=k\beta_{\mathrm I}/\gamma$, where $k$ is the degree of the homogeneous network. For the ER graph used in the numerical simulations, we use the same definition with $k$ replaced by the average degree $\langle k\rangle$. Within the homogeneous pair-based approximation, the epidemic threshold is $\lambda_c=k/(k-1)$, and the closed form of the endemic prevalence $\rho^*$ is given in Appendix~\ref{methods:appendixG}. Stationary SIS observations carry structural information only in the endemic state, where we retain the leading weak-correlation contribution to the mutual information, as for the Ising case. This gives
\begin{align}
I_1^{(\mathrm{SIS})}
&\simeq
\frac{1}
{2\left[(k-1)\lambda\right]^2},
&
I_2^{(\mathrm{SIS})}
&\simeq
\frac{1}
{2\left[(k-1)\lambda\right]^4}
\label{eq:sis-information-scales-main}
\end{align}
Within this approximation, these scales satisfy $I_1^{(\mathrm{SIS})}>I_2^{(\mathrm{SIS})}>0$ for every finite $\lambda>\lambda_c$. Thus, within the pair-based SIS theory, the information gap between direct interactions and the strongest indirect dependencies does not close in the endemic phase. This differs from the Ising phenomenology near the magnetic transition, where the distance-dependent information scales remain ordered but collective contributions from long paths broaden the information distributions of direct and indirect pairs to create overlap (Supplementary Section S2). In contrast, the homogeneous pair-based SIS approximation does not predict such a broadening. The reconstruction window is therefore analytically non-empty throughout the endemic phase, although the specific boundaries depend on $\lambda$ and on the structural cost. We give detailed derivations in Appendix~\ref{methods:appendixG} and Supplementary Section S2.

Substituting Eq.~\eqref{eq:sis-information-scales-main} into Eq.~\eqref{eq:general_sampling_bounds_flat_prior-main} gives
\begin{align}
T_{\min}^{(\mathrm{SIS})}
&\simeq
2\mu(E)
\left[(k-1)\lambda\right]^2,
\label{eq:sis-Tmin-main}
\\[5pt]
T_{\max}^{(\mathrm{SIS})}
&\simeq
2\mu(E)
\left[(k-1)\lambda\right]^4.
\label{eq:sis-sampling-window-main}
\end{align}
At fixed $T>2\mu(E)$, the same condition can be written as a finite interval of infectivities,
\begin{align}
\frac{1}{k-1}
\left[
\frac{T}{2\mu(E)}
\right]^{1/4}
<
\lambda
<
\frac{1}{k-1}
\left[
\frac{T}{2\mu(E)}
\right]^{1/2},
\label{eq:sis-infectivity-window-main}
\end{align}
restricted to the endemic branch, $\lambda>\lambda_c$.

\begin{figure*}
    \centering
    \includegraphics[width=0.85\linewidth]{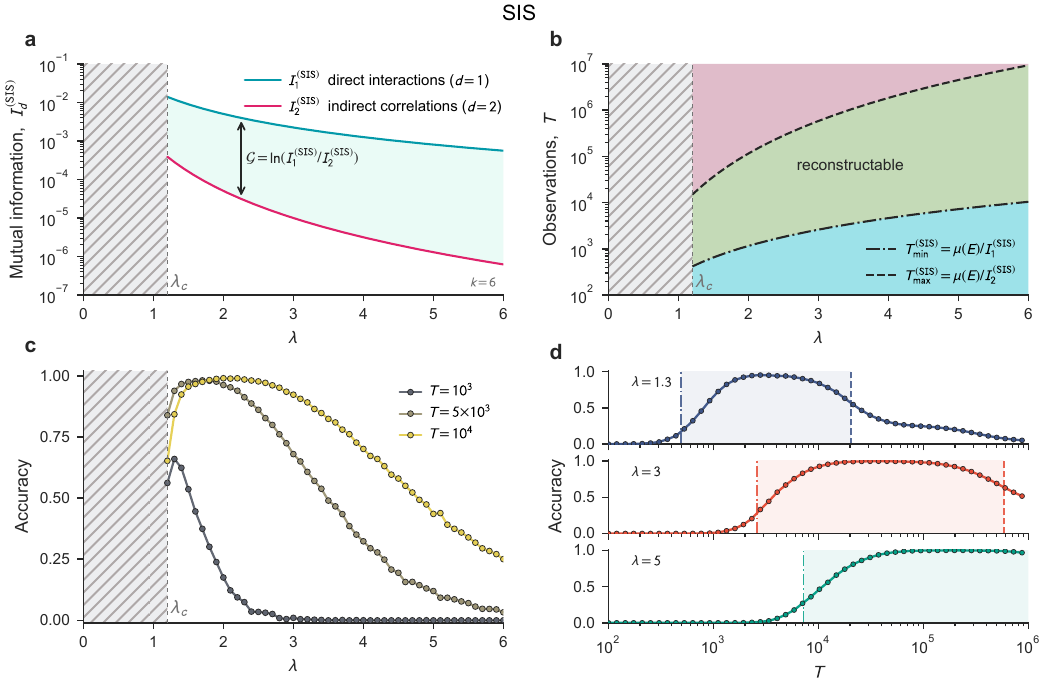}
\caption{\textbf{Reconstructability of non-equilibrium SIS dynamics.}
\textbf{a,} Within the pair-based and weak-correlation approximation, the theory predicts the mutual information carried by direct interactions, $I_1$, and by the closest indirect dependencies, $I_2$, in the endemic state of the susceptible--infected--susceptible process, for $k=6$. The hatched region marks the absorbing phase below the epidemic threshold $\lambda_c$, where information is lost at long time scales due to extinction. Above this threshold, direct interactions remain more informative than indirect paths. Although both information scales decrease as infectivity increases, $I_2$ decreases faster than $I_1$, preserving a finite information gap $\mathcal G=\ln(I_1^{\mathrm{(SIS)}}/I_2^{\mathrm{(SIS)}})$ throughout the endemic phase.
\textbf{b,} The information scales determine the sampling boundaries $T_{\min}^{\mathrm{(SIS)}}=\mu(E)/I_1^{\mathrm{(SIS)}}$ and $T_{\max}^{\mathrm{(SIS)}}=\mu(E)/I_2^{\mathrm{(SIS)}}$ for $k=6$, with $\mu(E)$ evaluated for the graph used in panels c and d. Reconstruction is possible only between these two curves, as below $T_{\min}^{\mathrm{(SIS)}}$, direct interactions are not resolved strongly enough to overcome the encoding cost, while above $T_{\max}^{\mathrm{(SIS)}}$, indirect dependencies become statistically worth encoding as edges. Increasing infectivity shifts the reconstructable window towards larger observation times and broadens its extent.
\textbf{c,} Numerical reconstruction at fixed sample size confirms the predicted finite interval of reconstructability in infectivity, for an Erd\H{o}s\rev{--}R\'enyi graph with $N=2000$ and $\langle k \rangle = 6$. For each value of $T$, accuracy rises after the epidemic threshold, reaches a high-reconstruction regime, and then decreases as the dynamics approaches saturation. Larger sample sizes shift the reconstructable region towards larger $\lambda$, in agreement with the analytical sampling window.
\textbf{d,} At fixed infectivity, reconstruction accuracy as a function of the number of observations exhibits the predicted finite sampling window for the same graph. The vertical dash-dotted lines mark the analytical predictions of $T_{\min}^{\mathrm{(SIS)}}$, while the vertical dashed lines represent $T_{\max}^{\mathrm{(SIS)}}$, for the three values of $\lambda$ (for $\lambda=5$, $T_{\max}^{\mathrm{(SIS)}}$ lies beyond the plotted range). As infectivity increases, the window moves to larger $T$, while the region of high reconstruction accuracy remains bounded by the same information-cost mechanism.}
    \label{fig:fig4}
\end{figure*}

Within the homogeneous pair-based theory, increasing infectivity has two related effects on the stationary correlations. As the process approaches saturation, fluctuations are suppressed and correlations become weaker and shorter-ranged. Correlations propagated along indirect paths are suppressed more rapidly than those across direct interactions, because each additional step along a path introduces another factor $[(k-1)\lambda]^{-1}$. The degree $k$ therefore enters explicitly through the factor $(k-1)\lambda$, setting both the epidemic threshold and the information scales controlling reconstructability.

Figure~\ref{fig:fig4}a shows this analytical behaviour for $k=6$. Direct interactions remain more informative than distance-two dependencies above $\lambda_c$, while the information gap increases with infectivity. The same result determines the sampling window in Fig.~\ref{fig:fig4}b, since $T_{\min}^{(\mathrm{SIS})}\sim[(k-1)\lambda]^2$ and $T_{\max}^{(\mathrm{SIS})}\sim[(k-1)\lambda]^4$. Increasing infectivity therefore makes direct interactions harder to resolve, shifting $T_{\min}^{(\mathrm{SIS})}$ towards larger sample sizes, but suppresses indirect dependencies even more rapidly, so that $T_{\max}^{(\mathrm{SIS})}$ grows faster. Therefore, for every finite $\lambda>\lambda_c$, there exists an observation scale at which the network can be recovered within the present approximation. This does not mean that more observations always improve reconstruction, however, since below $T_{\min}^{(\mathrm{SIS})}$ direct interactions are not resolvable and above $T_{\max}^{(\mathrm{SIS})}$ indirect dependencies become statistically worth encoding as edges.

We test these predictions by simulating the SIS process in the active regime and reconstructing the interaction network from stationary configurations using the same MDL procedure as above. Numerical data are obtained from continuous-time Gillespie simulations~\cite{gillespie1977exact} on the same Erd\H{o}s--R\'enyi (ER) graph used for the Ising analysis, allowing the equilibrium and non-equilibrium dynamics to be compared on a fixed underlying structure. We fix the recovery rate to $\gamma=1$ and vary the infectivity through $\lambda=k\beta_{\mathrm I}/\gamma$. For each value of $\lambda$, we simulate a single stochastic realization of the process, discard the transient, and sample configurations from the stationary active regime at time intervals $\Delta t=1$. We restrict the numerical analysis to $\lambda\geq1.2$, since in the homogeneous pair-based theory used above, the endemic threshold is $\lambda_c=1.2$ for $k=6$. (The ER graph used in the simulations is not perfectly regular, and residual degree heterogeneity can shift the epidemic crossover to smaller infectivities compared with the homogeneous regular prediction~\cite{pastor2015epidemic,moreno2002epidemic}, but close to threshold the finite stochastic SIS process remains strongly affected by the absorbing disease-free state.) For $\lambda$ values close to the endemic transition, at long times, realizations with very small endemic prevalence can go extinct because of demographic fluctuations, and the stationary fluctuations carry little reliable information about the interaction structure. We therefore focus on the active regime above the homogeneous pair-based threshold, where the process sustains persistent fluctuations from which the network can be reconstructed.

Figure~\ref{fig:fig4}c shows the reconstruction accuracy, defined in Eq.~\eqref{eq:accuracy-main}, as a function of infectivity for three fixed sample sizes, $T=10^3$, $5\times10^3$ and $10^4$. For a given $T$, reconstruction is possible only over a finite interval above the epidemic threshold, producing a non-monotonic dependence of accuracy on $\lambda$. Increasing the number of samples shifts this interval towards larger infectivities, in agreement with Eq.~\eqref{eq:sis-infectivity-window-main}.

Figure~\ref{fig:fig4}d shows the complementary test at fixed infectivity, with accuracy plotted as a function of the number of observations for $\lambda=1.3$, $3$ and $5$, with the smallest value chosen to probe the regime close to the epidemic threshold. In all cases, accuracy displays the predicted finite sampling window. The vertical dash-dotted lines mark the analytical estimates of $T_{\min}^{(\mathrm{SIS})}$, while the vertical dashed lines mark $T_{\max}^{(\mathrm{SIS})}$. These boundaries delimit the region in which reconstruction is accurate, confirming the information-cost prediction for the SIS process.

The SIS case therefore shows that finite reconstructability windows are not a peculiarity of equilibrium correlations. They also arise in non-equilibrium stationary states, but their physical origin is different. In the Ising model, critical collective fluctuations can erase the separation between direct and indirect dependencies through correlations along loops that are not captured by the tree-level theory (Supplementary Section S2.2). Within the pair-based SIS description, we show that increasing infectivity instead suppresses stationary fluctuations and shortens their spatial range, while indirect dependencies decay more rapidly than direct ones. The resulting reconstruction window therefore shifts towards larger sample sizes rather than collapsing through collective correlations. Reconstructability is again controlled by the joint action of the dynamics and the inference model, but the shape of the reconstructable regime is set by the physics of the process.

\section{Discussion}

In this paper, we asked when the information generated by a dynamical process is sufficient, under an unconditional pairwise inference model, to separate direct interactions from indirect dependencies. By building the data-description term directly from empirical dynamical correlations, rather than from a process-specific likelihood, we showed that network reconstruction without knowledge of the underlying dynamical model is ultimately a physical question about how dynamics distributes information across its underlying interaction structure. In the minimal framework developed here, this question reduces to an information-cost balance between the mutual information generated across network distances and the structural cost imposed by the inference model. Once the distance dependence of mutual information is known, the criterion becomes process-specific and predicts the sampling window in which direct interactions can be distinguished from indirect dependencies.

This leads to a non-monotonic role of data when we lack knowledge of the underlying dynamics. With too few observations, direct interactions do not carry enough resolved information to overcome their encoding cost. Meanwhile, with too many observations indirect dependencies become accurately estimated and may be encoded as spurious edges. The two processes studied in the main text show that this behaviour is controlled by both correlation strength and by how the dynamics distributes correlations across the interaction structure. For equilibrium Ising dynamics, increasing coupling strengthens and increases the spatial range of correlations until collective fluctuations near the magnetic transition make the correlations increasingly non-specific to individual interactions. The results on heterogeneous networks further show that network structure affects this propagation, with hubs promoting collective correlations and shifting the onset of ordering, reducing the range of observation times over which direct interactions can be distinguished from indirect dependencies. SIS dynamics exhibits a different dependence on its control parameter. Above the epidemic threshold, the pair-based theory predicts that direct correlations remain stronger than indirect ones throughout the endemic regime. Increasing infectivity progressively suppresses both, with indirect correlations decaying more rapidly, and shifts the reconstructability window towards larger observation times. Finite reconstructability windows can therefore arise from different physical mechanisms. Numerical simulations support these predictions and show that the same information-cost mechanism organizes reconstructability across equilibrium and non-equilibrium dynamics, while network heterogeneity modifies the propagation of correlations and hence the resulting reconstruction regime.

The same picture extends beyond binary variables, while revealing additional physical constraints on reconstruction. In the Potts model, increasing the number of spin states changes both the propagation of correlations and the onset of collective ordering. The coupling scale associated with the loss of the symmetric solution increases with the number of spin states, while in our simulations the rise of magnetization and the associated loss of reconstruction accuracy become sharper. The character of the ordering transition can therefore affect how reconstructability is lost. For Heisenberg spins, the continuous orientation of the local variables makes reconstructability additionally depend on the resolution at which the orientations are observed. In this case, finer discretization retains more orientational information, but also requires more observations to distinguish the corresponding pairwise dependencies from statistical fluctuations, such that increasing observational resolution does not necessarily improve reconstruction at fixed sample size. These models show that reconstructability depends not only on the strength and spatial range of correlations, but also on how the physical variables carry these correlations and on their observation resolution.

Because we consider scenarios in which a well-specified model of the dynamics is not defined, our setting differs from standard sample complexity settings, where additional data are typically expected to improve reconstruction once the statistical model is correctly specified~\cite{santhanam2012information,tandon2014information}. Here, additional observations resolve all dependencies generated by the dynamics more accurately, including those propagated indirectly through the network. Our observed reconstruction collapse also does not contradict the growth of structural information with sample size and its maximum near the transition reported in Ref.~\cite{murphy2024duality}. Such information is present in the observations, but unconditional pairwise dependence does not in general identify which interactions generated it.

Our theory was deliberately kept minimal to highlight the role of the dynamical correlations, rather than an informative structural prior or dependence score, in determining reconstructability. We used the Bethe entropy as a maximally uninformative data description given the network structure and pairwise joint distributions over edges, as well as a structural code depending only on the network density, in order to isolate the competition between dynamical information and encoding cost. The results for continuous spins further show that the observation itself can introduce an additional statistical scale through its finite resolution. This also makes future extensions of our framework clear. The flat structural prior can be replaced by priors that encode degree heterogeneity, communities, or other mesoscale constraints~\cite{karrer2011stochastic,peixoto2019network,newman2018network,newman2018estimating}, while the data-description term can be built from conditional, lagged, or higher-order data dependencies~\cite{friedman2008sparse,schreiber2000measuring,kikuchi1951theory}. These modelling choices would modify the information scales entering the criterion, and potentially the resulting reconstructability window, while preserving the underlying competition between statistical evidence and structural cost. However, they would also make isolation of the impact of the dynamics on reconstructability more challenging.

Network reconstructability is therefore a property of the joint system formed by the dynamics, the observation scale, and the inference model. Reconstructability of the same network depends on the process evolving on it, and the same process can produce different reconstructability regimes under different structural assumptions in the inference model. Reconstructability also depends on whether the organization of the correlations across the network preserves the distinction between direct interactions and dependencies propagated through indirect paths, as well as whether the inference model can
recover the underlying interactions from these correlations. Our results therefore identify the physical organization of dynamical correlations as a fundamental constraint for recovering interactions from observations alone.

\section*{Acknowledgments}
F.B. acknowledges support from the Italian Fund for Science (Fondo Italiano per la Scienza, FIS) of the Italian Ministry of University and Research (MUR), FIS 2 call, through the project CODYBE (FIS-2023-02989; CUP B53C25003310001), funded under Decreto Direttoriale No. 1236 of 1 August 2023 and admitted to funding by D.D. Prot. No. I.0018353 of 19 November 2025. F.M. and F.B. acknowledge support from the Austrian Science Fund (FWF) through project 10.55776/PAT1052824.

\section*{Data availability}
No external datasets were used in this study. All data analysed in the manuscript
were generated from numerical simulations.





\appendix
\section{Reconstruction from dynamical correlations}
\label{methods:appendixA}

We consider the setting introduced in the main text, in which a dynamical process evolves
on an undirected network $G=(\mathcal V,\mathcal E)$ with $N=|\mathcal V|$ nodes
and $E=|\mathcal E|$ edges. From its stationary regime we record $T$
configurations of the node states, collected in
$\mathbf X\in\{1,\ldots,S\}^{N\times T}$, where $S$ is the number of states a
node can take. We also denote the sequence of states of node $i$ as
$\bm x_i=(X_i^{(1)},\ldots,X_i^{(T)})$. For the task of reconstruction, the network $G$ is not observed and must be
inferred from the statistical dependencies present in $\mathbf X$. We seek the simplest reconstruction method that uses only these dependencies, without an explicit model of the dynamics and assuming only that the configurations are drawn independently from a
stationary distribution.

The minimum description length (MDL) principle provides a natural formulation
of such a method~\cite{rissanen1978modeling,grunwald2007minimum}. Each candidate
graph $G'=(\mathcal V,\mathcal E')$ is assigned the length of a two-part code,
\begin{align}
\mathcal L(G',\mathbf X)
=
\mathcal L(\mathbf X\mid G')
+
\mathcal L(G'),
\label{eq:total-description-length-methods}
\end{align}
where $\mathcal L(G')$ is the cost of describing the graph and
$\mathcal L(\mathbf X\mid G')$ is the cost of describing the observations given
the graph. The reconstructed graph is the candidate with the shortest total
description. The MDL principle suits the present problem for two reasons: (1) An
edge is included only if the dependence it represents saves more than the edge
costs to encode. (2) The balance between the cost of an edge and the cost of the data given the edge fixes the threshold for including an edge, so that no free parameter (e.g. significance
level) has to be tuned. The same principle has been applied to network
reconstruction with likelihood-based descriptions of the
data~\cite{peixoto2025network}. Here, instead, we build the description of the data from dynamical correlations alone to isolate their effect.

\section{Maximum-entropy description of the data}
\label{methods:appendixB}

The data term $\mathcal L(\mathbf X\mid G')$ determines what the method can learn
from the observations. To keep this term minimal, we consider the description of the data given $G'$ as the maximum entropy
description consistent with the observed one- and two-point marginal distributions of symbols on the nodes and edges respectively~\cite{jaynes1957information}.

Without edges, the only constraints are the one-node marginal symbol counts, and the
maximum entropy description encodes each of these sequences separately. For finite $T$ we
use the corresponding two-part combinatorial code. If $n_s^{(i)}$ is the number
of observations in which node $i$ is in state $s$,
\begin{align}
\mathcal L_0(\mathbf X)
=
\sum_{i=1}^N H(\bm x_i),
\label{eq:independent-description-length-methods}
\end{align}
with
\begin{align}
H(\bm x_i)
=
\log\binom{S+T-1}{T}
+
\log
\frac{T!}{\prod_{s=1}^{S} n_s^{(i)}!}.
\label{eq:single-node-combinatorial-entropy-methods}
\end{align}
The first term encodes the state counts, chosen uniformly among all possible
count vectors, and the second encodes the sequence given those counts. All
description lengths are in natural units.

When $G'$ is a tree, the maximum-entropy distribution with given one-node and two-node marginals takes the Bethe form, and its entropy is the sum of the one-node entropies minus the mutual information of each edge~\cite{mezard2009information}. On graphs with cycles, the Bethe entropy is only an approximation to the joint entropy, but it is nevertheless widely used in practice as it is approximately correct for locally tree-like networks and has a simple analytically tractable form (Supplementary
Section~S1.1). We use the Bethe form because it depends only on one-and two-point information, which is all that is required for pairwise correlations. With the combinatorial code, the description of the data becomes
\begin{align}
\mathcal L(\mathbf X\mid G')
=
\mathcal L_0(\mathbf X)
-
\sum_{(i,j)\in\mathcal E'}
\operatorname{RMI}(\bm x_i,\bm x_j),
\label{eq:conditional-description-length-general}
\end{align}
which is the data description in Eq.~\eqref{eq:bethe-data-description} of the
main text. Here
\begin{align}
\operatorname{RMI}(\bm x_i,\bm x_j)
=
H(\bm x_i)
+
H(\bm x_j)
-
H(\bm x_i,\bm x_j)
\label{eq:rmi-definition-methods}
\end{align}
is the reduction in description length obtained by encoding two sequences
jointly rather than separately, and
\begin{align}
H(\bm x_i,\bm x_j)
=
\log\binom{S^2+T-1}{T}
+
\log
\frac{T!}{\prod_{s,s'=1}^{S} n_{ss'}^{(ij)}!}
\label{eq:pairwise-combinatorial-entropy-methods}
\end{align}
encodes the joint counts directly, without conditioning on the one-node counts. The first term here encodes the joint state counts, which take $S^2$ possible values.

We call $\operatorname{RMI}$ in Eq.~\ref{eq:rmi-definition-methods} the reduced mutual information, following
Ref.~\cite{newman2020improved}, where the same quantity is defined with a slightly different encoding of the joint counts. With the code of
Eq.~\eqref{eq:pairwise-combinatorial-entropy-methods}, the count-encoding terms
contribute
$2\log\binom{S+T-1}{T}-\log\binom{S^2+T-1}{T}$ to every pair, independently of
the data. 

Because the data description is built from pairwise statistics only, each selected
pair contributes its full unconditional dependence, such that on a graph with cycles, the dependence between two non-adjacent nodes that share a neighbour is counted multiple times. This double counting produces the upper limit of the sampling window derived below. Methods that score pairs by conditional rather than unconditional dependence do
not have this limit~\cite{friedman2008sparse,meinshausen2006high}. They remove
indirect dependence, however, only through an assumed model of the conditional structure, such as a Gaussian or Ising form, and the analogue of $I_2$ reappears when this model is misspecified. Networks built by
thresholding unconditional dependence therefore remain widely used, for example in genomics, neuroscience, finance and microbial ecology~\cite{butte2000mutual,zhang2005general,bullmore2009complex,mantegna1999hierarchical,faust2012microbial}, and the reconstructability window derived below applies to any such method whose correlation threshold vanishes as the number of
observations grows (Supplementary Section~S6.1). This includes all significance-based thresholds and any per-edge
penalty that grows more slowly than $\mathcal O(T)$.

\section{Uninformative structural prior}
\label{methods:appendixC}

To separate the effect of the dynamics from the effect of structural assumptions, we
use a prior that carries no information about where edges are placed and
regularizes only their number. We take a uniform prior over the edge count and,
given $E'=|\mathcal E'|$, a uniform prior over all graphs with $E'$ edges. With
$\Omega=\binom{N}{2}$ possible node pairs, this gives
\begin{align}
\mathcal L(G')
=
\log\binom{\Omega}{E'},
\label{eq:graph-description-length-methods}
\end{align}
up to the constant $\log(\Omega+1)$, which does not depend on $G'$. Graphs with
the same number of edges therefore have the same cost regardless of their degree
sequence, community structure or other organization, so that any such structure in the
reconstructed graph is inferred from the
dynamical correlations rather than imposed by the prior. The cost under this prior increases with
$E'$ for $E'<\Omega/2$, which covers the sparse networks studied here.

\section{Marginal compression gain}
\label{methods:appendixD}

Combining Eqs~\eqref{eq:total-description-length-methods},
\eqref{eq:conditional-description-length-general} and
\eqref{eq:graph-description-length-methods} gives
\begin{align}
\mathcal L(G',\mathbf X)
=
\mathcal L_0(\mathbf X)
+
\log\binom{\Omega}{E'}
-
\sum_{(i,j)\in\mathcal E'}
\operatorname{RMI}(\bm x_i,\bm x_j).
\label{eq:minimal-total-description-methods}
\end{align}
Since $\mathcal L_0(\mathbf X)$ does not depend on $G'$, the reconstructed graph
is given by
\begin{align}
\widehat G
=
\argmin_{G'}
\left[
\log\binom{\Omega}{E'}
-
\sum_{(i,j)\in\mathcal E'}
\operatorname{RMI}(\bm x_i,\bm x_j)
\right].
\label{eq:minimal-mdl-solution-methods}
\end{align}

This minimization can be solved exactly as follows. Let
$r_{ij}=\operatorname{RMI}(\bm x_i,\bm x_j)$, and order the $\Omega$ node pairs
so that $r_{(1)}\ge r_{(2)}\ge\cdots\ge r_{(\Omega)}$. For a fixed number of edges
$e$, the MDL-optimal graph contains the $e$ pairs with the largest reduced mutual
information, and its description length is
\begin{align}
\mathcal L_e
=
\log\binom{\Omega}{e}
-
\sum_{m=1}^{e} r_{(m)}.
\label{eq:fixed-edge-description-methods}
\end{align}
Thus, the final reconstructed graph will consist of the $\widehat E$ pairs with the largest
$r_{ij}$, where
\begin{align}
\widehat E
=
\argmin_{0\le e\le\Omega}
\{\mathcal L_e\}.
\label{eq:optimal-edge-count-methods}
\end{align}

Adding a pair $(i,j)$ to a graph with $E'$ edges changes the description length
by
\begin{align}
\Delta \mathcal L_{ij}(E')
=
\mu(E')
-
\operatorname{RMI}(\bm x_i,\bm x_j),
\label{eq:local-edge-cost-methods}
\end{align}
where
\begin{align}
\mu(E')
\equiv
\mathcal L(E'+1)
-
\mathcal L(E')
=
\log\left(
\frac{\Omega-E'}{E'+1}
\right)
\label{eq:marginal-structural-cost-methods}
\end{align}
is the cost of one additional edge. Meanwhile, because the data description length is a sum over edges,
the compression gained by adding $(i,j)$ is just its own $\operatorname{RMI}$, so that the pair
is included in the reconstructed graph when
\begin{align}
\operatorname{RMI}(\bm x_i,\bm x_j)
>
\mu(E').
\label{eq:rmi-edge-condition-methods}
\end{align}

For large $T$, Stirling's approximation gives
\begin{align}
\operatorname{RMI}(\bm x_i,\bm x_j)
=
T I_{ij}
-
\frac{(S-1)^2}{2}\log T
+
\mathcal O(1),
\label{eq:rmi-shannon-limit-methods}
\end{align}
where 
\begin{align}
I_{ij} = \sum_{s,s'}\frac{n_{ss'}^{(ij)}}{T}\log \frac{n_{ss'}^{(ij)}T}{n_{s}^{(i)}n_{s'}^{(j)}}      
\end{align}
is the mutual information per observation between the states of
nodes $i$ and $j$. The first term of the RMI expansion grows linearly with $T$, while the second is the
cost of encoding the joint counts. Keeping only the first term,
Eq.~\eqref{eq:rmi-edge-condition-methods} becomes
\begin{align}
I_{ij}
>
\frac{\mu(E')}{T}.
\label{eq:mi-edge-condition-methods}
\end{align}
The ratio $\mu(E')/T$ is the information per observation that a dependence must
carry to be encoded as an edge when the network has $E'$ edges.

\section{Reconstruction window}

\label{methods:appendixE}

The true network $G$ is recovered exactly if it minimizes
Eq.~\eqref{eq:minimal-mdl-solution-methods}, that is, if
\begin{align}
\sum_{(i,j)\in\mathcal E}r_{ij}
-
\sum_{(i,j)\in\mathcal E'}r_{ij}
>
\log\binom{\Omega}{E}
-
\log\binom{\Omega}{E'}
\label{eq:general-reconstructability-criterion}
\end{align}
for every $G'\neq G$. We can analyse the simpler condition that $G$ be stable when a
single edge is added or removed, which is a necessary condition for exact
recovery, but not sufficient. Since $\mu(E-1)-\mu(E)=\mathcal O(E^{-1})$ (Supplementary
Section~S1.3), Eq.~\eqref{eq:mi-edge-condition-methods} requires
\begin{align}
\max_{(i,j)\notin\mathcal E} I_{ij}
<
\frac{\mu(E)}{T}
<
\min_{(i,j)\in\mathcal E} I_{ij}.
\label{eq:flat-prior-reconstructability-methods}
\end{align}
The right side inequality ensures that every true edge is worth being encoded, while the left
inequality ensures that no non-edge is worth being encoded.

In homogeneous networks the information carried by a pair depends mainly on the
shortest-path distance $d_{ij}$ between its nodes. We define
\begin{align}
I_1
&\equiv
\mathbb \EX[I_{ij}\mid d_{ij}=1],
&
I_2
&\equiv
\mathbb \EX[I_{ij}\mid d_{ij}=2]
\label{eq:I1-I2-methods}
\end{align}
as the typical information carried by direct interactions and by the closest
indirect dependencies, respectively. If the values of $I_{ij}$ at each distance are
concentrated around these means, and $I_{ij}$ decreases with distance, then
pairs at distance two are the strongest non-edges, and
Eq.~\eqref{eq:flat-prior-reconstructability-methods} reduces to
\begin{align}
I_2
<
\frac{\mu(E)}{T}
<
I_1.
\label{eq:I1-I2-window-methods}
\end{align}
Because the threshold $\mu(E)/T$ decreases with $T$, exact reconstruction is
possible only for $T_{\min}<T<T_{\max}$, with
\begin{align}
T_{\min}
&=
\frac{\mu(E)}{I_1},
&
T_{\max}
&=
\frac{\mu(E)}{I_2}.
\label{eq:general_sampling_bounds_flat_prior-methods}
\end{align}
Below $T_{\min}$, direct interactions do not carry enough information to be worth their encoding cost, while above $T_{\max}$, the threshold has fallen below $I_2$ and
dependencies between nodes that share a neighbour are encoded as edges. This is a consequence of the overcounting described above, since the score $I_2>0$ is applied to pairs at distance two regardless of other paths that exist between them, while the threshold $\mu(E)/T$ vanishes as $T$ grows. In Eq.~\ref{eq:general_sampling_bounds_flat_prior-methods}, the structural prior
fixes the position of the window through $\mu(E)$, while the dynamics fix the width as
$\log(T_{\max}/T_{\min})=\log(I_1/I_2)$. While these bounds keep only the leading term of
Eq.~\eqref{eq:rmi-shannon-limit-methods}, retaining the logarithmic term gives the
condition $T I-\tfrac{(S-1)^2}{2}\log T=\mu(E)$ solved in
Supplementary Section~S5.1. The correction is small for
$\tfrac{(S-1)^2}{2}\log T\ll\mu(E)$, while for multistate variables or continuous
variables after discretization, the correction grows as $\mathcal O(S^2)$ and cannot be
neglected (Supplementary Section~S5).

\section{Information scales for equilibrium Ising dynamics}

\label{methods:appendixF}

We derive the Ising information scales used in the main text by separating two
steps. First, for any pair of binary spins, the mutual information is fixed by
their one-spin moments and by their connected correlation. Second, in the
paramagnetic regime of a sparse, locally tree-like network, this correlation has
a closed form as a function of graph distance.

For two spins $s_i,s_j\in\{-1,+1\}$, let
$m_i=\langle s_i\rangle$, $m_j=\langle s_j\rangle$, and
$c_{ij}=\langle s_i s_j\rangle-m_i m_j$. The four joint probabilities are then
determined by these moments as
\begin{align}
p_{ab}^{(ij)}
=
\frac{1}{4}
\left[
1
+
a m_i
+
b m_j
+
ab\left(m_i m_j+c_{ij}\right)
\right]
,
\label{eq:ising-pair-distribution-methods}
\end{align}
where $a,b\in\{-1,+1\}$.
Therefore the pairwise mutual information can be written exactly as
\begin{align}
I_{ij}
=
\sum_{a,b=\pm1}
p_{ab}^{(ij)}
\log
\frac{
p_{ab}^{(ij)}
}{
p_a^{(i)}p_b^{(j)}
},
\label{eq:ising-exact-mi-methods}
\end{align}
with marginals $p_a^{(i)}=(1+a m_i)/2$ and
$p_b^{(j)}=(1+b m_j)/2$. This expression is valid on both sides of the magnetic
transition, provided that the corresponding one- and two-spin moments are known.

The closed analytical prediction used in the main text requires an additional
paramagnetic approximation. For sparse, locally tree-like networks and
$\beta<\beta_c$, the magnetization vanishes in the thermodynamic limit,
$m_i\simeq0$, and the leading contribution to the correlation between two spins
is transmitted along the shortest path connecting them~\cite{dembo2010ising,mezard2009information} (Supplementary Section~S2.1).
Along a single edge, the zero-field Ising interaction transmits a factor
$\tanh(\beta J)$, and along a path of length $d$, these factors multiply. Therefore,
for two nodes at shortest-path distance $d_{ij}=d$,
\begin{align}
C(d)
\equiv
\langle s_i s_j\rangle
\simeq
\left[\tanh(\beta J)\right]^d.
\label{eq:ising-path-correlation-methods}
\end{align}
Equivalently, the correlation decays exponentially with graph distance,
\begin{align}
C(d)
=
e^{-d/\xi},
\qquad
\xi
=
\frac{1}{\left|\log\tanh(\beta J)\right|}.
\label{eq:ising-correlation-length-methods}
\end{align}

Under $m_i=m_j=0$, the joint distribution depends only on $C(d)$, and
Eq.~\eqref{eq:ising-exact-mi-methods} reduces to
\begin{equation}
\begin{array}{ll}
I(d)
=&
\dfrac{1+C(d)}{2}\log\left[1+C(d)\right] \\[7pt]
&+
\dfrac{1-C(d)}{2}\log\left[1-C(d)\right].
\end{array}
\label{eq:ising-distance-mi-methods}
\end{equation}
Since $I(d)$ is monotone in $|C(d)|$, directly connected pairs carry the
distance-one information, while the strongest non-edge competitors are
distance-two pairs. Evaluating Eq.~\eqref{eq:ising-distance-mi-methods} at
$d=1$ and $d=2$ gives the information scales reported in
Eq.~\eqref{eq:ising-information-scales-main}.

In the weak correlation regime, Eq.~\eqref{eq:ising-distance-mi-methods}
becomes $I(d)=C(d)^2/2+\mathcal O(C(d)^4)$. Thus mutual information decays
twice as fast as spin correlations as a function of graph distance. Substituting the information scales at distances $d=1,2$ into the general MDL sampling
window gives Eq.~\eqref{eq:ising-sampling-window-main}. The full derivation,
including the finite sample limit and the correlation length
form of the reconstruction condition, is reported in Supplementary Secs.~1 and 2. Meanwhile, in Supplementary Section S3, we compare the analytical predictions for $C(d)$ and $I(d)$ from Eqs.~\eqref{eq:ising-path-correlation-methods} and \eqref{eq:ising-distance-mi-methods} with the corresponding empirical estimates measured from simulated trajectories.

The restriction to the paramagnetic phase is essential for the closed distance-dependent expression in Eq.~\eqref{eq:ising-path-correlation-methods}. In the ferromagnetic phase, the zero-field paramagnetic expression is no longer the relevant description of connected correlations, and the ordered state is controlled by symmetry-broken cavity fields, or by a mixture of the two magnetized phases in finite systems. Thus, in this state the correlations cannot generally be reduced to a single distance-dependent function of the shortest-path length~\cite{montanari2012weak}. The reconstructability criterion still applies in this regime, but the sampling window cannot generally be written as a closed function of
$\beta J$ alone.

\section{Information scales for non-equilibrium SIS dynamics}
\label{methods:appendixG}

We derive the SIS information scales used in the main text in two steps. First, we obtain a closed description of the stationary endemic fluctuations through a
homogeneous pair-based mean-field approximation \cite{kiss2017mathematics,keeling1999effects}. Second, we use a path closure
to propagate these correlations across graph distance and convert them into mutual information.

We consider a homogeneous network of degree $k$ and binary variables
$x_i\in\{0,1\}$, where $x_i=1$ denotes an infected node. Infected nodes recover at rate $\gamma$, while susceptible nodes are infected at rate $\beta_{\mathrm I}$ per infected neighbour. We use the rescaled infectivity
$\lambda=k\beta_{\mathrm I}/\gamma$ as the control parameter of the model. Denoting by
$\rho^*=\langle x_i\rangle$ the stationary prevalence and by $p_{\mathrm{SI}}$ the
probability of an oriented susceptible--infected nearest-neighbour pair, the
one-node stationary balance condition gives
\begin{align}
0
=
-\gamma \rho
+
\beta_{\mathrm I} k p_{\mathrm{SI}}.
\label{eq:sis-node-balance-methods}
\end{align}
Meanwhile, the pair equation is closed by the standard homogeneous pair approximation,
which writes the probability of an $I$--$S$--$I$ triple as
$p_{\mathrm{ISI}}\simeq p_{\mathrm{SI}}^2/(1-\rho)$. Solving the stationary pair equations gives
the epidemic threshold and endemic prevalence
\begin{align}
\lambda_c
=
\frac{k}{k-1},
\qquad
\rho^*
=
\frac{(k-1)\lambda-k}
{(k-1)\lambda-1}.
\label{eq:sis-endemic-state-methods}
\end{align}
Thus, $\rho^*=0$ below the threshold $\lambda_c$, while $\rho^*>0$ for
$\lambda>\lambda_c$. On finite networks, the endemic ($\lambda>\lambda_c$) stationary state should be
interpreted as the persistent active regime conditioned on non-extinction, while the
absorbing fully susceptible state ($\lambda<\lambda_c$) contains no fluctuations and therefore no
structural information can be extracted from stationary SIS observations below the
threshold.

The same stationary solution fixes the nearest-neighbour pair probabilities. In
particular,
\begin{align}
p_{\mathrm{SI}}
=
\frac{\rho^*}{\lambda},
\qquad
p_{\mathrm{II}}
=
\rho^*
\left(
1-\frac{1}{\lambda}
\right).
\label{eq:sis-stationary-pairs-methods}
\end{align}
To separate dependence between nodes from the trivial effect of the
endemic prevalence, we use the Pearson connected correlation of the binary
states. For homogeneous stationary SIS dynamics,
$\langle x_i\rangle=\rho^*$ and
$\operatorname{Var}(x_i)=\rho^*(1-\rho^*)$, so that for pairs at graph distance
$d$ we define
\begin{align}
C(d)
=
\frac{
\langle x_i x_j\rangle-(\rho^*)^2
}{
\rho^*(1-\rho^*)
}.
\label{eq:sis-normalized-correlation-methods}
\end{align}

Since $x_i\in\{0,1\}$, we have $\langle x_i x_j\rangle = p_{\mathrm{II}}$ for
neighbouring nodes and $\langle x_i^2\rangle = \langle x_i\rangle = \rho^*$. Thus, using Eq.~\eqref{eq:sis-stationary-pairs-methods} and the endemic prevalence,
the covariance of two neighbouring nodes and the variance of a single node are
\begin{align}
\langle x_i x_j\rangle - (\rho^*)^2
&=
p_{\mathrm{II}} - (\rho^*)^2
=
\frac{\rho^*(1-\rho^*)}{(k-1)\lambda},
\\
\langle x_i^2\rangle - \langle x_i\rangle^2
&=
\rho^*(1-\rho^*),
\end{align}
so that the nearest-neighbour correlation is
\begin{align}
C(1)
=
\frac{1}{(k-1)\lambda}.
\label{eq:sis-nearest-correlation-methods}
\end{align}

To extend this result beyond nearest neighbours, we can use a path closure approximation on
locally tree-like networks. Along a shortest path, the state dependence is propagated by the same stationary two-state transition kernel at each step. (Equivalently, normalized correlations multiply along the path.) This closure treats the states along the path as a Markov chain, so it is an approximation for SIS stationary states, whose correlations do not necessarily factorize exactly along shortest paths (Supplementary Section S2.3). For two nodes at shortest path distance $d_{ij}=d$, the closure approximation gives
\begin{align}
C(d)
\simeq
\left[C(1)\right]^d
=
\left[(k-1)\lambda\right]^{-d},
\label{eq:sis-path-correlation-methods}
\end{align}
with a corresponding correlation length of
\begin{align}
C(d)
=
e^{-d/\xi_{\mathrm{SIS}}},
\qquad
\xi_{\mathrm{SIS}}
=
\frac{1}{\log[(k-1)\lambda]}.
\label{eq:sis-correlation-length-methods}
\end{align}
Within this description, $\xi_{\mathrm{SIS}}$ remains finite at the epidemic threshold, where
$\xi_{\mathrm{SIS}}(\lambda_c)=1/\log k$, and decreases as $\lambda$ increases. The relevant difference here from the Ising case is therefore the absence, within the homogeneous pair/path SIS theory, of the critical broadening that makes the direct and indirect information distributions overlap near the Ising transition (Supplementary Section S2.2).

The mutual information between two binary SIS variables at fixed prevalence can be written as a function of the normalized correlation $C$. The joint probabilities are
\begin{align}
p_{11}
&=
(\rho^*)^2+\rho^*(1-\rho^*)C, 
\nonumber\\[5pt]
p_{10}
&=
p_{01}
=
\rho^*(1-\rho^*)(1-C),
\nonumber\\[5pt]
p_{00}
&=
(1-\rho^*)^2+\rho^*(1-\rho^*)C.
\label{eq:sis-binary-joint-methods}
\end{align}
For $C = C(1)$, these are the pair probabilities $p_{\mathrm{II}}$,
$p_{\mathrm{SI}}$ and $p_{\mathrm{SS}}$ of
Eq.~\eqref{eq:sis-stationary-pairs-methods} respectively. The mutual information of two nodes at distance $d$ is then
\begin{align}
I(\rho^*,C)
&=
\sum_{a,b\in\{0,1\}}
p_{ab}\log\frac{p_{ab}}{p_a\,p_b}
\nonumber\\
&=
p_{11}\log\!\left[1+\frac{1-\rho^*}{\rho^*}\,C\right]
+
2p_{10}\log(1-C) \nonumber\\
&+
p_{00}\log\!\left[1+\frac{\rho^*}{1-\rho^*}\,C\right],
\label{eq:sis-mi-methods}
\end{align}
with $p_1=\rho^*$, $p_0=1-\rho^*$ and $C=C(d)$.

When $C(d)$ is small compared with $\rho^*/(1-\rho^*)$ and $(1-\rho^*)/\rho^*$,
Eq.~\eqref{eq:sis-mi-methods} can be expanded as
$I(d)=C(d)^2/2+\mathcal O(C(d)^3)$. Combined with
Eq.~\eqref{eq:sis-path-correlation-methods}, this gives the information scales in
Eq.~\eqref{eq:sis-information-scales-main}, and substitution into
Eq.~\eqref{eq:general_sampling_bounds_flat_prior-methods} gives the sampling
bounds in Eqs~\eqref{eq:sis-Tmin-main} and \eqref{eq:sis-sampling-window-main}
and the infectivity interval in Eq.~\eqref{eq:sis-infectivity-window-main}. The
expansion fails close to the epidemic threshold, where $\rho^*\to0$ while
$C(1)\to1/k$, so there the exact expression in Eq.~\eqref{eq:sis-mi-methods} must
be used.

The ordering of the two information scales does not depend on the expansion, since for every $\lambda>\lambda_c$, Eq.~\eqref{eq:sis-path-correlation-methods} gives
$0<C(2)<C(1)<1$, and as the mutual information of two binary variables at fixed prevalence increases with their correlation, it follows that $I_1^{(\mathrm{SIS})}>I_2^{(\mathrm{SIS})}>0$ throughout the endemic phase. Thus, within this approximation, the gap between the direct and indirect information never
closes.

Supplementary Section~S3 compares the predicted $C(d)$ and $I(d)$ with estimates from simulated trajectories. The derivation of the stationary pair solution, the path closure and the large-$T$ limit of the code length are given in Supplementary Sections~S1 and~S2.

\clearpage
\onecolumngrid

\renewcommand{\figurename}{Supplementary Figure}
\renewcommand{\tablename}{Supplementary Table}

\makeatletter
\def\@hangfrom@section#1#2#3{%
  \@hangfrom{#1#2}%
  \MakeTextUppercase{#3}%
}
\def\@sectioncntformat#1{%
  \csname the#1\endcsname.\quad
}
\makeatother

\setcounter{section}{0}
\renewcommand{\thesection}{S\arabic{section}}
\setcounter{subsection}{0}
\renewcommand{\thesubsection}{S\arabic{section}.\arabic{subsection}}

\setcounter{tocdepth}{2}
\renewcommand{\tocname}{Supplementary Information contents}

\renewcommand{\figurename}{Supplementary Figure}
\renewcommand{\tablename}{Supplementary Table}

\setcounter{secnumdepth}{2}
\setcounter{page}{1}

\setcounter{section}{0}
\renewcommand{\thesection}{S\arabic{section}}

\setcounter{subsection}{0}
\renewcommand{\thesubsection}{\thesection.\arabic{subsection}}

\counterwithout{equation}{section}

\setcounter{equation}{0}
\renewcommand{\theequation}{S\arabic{equation}}

\renewcommand{\theHequation}{SI.\arabic{equation}}

\makeatletter
\renewcommand{\p@subsection}{}
\renewcommand{\p@subsubsection}{}
\makeatother

\begin{center}
  \textbf{\large Supplementary Information for: \\ \vspace{0.25cm}
Network reconstructability from dynamical correlations \vspace{0.25cm}} \\[.2cm]


  Federico Malizia,$^1$  Federico Battiston,$^{2,3,1,*}$ and Alec Kirkley$^{4,*}$ \\ [.1cm]
  {\itshape ${}^1$ Department of Network and Data Science, Central European University, Vienna, Austria\\
            ${}^2$ Center for Networks \& Complexity, Luiss University of Rome, Rome, Italy\\
            ${}^3$ Department of AI, Data and Decision Sciences, Luiss University of Rome, Rome, Italy\\
            ${}^4$ School of Computing and Data Science, University of Hong Kong, Hong Kong SAR, China \\
            }
\end{center}

\makeatletter
\def\@thefnmark{*}
\@footnotetext{These authors jointly supervised this work.}
\makeatother

\onecolumngrid

\addtocontents{toc}{\protect\ShowSupplementaryTOC}

\phantomsection
\pdfbookmark[1]{Supplementary Information contents}{si-toc}
\tableofcontents
\clearpage

\section{Reconstruction from dynamical correlations}
\label{app:information-cost-framework}

\subsection{Bethe data description and reduced mutual information}
\label{app:bethe}

The data description length used for reconstruction does not assume a parametric model of the dynamics, but instead specifies which empirical statistics of the observations are
preserved, following the maximum entropy and minimum description length
principles~\cite{jaynes1957information,rissanen1978modeling,grunwald2007minimum}. We first recall the form of the maximum entropy distribution with prescribed
marginals of single nodes and of pairs~\cite{wainwright2008graphical,mezard2009information}.
For a single configuration $\bm s=(s_1,\ldots,s_N)$, let $p_i$ be the marginal
distribution of node $i$ and $p_{ij}$ the marginal distribution of the pair
$(i,j)$. When $G'$ is a tree, the distribution with these marginals and maximal
entropy factorizes as
\begin{align}
P(\bm s\mid G')
=
\prod_{i\in\mathcal V} p_i(s_i)
\prod_{(i,j)\in\mathcal E'}
\frac{p_{ij}(s_i,s_j)}
{p_i(s_i)\,p_j(s_j)}.
\label{eq:tree-bethe-factorization-sm}
\end{align}
The entropy of Eq.~\eqref{eq:tree-bethe-factorization-sm}, $H_{\mathrm B}(G')$, can then be computed as the expectation of
$-\log P(\bm s\mid G')$. Each factor depends on one or two nodes only, so the
expectation of each logarithm is taken with the corresponding marginal such that
\begin{align}
H_{\mathrm B}(G')
=
\sum_{i\in\mathcal V} H[p_i]
-
\sum_{(i,j)\in\mathcal E'}
\left(
H[p_i]+H[p_j]-H[p_{ij}]
\right).
\label{eq:bethe-entropy-step-sm}
\end{align}
The term in parentheses is the mutual information $I[p_{ij}]$ of the pair
distribution, so that
\begin{align}
H_{\mathrm B}(G')
=
\sum_{i\in\mathcal V} H[p_i]
-
\sum_{(i,j)\in\mathcal E'} I[p_{ij}].
\label{eq:bethe-entropy-sm}
\end{align}
Equation~\eqref{eq:bethe-entropy-sm} is exact on trees, while on graphs with cycles
the same expression is the Bethe
approximation~\cite{bethe1935statistical,kikuchi1951theory,yedidia2005constructing,mezard2009information},
which neglects the correlations carried by cycles and is accurate on sparse,
locally tree-like networks~\cite{dembo2010ising}.

The finite sample version of Eq.~\eqref{eq:bethe-entropy-sm} replaces each
entropy of a distribution with the combinatorial description length of the
corresponding observed sequences. The entropy $H[p_i]$ of a single node becomes
$H(\bm x_i)$ of Eq.~\eqref{eq:single-node-combinatorial-entropy-methods},
and the pair entropy $H[p_{ij}]$ becomes $H(\bm x_i,\bm x_j)$ of
Eq.~\eqref{eq:pairwise-combinatorial-entropy-methods}. The mutual
information $I[p_{ij}]$ is then replaced with
\begin{align}
\RMI(\bm x_i,\bm x_j)
=
H(\bm x_i)
+
H(\bm x_j)
-
H(\bm x_i,\bm x_j),
\label{eq:rmi-definition-sm}
\end{align}
which is Eq.~\eqref{eq:rmi-definition-methods} and gives the data
description $\mathcal L(\mathbf X\mid G')$ of
Eq.~\eqref{eq:conditional-description-length-general}.

Writing the binomial coefficient as a
product gives
\begin{align}
\log\binom{S+T-1}{T}
=
\log
\frac{(T+1)(T+2)\cdots(T+S-1)}{(S-1)!}
=
(S-1)\log T
-
\log\left[(S-1)!\right]
+
\mathcal O\!\left(T^{-1}\right).
\label{eq:count-term-asymptotic-sm}
\end{align}
Now, applying Stirling's formula
$\log n!=n\log n-n+\tfrac12\log(2\pi n)+\mathcal O(n^{-1})$ to $T!$
and to every $n_s^{(i)}!$ gives
\begin{align}
\log
\frac{T!}{\prod_{s=1}^{S} n_s^{(i)}!}
=
T H(\hat p_i)
-
\frac{S-1}{2}\log(2\pi T)
-
\frac12\sum_{s=1}^{S}\log\hat p_{i}(s)
+
\mathcal O\!\left(T^{-1}\right),
\label{eq:multinomial-asymptotic-sm}
\end{align}
where $\hat p_i(s)=n_s^{(i)}/T$ is the empirical distribution of node $i$ and
$H(\hat p_i)=-\sum_s\hat p_i(s)\log\hat p_i(s)$, and
Eq.~\eqref{eq:multinomial-asymptotic-sm} requires every count $n_s^{(i)}$ to be
large. Adding
Eqs.~\eqref{eq:count-term-asymptotic-sm} and
\eqref{eq:multinomial-asymptotic-sm} gives
\begin{align}
H(\bm x_i)
=
T H(\hat p_i)
+
\frac{S-1}{2}\log T
+
b_S(\hat p_i)
+
\mathcal O\!\left(T^{-1}\right),
\label{eq:single-node-asymptotic-sm}
\end{align}
with the constant
\begin{align}
b_S(p)
=
-\log\left[(S-1)!\right]
-
\frac{S-1}{2}\log(2\pi)
-
\frac12\sum_{s=1}^{S}\log p(s).
\label{eq:single-node-constant-sm}
\end{align}
The pair sequence $(\bm x_i,\bm x_j)$ takes $S^2$ values, so the same
expansion with $S$ replaced by $S^2$ gives
\begin{align}
H(\bm x_i,\bm x_j)
=
T H(\hat p_{ij})
+
\frac{S^2-1}{2}\log T
+
b_{S^2}(\hat p_{ij})
+
\mathcal O\!\left(T^{-1}\right),
\label{eq:pairwise-asymptotic-sm}
\end{align}
where $\hat p_{ij}(s,s')=n_{ss'}^{(ij)}/T$. We can now substitute
Eqs.~\eqref{eq:single-node-asymptotic-sm} and \eqref{eq:pairwise-asymptotic-sm}
into Eq.~\eqref{eq:rmi-definition-sm}. In this case, the terms proportional to $T$ combine
into $T[H(\hat p_i)+H(\hat p_j)-H(\hat p_{ij})]=T I_{ij}$, and the coefficients
of $\log T$ combine into $(S-1)-(S^2-1)/2=-(S-1)^2/2$, giving
\begin{align}
\RMI(\bm x_i,\bm x_j)
=
T I_{ij}
-
c_S\log T
+
a_S
+
\mathcal O\!\left(T^{-1}\right),
\qquad
c_S
=
\frac{(S-1)^2}{2},
\label{eq:rmi-asymptotic-sm}
\end{align}
with $a_S=b_S(\hat p_i)+b_S(\hat p_j)-b_{S^2}(\hat p_{ij})$. The first two terms
of Eq.~\eqref{eq:rmi-asymptotic-sm} reproduce
Eq.~\eqref{eq:rmi-shannon-limit-methods}, while the term $-c_S\log T$ is the
cost of encoding the joint counts, which is closely related to the reduced mutual
information of contingency tables~\cite{newman2020improved,jerdee2024mutual}. The constant $a_S$ is often dropped, but $a_S$ is not small for multistate variables. For weakly dependent pairs with uniform marginals, $\hat p_i(s)\simeq1/S$ and $\hat p_{ij}(s,s')\simeq1/S^2$, and
Eq.~\eqref{eq:single-node-constant-sm} gives
\begin{align}
a_S
\simeq
\log\left[(S^2-1)!\right]
-
2\log\left[(S-1)!\right]
+
c_S\log(2\pi)
-
S(S-1)\log S.
\label{eq:rmi-constant-uniform-sm}
\end{align}
Equation~\eqref{eq:rmi-asymptotic-sm} also
requires every pair count $n_{ss'}^{(ij)}$ to be large, such that $T\gg S^2$. 

Equation~\eqref{eq:rmi-asymptotic-sm} also shows how the RMI automatically rejects statistically independent node pairs as edge candidates. For an independent pair $(i,j)$, the plug-in mutual information has the Miller--Madow bias~\cite{miller1955note,paninski2003estimation}
\begin{align}
\mathbb E\left[I_{ij}\right]
=
\frac{c_S}{T}
+
\mathcal O\!\left(T^{-2}\right),
\label{eq:miller-madow-sm}
\end{align}
so that $T I_{ij}$ remains of order one while $c_S\log T$ grows. The expected
RMI of an independent pair is then
\begin{align}
\mathbb E\left[\RMI(\bm x_i,\bm x_j)\right]
\simeq
c_S\left(1-\log T\right)
+
a_S,
\label{eq:rmi-independent-sm}
\end{align}
which is negative when $\log T>1+a_S/c_S$. The RMI therefore does not reward empirical fluctuations that are consistent with independence, while a dependent pair has an RMI that grows with the mutual information of the stationary pair distribution and eventually exceeds any fixed cost.

\subsection{Path kernel and distance ordering}
\label{app:path-kernel-ordering}

The reconstruction criterion of the main text relies on the decrease of mutual
information with graph distance. We now show how this decrease follows when
dependence is transmitted along a path. Consider two nodes connected by a
shortest path of length $d$, and denote the states along the path by
$y_0,y_1,\ldots,y_d$. We assume that these states form a stationary Markov chain
with transition matrix $Q$ and stationary distribution $\pi$,
\begin{align}
P(y_0,y_1,\ldots,y_d)
=
\pi_{y_0}
\prod_{r=0}^{d-1}
Q_{y_r y_{r+1}}.
\label{eq:path-markov-sm}
\end{align}
Summing over the intermediate states gives the joint distribution of the two
endpoints,
\begin{align}
P^{(d)}_{ab}
=
\pi_a
\left(Q^d\right)_{ab}.
\label{eq:path-endpoint-distribution-sm}
\end{align}
The Markov property in Eq.~\eqref{eq:path-markov-sm} is exact for zero field
equilibrium models on trees in the paramagnetic regime, because the branches
attached to the path then contribute only constant factors. For SIS dynamics,
Eq.~\eqref{eq:path-markov-sm} is the path closure of
Section~\ref{app:sis}, which is an approximation.

In a homogeneous system on an undirected network, the two endpoints of an edge
are exchangeable, so that $P^{(1)}_{ab}=P^{(1)}_{ba}$. Since
$P^{(1)}_{ab}=\pi_a Q_{ab}$, this symmetry is the condition
$\pi_a Q_{ab}=\pi_b Q_{ba}$. The symmetry holds for the stationary state of
SIS dynamics as well as for equilibrium dynamics, and the symmetry makes $Q$
self-adjoint with respect to the weighted inner product
$\langle f,g\rangle_\pi=\sum_a\pi_a f(a)g(a)$. The matrix $Q$ therefore has real
eigenvalues $\eta_r$ and eigenfunctions $f_r$ that are orthonormal in this
inner product, with $\eta_0=1$ and $f_0=1$. The endpoint distribution becomes
\begin{align}
P^{(d)}_{ab}
=
\pi_a\pi_b
\left[
1+
\varepsilon^{(d)}_{ab}
\right],
\qquad
\varepsilon^{(d)}_{ab}
=
\sum_{r\ge1}
\eta_r^d\,
f_r(a)\,f_r(b).
\label{eq:path-spectral-distribution-sm}
\end{align}
Every nontrivial mode is multiplied by $\eta_r^d$, so the dependence between
the endpoints is damped with distance when $|\eta_r|<1$.

The mutual information of $P^{(d)}$ is then given by
\begin{align}
I(d)
=
\sum_{a,b}
\pi_a\pi_b
\left(1+\varepsilon^{(d)}_{ab}\right)
\log\left(1+\varepsilon^{(d)}_{ab}\right).
\label{eq:path-mi-exact-sm}
\end{align}
For weak dependence we can expand
$(1+\varepsilon)\log(1+\varepsilon)=\varepsilon+\varepsilon^2/2+\mathcal O(\varepsilon^3)$, such that the linear term vanishes, and
\begin{align}
\sum_{a,b}\pi_a\pi_b\,\varepsilon^{(d)}_{ab}
=
\sum_{r\ge1}\eta_r^d
\left[\sum_a\pi_a f_r(a)\right]^2
=
0,
\label{eq:path-linear-term-sm}
\end{align}
because every $f_r$ with $r\ge1$ is orthogonal to the constant function $f_0$.
The quadratic term follows from the orthonormality of the eigenfunctions,
\begin{align}
\frac12\sum_{a,b}\pi_a\pi_b\left(\varepsilon^{(d)}_{ab}\right)^2
=
\frac12\sum_{r,r'\ge1}\eta_r^d\eta_{r'}^d
\left[\sum_a\pi_a f_r(a)f_{r'}(a)\right]^2
=
\frac12\sum_{r\ge1}\eta_r^{2d},
\label{eq:path-quadratic-term-sm}
\end{align}
so that
\begin{align}
I(d)
=
\frac12
\sum_{r\ge1}
\eta_r^{2d}
+
\mathcal O\!\left(\varepsilon^3\right).
\label{eq:path-information-spectrum-sm}
\end{align}
The mutual information therefore decays with graph distance through the squared
spectrum of the transition matrix, and the difference between the mutual information of direct neighbours and pairs at distance two is given by
\begin{align}
I(1)-I(2)
=
\frac12
\sum_{r\ge1}
\eta_r^2
\left(1-\eta_r^2\right)
+
\mathcal O\!\left(\varepsilon^3\right),
\label{eq:path-information-gap-sm}
\end{align}
which is positive whenever at least one nontrivial mode satisfies
$0<|\eta_r|<1$. Direct neighbours are in this case guaranteed to carry more information than pairs at
distance two.

For binary variables there is a single nontrivial mode. The eigenfunction
$f_1$ is in this case the standardized state, $f_1(a)=(a-\langle y\rangle)/\sigma_y$, and the
eigenvalue $\eta_1$ equals the Pearson correlation $C$ of neighbouring states,
since $\eta_1=\langle f_1(y_0)f_1(y_1)\rangle$. Equation~\eqref{eq:path-information-spectrum-sm}
then reduces to
\begin{align}
I(d)
\simeq
\frac{C(d)^2}{2},
\qquad
C(d)=C^d,
\label{eq:path-binary-reduction-sm}
\end{align}
which is the weak correlation form of the Ising and SIS calculations in
Section~\ref{app:process-specific-information-scales}. For the Potts and
Heisenberg models of Section~\ref{app:extensions}, several modes contribute to
Eq.~\eqref{eq:path-information-spectrum-sm} so we must treat the expansion more carefully.

\subsection{Structural prior and marginal edge cost}
\label{app:cost}

The structural description length is
$\mathcal L(G')=\log\binom{\Omega}{E'}$ of
Eq.~\eqref{eq:graph-description-length-methods}, where $E'=|\mathcal E'|$.
The prior is uniform over all graphs with the same number of edges, so the
prior penalizes the number of encoded interactions without any preference for
where the interactions are placed. The marginal cost of one additional edge is
\begin{align}
\mu(E')
=
\log\binom{\Omega}{E'+1}
-
\log\binom{\Omega}{E'}
=
\log
\frac{\Omega-E'}{E'+1},
\label{eq:marginal-structural-cost-sm}
\end{align}
giving Eq.~\eqref{eq:marginal-structural-cost-methods}. This cost depends
only on the current number of edges and not on the identity of the candidate pair $(i,j)$, allowing us to isolate how reconstruction is affected by dynamical correlations rather than structural assumptions of the prior.

Two properties of $\mu(E')$ are used below, namely that $\mu(E')>0$ whenever
$\Omega-E'>E'+1$ (i.e. whenever $E'<(\Omega-1)/2$), which holds for every
sparse network, as well as that $\mu$ varies slowly with the number of edges,
\begin{align}
\mu(E-1)-\mu(E)
=
\log
\frac{
(\Omega-E+1)(E+1)
}{
E(\Omega-E)
}
=
\log\left(1+\frac1E\right)
+
\log\left(1+\frac{1}{\Omega-E}\right)
=
\mathcal O\!\left(E^{-1}\right).
\label{eq:marginal-cost-difference-sm}
\end{align}
The costs of removing and of adding
one edge to the true graph can therefore be replaced with the single scale $\mu(E)$ for $E$ the number of edges in the true graph $G$.

\subsection{Derivation of the reconstructability window}
\label{app:reconstructability-window}

We fix the true graph $G$ with edge set $\mathcal E$ and $E=|\mathcal E|$, and
ask when $G$ is stable against the removal or the addition of a single edge.
This local stability is necessary for $G$ to minimize
Eq.~\eqref{eq:minimal-mdl-solution-methods}. Removing a true edge $(i,j)\in\mathcal E$ lowers the structural
cost by $\mu(E-1)$ and removes the compression $\RMI(\bm x_i,\bm x_j)$, so that
the total description length changes by
\begin{align}
\Delta\mathcal L_{\mathrm{remove}}
=
\RMI(\bm x_i,\bm x_j)
-
\mu(E-1).
\label{eq:remove-edge-sm}
\end{align}
Adding a pair $(i,j)\notin\mathcal E$ therefore changes the total description length by
\begin{align}
\Delta\mathcal L_{\mathrm{add}}
=
\mu(E)
-
\RMI(\bm x_i,\bm x_j).
\label{eq:add-edge-sm}
\end{align}
The true graph is locally stable when both changes are positive for every
choice of pair $(i,j)$. Using Eq.~\eqref{eq:marginal-cost-difference-sm} to replace
$\mu(E-1)$ with $\mu(E)$, the stability conditions give
\begin{align}
\max_{(i,j)\notin\mathcal E}\RMI(\bm x_i,\bm x_j)
<
\mu(E)
<
\min_{(i,j)\in\mathcal E}\RMI(\bm x_i,\bm x_j).
\label{eq:rmi-stability-sm}
\end{align}
Keeping only the term linear in $T$ of Eq.~\eqref{eq:rmi-asymptotic-sm} and
dividing by $T$ then gives
\begin{align}
\max_{(i,j)\notin\mathcal E}
I_{ij}
<
\theta(T)
<
\min_{(i,j)\in\mathcal E}
I_{ij},
\qquad
\theta(T)
=
\frac{\mu(E)}{T},
\label{eq:exact-reconstructability-sm}
\end{align}
which is Eq.~\eqref{eq:flat-prior-reconstructability-methods}. The
threshold $\theta(T)$ is the information per observation that a dependence must
carry to be encoded as an edge.

In homogeneous networks the information of a pair depends mainly on the
distance $d_{ij}$, and the closest nonadjacent pairs at $d_{ij}=2$ are the
strongest non-edges (Section~\ref{app:path-kernel-ordering}). When the values
of $I_{ij}$ at each distance are concentrated around $I_1$ and $I_2$,
Eq.~\eqref{eq:exact-reconstructability-sm} reduces to
\begin{align}
I_2
<
\theta(T)
<
I_1,
\label{eq:i1-i2-reconstructability-sm}
\end{align}
which is Eq.~\eqref{eq:I1-I2-window-methods}. Since $\theta(T)$ decreases
with $T$, the conditions $\theta(T_{\min})=I_1$ and $\theta(T_{\max})=I_2$ give
\begin{align}
T_{\min}
=
\frac{\mu(E)}{I_1},
\qquad
T_{\max}
=
\frac{\mu(E)}{I_2},
\label{eq:sampling-window-sm}
\end{align}
giving Eq.~\eqref{eq:general_sampling_bounds_flat_prior-methods}. For
$T<T_{\min}$ direct interactions do not carry enough information to outweight the
cost of specifying an edge, while for $T>T_{\max}$ the dependence between nodes that share a
neighbour is encoded as a spurious edge as it outweighs this cost. Section~\ref{app:finite-alphabet-corrections} shows the effect of retaining the remaining lower order terms of Eq.~\eqref{eq:rmi-asymptotic-sm}, which shift both bounds slightly towards larger $T$.

\clearpage
\section{Information scales for Ising and SIS dynamics}
\label{app:process-specific-information-scales}

\subsection{Ising dynamics}
\label{app:ising}

We consider the ferromagnetic Ising model on $G$ with spins $s_i\in\{-1,+1\}$
and Hamiltonian
\begin{align}
H(\bm s)
=
-J
\sum_{(i,j)\in\mathcal E}
s_i s_j ,
\label{eq:ising-hamiltonian-sm}
\end{align}
so that configurations are drawn from $P(\bm s)=Z^{-1}e^{-\beta H(\bm s)}$. The
joint distribution of two spins is fixed by the magnetizations
$m_i=\langle s_i\rangle$ and $m_j=\langle s_j\rangle$ and by the connected
correlation $c_{ij}=\langle s_is_j\rangle-m_im_j$
[Eq.~\eqref{eq:ising-pair-distribution-methods}], which gives the exact
mutual information of Eq.~\eqref{eq:ising-exact-mi-methods}. This exact
expression holds on both sides of the magnetic transition, while the closed
form below requires the paramagnetic regime.

In the paramagnetic regime of a sparse, locally tree-like network, $m_i\simeq0$
and the correlation between two spins is transmitted along the shortest path
between the two spins. Along a single edge in zero field, the conditional
distribution of one spin given the state of a neighbouring spin is
\begin{align}
P(s_j=b\mid s_i=a)
=
\frac{e^{\beta J ab}}{2\cosh(\beta J)},
\qquad
a,b\in\{-1,+1\}.
\label{eq:ising-edge-kernel-sm}
\end{align}
As a $2\times2$ matrix, Eq.~\eqref{eq:ising-edge-kernel-sm} has the eigenvalue
one associated with the constant eigenvector and the eigenvalue
\begin{align}
\tau
=
\frac{e^{\beta J}-e^{-\beta J}}{e^{\beta J}+e^{-\beta J}}
=
\tanh(\beta J)
\label{eq:ising-propagation-factor-sm}
\end{align}
associated with the eigenvector $(1,-1)$. By Eq.~\eqref{eq:path-binary-reduction-sm}, the
correlation of two spins at shortest-path distance $d$ is then given by
\begin{align}
C(d)
\equiv
\langle s_is_j\rangle
\simeq
\tau^d
=
e^{-d/\xi},
\qquad
\xi
=
\frac{1}{\left|\log\tau\right|},
\label{eq:ising-path-correlation-sm}
\end{align}
which is Eqs.~\eqref{eq:ising-path-correlation-methods} and
\eqref{eq:ising-correlation-length-methods}. With $m_i=m_j=0$ and
$c_{ij}=C(d)$, the mutual information at distance $d$ is $I(d)=\Psi[C(d)]$,
where
\begin{align}
\Psi(C)
=
\frac{1+C}{2}\log(1+C)
+
\frac{1-C}{2}\log(1-C)
\label{eq:ising-distance-mi-sm}
\end{align}
is Eq.~\eqref{eq:ising-distance-mi-methods}. The function $\Psi$
increases with $|C|$, and $C(d)$ decreases with $d$, so that
\begin{align}
I_1^{(\mathrm{Ising})}
=
\Psi(\tau),
\qquad
I_2^{(\mathrm{Ising})}
=
\Psi(\tau^2).
\label{eq:ising-information-scales-sm}
\end{align}

The Taylor series of Eq.~\eqref{eq:ising-distance-mi-sm} is
\begin{align}
\Psi(C)
=
\sum_{n\ge1}\frac{C^{2n}}{2n(2n-1)}
=
\frac{C^2}{2}
+
\frac{C^4}{12}
+
\mathcal O\!\left(C^6\right),
\label{eq:ising-weak-mi-sm}
\end{align}
so that the mutual information decays twice as fast with distance as the
correlation. Keeping the leading term gives
$I_1^{(\mathrm{Ising})}\simeq\tau^2/2$ and $I_2^{(\mathrm{Ising})}\simeq\tau^4/2$,
and Eq.~\eqref{eq:sampling-window-sm} gives
\begin{align}
T_{\min}^{(\mathrm{Ising})}
\simeq
\frac{2\mu(E)}{\tanh^2(\beta J)},
\qquad
T_{\max}^{(\mathrm{Ising})}
\simeq
\frac{2\mu(E)}{\tanh^4(\beta J)},
\label{eq:ising-weak-sampling-window-sm}
\end{align}
which is Eq.~\eqref{eq:ising-sampling-window-main}.

The same window can be written as a condition on the correlation length. With
$\tau=e^{-1/\xi}$ and
\begin{align}
\Upsilon
=
\log\frac{T}{2\mu(E)},
\label{eq:ising-upsilon-sm}
\end{align}
the condition $T>T_{\min}^{(\mathrm{Ising})}$ gives $e^{-2/\xi}>e^{-\Upsilon}$,
that is $\xi>2/\Upsilon$, while the condition $T<T_{\max}^{(\mathrm{Ising})}$
gives $e^{-4/\xi}<e^{-\Upsilon}$, that is $\xi<4/\Upsilon$. Together, we then have that
\begin{align}
\frac{2}{\Upsilon}
<
\xi
<
\frac{4}{\Upsilon}.
\label{eq:ising-correlation-length-window-sm}
\end{align}
Correlations must therefore extend far enough for direct interactions to be
resolved, while remaining short enough for pairs at distance two not to be
encoded as edges.

In the ferromagnetic phase, the non-zero magnetization and the cavity fields,
which depend on the graph, modify the connected correlations. The mutual information is
still given by Eq.~\eqref{eq:ising-exact-mi-methods}, but the mutual
information is no longer a single function of the shortest-path distance, so the window cannot be written as a closed function of $\beta J$.

\subsection{Broadening near the transition}
\label{app:broadening_critical_ising}
The paramagnetic solution on a locally tree-like network is stable only for
\begin{align}
(\kappa-1)\tanh(\beta J)
<
1,
\qquad
\kappa
=
\frac{\langle k^2\rangle}{\langle k\rangle},
\label{eq:ising-bethe-threshold-sm}
\end{align}
where $\kappa-1$ is the branching factor of the
network~\cite{dorogovtsev2008critical}. For an Erd\H{o}s--R\'enyi network,
$\langle k^2\rangle=\langle k\rangle^2+\langle k\rangle$ and
$\kappa-1=\langle k\rangle$, so that $\langle k\rangle=6$ gives the
thermodynamic estimate $\beta_c=\operatorname{artanh}(1/6)\simeq0.17$. The
finite size susceptibility peak in main Fig.~\ref{fig:fig3}a lies at
$\beta_c\simeq0.19$, consistent with this result.

As $(\kappa-1)\tanh(\beta J)\to 1$, paths longer than the shortest
path contribute to the correlations, and a heuristic estimate of this contribution
follows from the high temperature expansion of the Ising
model~\cite{dorogovtsev2008critical}. Since $s_is_j=\pm1$, the Boltzmann weight
of every edge can be written as
\begin{align}
e^{\beta Js_is_j}
=
\cosh(\beta J)\left(1+\tau s_is_j\right),
\qquad
\tau=\tanh(\beta J).
\label{eq:ising-high-temperature-identity-sm}
\end{align}
Expanding the product of these factors over all edges gives a sum over subsets
$g\subseteq\mathcal E$ of edges, each weighted by $\tau^{|g|}$. Summing over the
spins removes every subset in which some node has an odd number of edges of
$g$, unless that node is $i$ or $j$ when the product $s_is_j$ is inserted.
The correlation is therefore
\begin{align}
\langle s_is_j\rangle
=
\frac{\sum_{g\mid\partial g=\{i,j\}}\tau^{|g|}}
{\sum_{g\mid\partial g=\emptyset}\tau^{|g|}},
\label{eq:ising-high-temperature-ratio-sm}
\end{align}
where $\partial g$ is the set of nodes with an odd number of edges of $g$. The
leading terms of the numerator are the self-avoiding paths $\gamma$ from $i$ to
$j$, while subsets that also contain closed cycles are of higher order in
$\tau$ and are partly cancelled by the denominator. Keeping only the paths gives
\begin{align}
\langle s_is_j\rangle
\simeq
\sum_{\gamma\mid i\to j}\tau^{|\gamma|}
=
\sum_{\ell\ge d_{ij}}\mathcal N_\ell(i,j)\,\tau^{\ell},
\label{eq:ising-path-sum-sm}
\end{align}
where $\mathcal N_\ell(i,j)$ is the number of paths of length $\ell$ from $i$
to $j$. On a tree there is exactly one path, of length $d_{ij}$, so
Eq.~\eqref{eq:ising-path-sum-sm} reduces to $\tau^{d_{ij}}$, which is
Eq.~\eqref{eq:ising-path-correlation-sm}. On a sparse network with cycles, a
path longer than $d_{ij}$ must go around at least one cycle.
 
To count these longer paths, we replace self-avoiding paths with
non-backtracking walks, which never return along the edge most recently traversed. Self-avoiding and non-backtracking paths coincide for lengths shorter than the cycles encountered by the walk, and replacing the former with the latter gives the approximation behind the Bethe description of
locally tree-like networks. For an uncorrelated network with degree sequence
$\{k_i\}$, a non-backtracking walk that starts at node $i$ has $k_i$ choices
for its first step, while every later step has on average $\kappa-1$ choices, with
$\kappa=\langle k^2\rangle/\langle k\rangle$ (as in
Eq.~\eqref{eq:ising-bethe-threshold-sm}), since the most recently traversed edge cannot be retraced. The number of non-backtracking walks
of length $\ell$ that start at $i$ is therefore roughly
$k_i(\kappa-1)^{\ell-1}$. For $\ell$ large enough for the walk to lose memory
of its starting point, the last step arrives at node $j$ with probability
$k_j/(2E)=k_j/(N\langle k\rangle)$, because each of the $2E$ ends of edges is
reached with equal probability, and thus the mean number of walks of length $\ell$ from
$i$ to $j$ is then approximately
\begin{align}
\mathcal N_\ell(i,j)
\simeq
\frac{k_ik_j}{N\langle k\rangle}\,(\kappa-1)^{\ell-1}.
\label{eq:ising-nb-walk-count-sm}
\end{align}
Summing Eq.~\eqref{eq:ising-nb-walk-count-sm} over $j$ recovers
$k_i(\kappa-1)^{\ell-1}$, as required. More generally, the node weight
$k_i$ is replaced with the component $v_i$ of node $i$ in the leading
eigenvector of the non-backtracking matrix, whose leading eigenvalue is
$\kappa-1$ for uncorrelated networks. For uncorrelated networks
$v_i\propto k_i$, and the normalization $\sum_iv_i^2=N$ gives
$v_i=k_i/\sqrt{\langle k^2\rangle}$, so that
Eq.~\eqref{eq:ising-nb-walk-count-sm} becomes
\begin{align}
\mathcal N_\ell(i,j)
\simeq
\frac{\kappa}{\kappa-1}\,
\frac{v_iv_j}{N}\,
(\kappa-1)^{\ell}.
\label{eq:ising-nb-walk-count-eigenvector-sm}
\end{align}
 
The shortest path contributes $\tau^{d_{ij}}$ to
Eq.~\eqref{eq:ising-path-sum-sm}, while the walks with $\ell\ge d_{ij}+1$
contribute a geometric series in $(\kappa-1)\tau$. Substituting
Eq.~\eqref{eq:ising-nb-walk-count-eigenvector-sm} and summing the series for
$(\kappa-1)\tau<1$ gives
\begin{align}
C_{ij}
&\simeq
\tau^{d_{ij}}
+
\frac{\kappa}{\kappa-1}\,
\frac{v_iv_j}{N}
\sum_{\ell\ge d_{ij}+1}\left[(\kappa-1)\tau\right]^\ell
\nonumber\\
&=
\tau^{d_{ij}}
+
\frac{\kappa}{\kappa-1}\,
\frac{v_iv_j}{N}\,
\frac{\left[(\kappa-1)\tau\right]^{d_{ij}+1}}{1-(\kappa-1)\tau}.
\label{eq:ising-critical-correlation-broadening-sm}
\end{align}
The series diverges at $(\kappa-1)\tau=1$, which is the Bethe threshold of
Eq.~\eqref{eq:ising-bethe-threshold-sm}. The same sum gives the susceptibility
$\sum_jC_{ij}\simeq1+k_i\tau\sum_{\ell\ge0}[(\kappa-1)\tau]^\ell$, which diverges
at the same point, so the second term of
Eq.~\eqref{eq:ising-critical-correlation-broadening-sm} grows together with the
susceptibility.
 
We use Eq.~\eqref{eq:ising-critical-correlation-broadening-sm} only to
illustrate the mechanism and not for quantitative predictions, because
Eq.~\eqref{eq:ising-nb-walk-count-sm} is an average over pairs, and the
neglected cycle terms of Eq.~\eqref{eq:ising-high-temperature-ratio-sm} become
important close to the threshold. Away from the transition, the second term is
of order $1/N$ and the shortest path dominates, while as $(\kappa-1)\tau\to1$, the
second term grows without bound and the term in general differs between node pairs sharing the
same pairwise distance since $v_iv_j$ depends on the node identities. Pairs that involve hubs
have the largest contribution $v_iv_j$, which causes the correlations among these node pairs to deviate more strongly from the tree-level prediction, as observed for the edges involving hubs in Section~\ref{app:ising-heterogeneity}.

This variability broadens the distribution $f_d(I)$ of the empirical
information values of pairs at distance $d$. We can decompose the variance of the distribution $f_d(I)$
as
\begin{align}
\sigma_d^2
=
\sigma_{d,\mathrm{struct}}^2
+
\sigma_{d,\mathrm{stat}}^2,
\label{eq:ising-information-variance-split-sm}
\end{align}
where $\sigma_{d,\mathrm{struct}}^2$ is the variability between pairs induced by
the network structure through
Eq.~\eqref{eq:ising-critical-correlation-broadening-sm}, while
$\sigma_{d,\mathrm{stat}}^2$ is the sampling variance at finite $T$
(Section~\ref{app:accuracy-separability-recovery}). Away from the transition,
$\sigma_{d,\mathrm{struct}}^2$ is small and $f_1(I)$ and $f_2(I)$ are
concentrated around $I_1$ and $I_2$, so that
Eq.~\eqref{eq:i1-i2-reconstructability-sm} applies. Close to the transition, however,
$f_1(I)$ and $f_2(I)$ broaden and overlap, so that no single threshold
separates true edges from pairs at distance two, and the reconstruction
accuracy collapses as in main Fig.~\ref{fig:fig3}a,b.

\subsection{SIS dynamics}
\label{app:sis}

We consider SIS dynamics in continuous time on a homogeneous network of degree $k$,
with binary states $x_i\in\{0,1\}$, where $x_i=1$ denotes an infected node.
Infected nodes recover at rate $\gamma$, while susceptible nodes are infected
at rate $\beta_{\mathrm I}$ per infected neighbour. We assume that the
stationary probabilities of node states and of nearest neighbour pair states
are the same across the network. Let $p_{\mathrm S}$ and $p_{\mathrm I}$ be the
probabilities that a node is susceptible or infected, and let
$p_{\mathrm{SS}}$, $p_{\mathrm{SI}}$ and $p_{\mathrm{II}}$ be the probabilities
of the states of an oriented pair of neighbours, so that $p_{\mathrm{SI}}$ is
the probability that the first node is susceptible and the second is infected.
Let $p_{\mathrm{ABC}}$ be the probability of the states $\mathrm A$,
$\mathrm B$ and $\mathrm C$ along an open triple of nodes, with $\mathrm B$ the
state of the central node.

Counting the events that create or destroy each configuration gives the exact
pair equations~\cite{keeling1999effects,kiss2017mathematics}
\begin{align}
\dot p_{\mathrm I}
&=
-\gamma p_{\mathrm I}
+
\beta_{\mathrm I} k\, p_{\mathrm{SI}},
\nonumber\\
\dot p_{\mathrm{SS}}
&=
2\gamma p_{\mathrm{SI}}
-
2\beta_{\mathrm I} (k-1)\,p_{\mathrm{SSI}},
\nonumber\\
\dot p_{\mathrm{SI}}
&=
\gamma p_{\mathrm{II}}
-
\gamma p_{\mathrm{SI}}
-
\beta_{\mathrm I} p_{\mathrm{SI}}
+
\beta_{\mathrm I} (k-1)\,p_{\mathrm{SSI}}
-
\beta_{\mathrm I} (k-1)\,p_{\mathrm{ISI}},
\nonumber\\
\dot p_{\mathrm{II}}
&=
-2\gamma p_{\mathrm{II}}
+
2\beta_{\mathrm I} p_{\mathrm{SI}}
+
2\beta_{\mathrm I} (k-1)\,p_{\mathrm{ISI}},
\label{eq:pairwise-sis-mf-exact}
\end{align}
with $p_{\mathrm S}=1-p_{\mathrm I}$. In the equation for $p_{\mathrm{SI}}$,
the first two terms are recoveries, the third is infection through the pair
itself, and the last two are infections of the susceptible node or of the
susceptible neighbour by one of the other $k-1$ neighbours. The equations
depend on the triple probabilities and are therefore not closed, since these three-point terms depend on higher-order terms. The standard
pair closure approximation assumes that the two ends of an open triple are independent once
the state of the central node is known, so that
\begin{align}
p_{\mathrm{SSI}}
\simeq
\frac{p_{\mathrm{SS}}\,p_{\mathrm{SI}}}{p_{\mathrm S}},
\qquad
p_{\mathrm{ISI}}
\simeq
\frac{p_{\mathrm{SI}}^2}{p_{\mathrm S}}.
\label{eq:sis-pair-closure}
\end{align}
This closure has the form of a Bethe factorization along the triple, but unlike
the Bethe factorization of an equilibrium model on a tree, the closure is not
exact for SIS dynamics on trees. Pair closures are exact on trees for SIR
dynamics~\cite{sharkey2015exact}, while for SIS dynamics the pair approximation is
not exact even in the absence of short loops~\cite{leng2020improving}. The closure is expected to deteriorate further
when short loops and clustering are abundant, because the ends of a triple then
remain correlated through other paths.

The normalization conditions $p_{\mathrm S}+p_{\mathrm I}=1$ and
$p_{\mathrm{SS}}+2p_{\mathrm{SI}}+p_{\mathrm{II}}=1$, together with marginal
consistency, give
\begin{align}
p_{\mathrm{II}}
=
p_{\mathrm I}-p_{\mathrm{SI}},
\qquad
p_{\mathrm{SS}}
=
1-p_{\mathrm I}-p_{\mathrm{SI}}.
\label{eq:sis-marginal-consistency-sm}
\end{align}
We use the rescaled infectivity $\lambda=k\beta_{\mathrm I}/\gamma$ and denote
the stationary prevalence by $\rho^*=p_{\mathrm I}^*$. Stationarity of the
equation for $p_{\mathrm I}$ gives the balance between recoveries and
infections, $\gamma\rho^*=\beta_{\mathrm I}k\,p_{\mathrm{SI}}^*$, which is
Eq.~\eqref{eq:sis-node-balance-methods}. Therefore
\begin{align}
p_{\mathrm{SI}}^*
=
\frac{\rho^*}{\lambda},
\qquad
p_{\mathrm{II}}^*
=
\rho^*
\left(
1-\frac{1}{\lambda}
\right),
\qquad
p_{\mathrm{SS}}^*
=
1-\rho^*-\frac{\rho^*}{\lambda},
\label{eq:sis-stationary-pair-probabilities-sm}
\end{align}
where the second and third expressions follow from
Eq.~\eqref{eq:sis-marginal-consistency-sm}, and the first two expressions are
Eq.~\eqref{eq:sis-stationary-pairs-methods}.

The prevalence follows from the stationarity of the equation for
$p_{\mathrm{II}}$. With the closure of Eq.~\eqref{eq:sis-pair-closure},
\begin{align}
0
=
-2\gamma p_{\mathrm{II}}^*
+
2\beta_{\mathrm I}p_{\mathrm{SI}}^*
+
2\beta_{\mathrm I}(k-1)
\frac{\left(p_{\mathrm{SI}}^*\right)^2}{1-\rho^*}.
\label{eq:sis-stationary-ii-equation-sm}
\end{align}
Substituting Eq.~\eqref{eq:sis-stationary-pair-probabilities-sm}, dividing by
$2\gamma\rho^*$ and using $\beta_{\mathrm I}/\gamma=\lambda/k$ gives
\begin{align}
0
=
-\left(
1-\frac{1}{\lambda}
\right)
+
\frac{1}{k}
+
\frac{k-1}{k}\,
\frac{\rho^*}{\lambda(1-\rho^*)}.
\label{eq:sis-stationary-reduced-sm}
\end{align}
Multiplying by $k\lambda$ and rearranging gives
$(k-1)\rho^*/(1-\rho^*)=(k-1)\lambda-k$, and solving for $\rho^*$ gives
\begin{align}
\rho^*
=
\frac{(k-1)\lambda-k}
{(k-1)\lambda-1},
\qquad
1-\rho^*
=
\frac{k-1}{(k-1)\lambda-1}.
\label{eq:sis-stationary-prevalence-sm}
\end{align}
The prevalence is positive only for
\begin{align}
\lambda
>
\lambda_c
=
\frac{k}{k-1},
\label{eq:sis-threshold-sm}
\end{align}
which is Eq.~\eqref{eq:sis-endemic-state-methods}. Below $\lambda_c$ the
only stationary state is the absorbing state with no infected nodes, which
carries no fluctuations and therefore no structural information, so we ignore this regime. 

The covariance of two neighbouring nodes is
$\langle x_ix_j\rangle-(\rho^*)^2=p_{\mathrm{II}}^*-(\rho^*)^2$, because
$x_ix_j=1$ only when both nodes are infected. Using
Eqs.~\eqref{eq:sis-stationary-pair-probabilities-sm} and
\eqref{eq:sis-stationary-prevalence-sm},
\begin{align}
p_{\mathrm{II}}^*-(\rho^*)^2
=
\rho^*\left(1-\frac1\lambda-\rho^*\right),
\qquad
1-\frac1\lambda-\rho^*
=
\frac{1}{\lambda\left[(k-1)\lambda-1\right]}
=
\frac{1-\rho^*}{(k-1)\lambda}.
\label{eq:sis-covariance-steps-sm}
\end{align}
Dividing the covariance by the variance $\rho^*(1-\rho^*)$ of a single node
gives the normalized correlation of nearest neighbours,
\begin{align}
C(1)
=
\frac{p_{\mathrm{II}}^*-(\rho^*)^2}{\rho^*(1-\rho^*)}
=
\frac{1}{(k-1)\lambda},
\label{eq:sis-nearest-correlation-sm}
\end{align}
which is Eq.~\eqref{eq:sis-nearest-correlation-methods}.

To propagate the correlation beyond nearest neighbours, we apply the path
closure of Section~\ref{app:path-kernel-ordering}, which treats the states along
a shortest path as a Markov chain with the stationary transition matrix
$Q_{ab}=P(x_{r+1}=b\mid x_r=a)$ of two neighbours. The two entries that
determine $Q$ are
\begin{align}
Q_{11}
=
\frac{p_{\mathrm{II}}^*}{\rho^*}
=
1-\frac{1}{\lambda},
\qquad
Q_{01}
=
\frac{p_{\mathrm{SI}}^*}{1-\rho^*}
=
\frac{\rho^*}{\lambda(1-\rho^*)}.
\label{eq:sis-transition-kernel-sm}
\end{align}
For a chain with two states the nontrivial eigenvalue is $\eta_1=Q_{11}-Q_{01}$.
Using $\rho^*/(1-\rho^*)=[(k-1)\lambda-k]/(k-1)$ from
Eq.~\eqref{eq:sis-stationary-prevalence-sm},
\begin{align}
\eta_1
=
1-\frac{1}{\lambda}
-
\frac{(k-1)\lambda-k}{(k-1)\lambda}
=
\frac{1}{(k-1)\lambda}
=
C(1),
\label{eq:sis-eigenvalue-sm}
\end{align}
as expected from Section~\ref{app:path-kernel-ordering}. The path closure then
gives
\begin{align}
C(d)
\simeq
\left[(k-1)\lambda\right]^{-d}
=
e^{-d/\xi_{\mathrm{SIS}}},
\qquad
\xi_{\mathrm{SIS}}
=
\frac{1}{\log\left[(k-1)\lambda\right]},
\label{eq:sis-distance-correlation-sm}
\end{align}
which is Eqs.~\eqref{eq:sis-path-correlation-methods} and
\eqref{eq:sis-correlation-length-methods}. Since $\lambda>\lambda_c$
implies $(k-1)\lambda>k$, the correlation length is finite throughout the whole endemic phase, with $\xi_{\mathrm{SIS}}(\lambda_c)=1/\log k$.

The joint distribution of two nodes with normalized correlation $C$ is
Eq.~\eqref{eq:sis-binary-joint-methods}, and the mutual information
$I(\rho^*,C)$ is Eq.~\eqref{eq:sis-mi-methods}. Writing each joint
probability as $p_{ab}=p_ap_b(1+\varepsilon_{ab})$ then gives
\begin{align}
\varepsilon_{11}
=
\frac{1-\rho^*}{\rho^*}\,C,
\qquad
\varepsilon_{10}
=
\varepsilon_{01}
=
-C,
\qquad
\varepsilon_{00}
=
\frac{\rho^*}{1-\rho^*}\,C.
\label{eq:sis-relative-deviations-sm}
\end{align}
Expanding $(1+\varepsilon)\log(1+\varepsilon)=\varepsilon+\varepsilon^2/2-\varepsilon^3/6+\mathcal O(\varepsilon^4)$
in $I=\sum_{a,b}p_ap_b(1+\varepsilon_{ab})\log(1+\varepsilon_{ab})$, the linear
terms cancel and
\begin{align}
I(\rho^*,C)
=
\frac{C^2}{2}
-
\frac{C^3}{6}
\left[
\frac{(1-\rho^*)^3}{\rho^*}
+
\frac{(\rho^*)^3}{1-\rho^*}
-
2\rho^*(1-\rho^*)
\right]
+
\mathcal O\!\left(C^4\right).
\label{eq:sis-mi-expansion-sm}
\end{align}
The expansion requires every $|\varepsilon_{ab}|$ to be small, that is
$C\ll\rho^*/(1-\rho^*)$ as well as $C\ll(1-\rho^*)/\rho^*$. Keeping the leading
term and using Eq.~\eqref{eq:sis-distance-correlation-sm} gives
$I(d)\simeq\tfrac12[(k-1)\lambda]^{-2d}$, so that
\begin{align}
I_1^{(\mathrm{SIS})}
\simeq
\frac{1}{2\left[(k-1)\lambda\right]^2},
\qquad
I_2^{(\mathrm{SIS})}
\simeq
\frac{1}{2\left[(k-1)\lambda\right]^4},
\label{eq:sis-information-scales-sm}
\end{align}
giving us Eq.~\eqref{eq:sis-information-scales-main}. Substitution into
Eq.~\eqref{eq:sampling-window-sm} gives
\begin{align}
T_{\min}^{(\mathrm{SIS})}
\simeq
2\mu(E)\left[(k-1)\lambda\right]^2,
\qquad
T_{\max}^{(\mathrm{SIS})}
\simeq
2\mu(E)\left[(k-1)\lambda\right]^4.
\label{eq:sis-sampling-window-sm}
\end{align}
At fixed $T>2\mu(E)$, the condition $T<T_{\max}^{(\mathrm{SIS})}$ sets the
lower boundary for an interval of infectivities, while the condition
$T>T_{\min}^{(\mathrm{SIS})}$ sets the upper boundary, thus
\begin{align}
\frac{1}{k-1}
\left[
\frac{T}{2\mu(E)}
\right]^{1/4}
<
\lambda
<
\frac{1}{k-1}
\left[
\frac{T}{2\mu(E)}
\right]^{1/2},
\label{eq:sis-infectivity-window-sm}
\end{align}
as in Eq.~\eqref{eq:sis-infectivity-window-main}.

The expansion above fails close to the epidemic threshold, where $\rho^*\to0$ while
$C(1)\to1/k$, so that $\varepsilon_{11}=C(1)(1-\rho^*)/\rho^*$ diverges. The
cubic term of Eq.~\eqref{eq:sis-mi-expansion-sm} is then negative and large,
and the exact value of $I_1^{(\mathrm{SIS})}\to 0$ at $\lambda_c$ because both nodes are almost always susceptible. The exact $T_{\min}^{(\mathrm{SIS})}$ therefore diverges at the threshold, while
Eq.~\eqref{eq:sis-sampling-window-sm} gives the finite value $2\mu(E)k^2$. 

The ordering of the two scales does not depend on the expansion, since for every
$\lambda>\lambda_c$, Eq.~\eqref{eq:sis-distance-correlation-sm} gives
$0<C(2)<C(1)<1$, and the mutual information of two binary variables at fixed
prevalence increases with a positive correlation. Therefore
$I_1^{(\mathrm{SIS})}>I_2^{(\mathrm{SIS})}>0$ and
$T_{\min}^{(\mathrm{SIS})}<T_{\max}^{(\mathrm{SIS})}$ throughout the whole endemic phase, within the pair and path closure approximations. It is worth noting that extinction in finite networks, temporal correlations between samples, degree heterogeneity and clustering can shift the numerical boundaries without changing this ordering.

\clearpage
\section{Distance dependence of correlations and mutual information in simulations}
\label{app:distance-correlations}

For each pair $(i,j)$, the empirical joint distribution of the states is
\begin{align}
\hat p_{ij}(s,s')
=
\frac{n_{ss'}^{(ij)}}{T}
=
\frac{1}{T}
\sum_{t=1}^{T}
\mathbf 1
\left[
X_i^{(t)}=s,\;
X_j^{(t)}=s'
\right],
\label{eq:empirical-pair-distribution-distance}
\end{align}
with marginals $\hat p_i(s)=n_s^{(i)}/T$ and
$\hat p_j(s')=n_{s'}^{(j)}/T$. The plug-in mutual information $I_{ij}$ of these
distributions is the quantity defined in Appendix \ref{methods:appendixD}, with terms of zero
probability omitted. We group the pairs by shortest-path distance into the sets
\begin{align}
\mathcal P_d
=
\left\{
(i,j)
\mid
d_{ij}=d
\right\}
\label{eq:pairs-at-distance}
\end{align}
and average over each set,
\begin{align}
\widehat I(d)
=
\frac{1}{|\mathcal P_d|}
\sum_{(i,j)\in\mathcal P_d}
I_{ij},
\qquad
\widehat C(d)
=
\frac{1}{|\mathcal P_d|}
\sum_{(i,j)\in\mathcal P_d}
\widehat C_{ij},
\label{eq:empirical-distance-mi}
\end{align}
where $\widehat C_{ij}$ is the Pearson correlation of the two sequences. For
Ising dynamics with spins $s_i^{(t)}\in\{-1,+1\}$, with empirical magnetization
$\widehat m_i=T^{-1}\sum_t s_i^{(t)}$,
\begin{align}
\widehat C_{ij}^{(\mathrm{Ising})}
=
\frac{
T^{-1}\sum_t s_i^{(t)}s_j^{(t)}
-
\widehat m_i\widehat m_j
}{
\sqrt{
\left(1-\widehat m_i^2\right)
\left(1-\widehat m_j^2\right)
}
},
\label{eq:empirical-ising-correlation}
\end{align}
and for SIS dynamics with states $x_i^{(t)}\in\{0,1\}$, with empirical
prevalence $\widehat\rho_i=T^{-1}\sum_t x_i^{(t)}$,
\begin{align}
\widehat C_{ij}^{(\mathrm{SIS})}
=
\frac{
T^{-1}\sum_t x_i^{(t)}x_j^{(t)}
-
\widehat\rho_i\widehat\rho_j
}{
\sqrt{
\widehat\rho_i\left(1-\widehat\rho_i\right)
\widehat\rho_j\left(1-\widehat\rho_j\right)
}
}.
\label{eq:empirical-sis-correlation}
\end{align}
Both $\widehat C(d)$ and $\widehat I(d)$ include finite sample errors. In
particular, the plug-in mutual information of a pair with no dependence has the
positive bias $c_S/T=1/(2T)$ of Eq.~\eqref{eq:miller-madow-sm}, which sets a
floor for $\widehat I(d)$ at large distances.

\begin{figure}[b]
    \centering
    \includegraphics[width=0.8\linewidth]{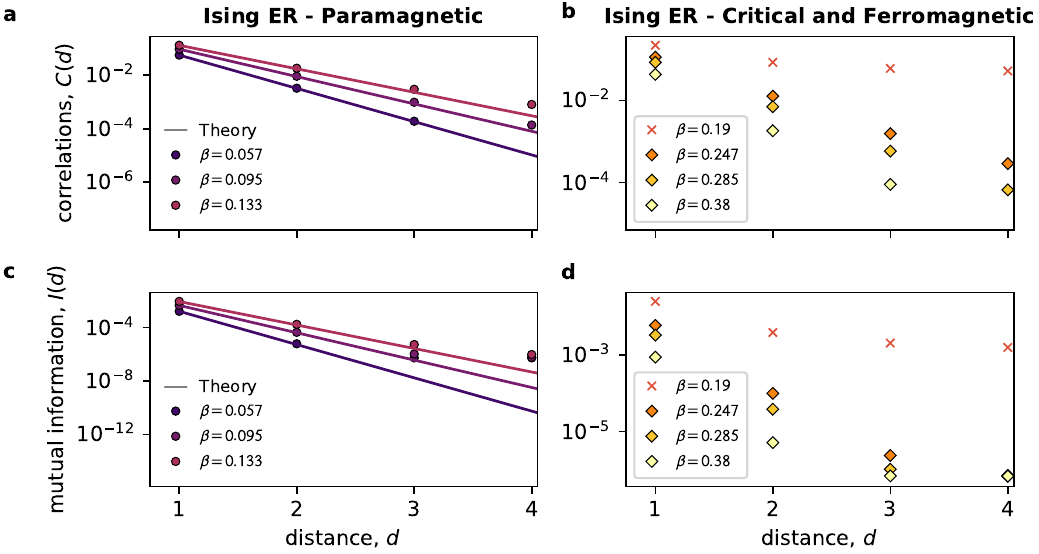}
\caption{\textbf{Distance dependence of correlations and mutual information in
Ising dynamics.}
\textbf{a,} Measured connected correlation $\widehat C(d)$ of pairs at graph
distance $d$, from stationary Ising configurations in the paramagnetic regime
of the Erd\H{o}s--R\'enyi (ER) network of the main text, for three values of
$\beta$. Solid lines show the locally tree-like prediction
$C(d)=\tanh^d(\beta J)$ of Eq.~\eqref{eq:ising-path-correlation-sm}.
\textbf{b,} Measured $\widehat C(d)$ at the value of $\beta$ closest to the
finite size transition (crosses) and in the ferromagnetic phase (diamonds). No
prediction is shown, because the paramagnetic expression does not apply in
this regime.
\textbf{c,} Measured mutual information $\widehat I(d)$ for the configurations
of panel \textbf{a}. Solid lines show the prediction
$I(d)=\Psi[C(d)]$ of Eq.~\eqref{eq:ising-distance-mi-sm}.
\textbf{d,} Measured $\widehat I(d)$ for the configurations of panel
\textbf{b}. }
\label{fig:ising-distance-correlations}
\end{figure}

For Ising dynamics, the analytical predictions are $C(d)=\tanh^d(\beta J)$ from
Eq.~\eqref{eq:ising-path-correlation-sm} and $I(d)=\Psi[C(d)]$ from
Eq.~\eqref{eq:ising-distance-mi-sm}, and here we verify these predictions against their numerical versions above. Supplementary Fig.~\ref{fig:ising-distance-correlations}a,c
shows that in the paramagnetic regime both $\widehat C(d)$ and $\widehat I(d)$
decay approximately exponentially with distance and follow these predictions,
with the closest agreement far from the transition, where correlations are weak
and short ranged. Close to the transition and in the ferromagnetic regime
(Supplementary Fig.~\ref{fig:ising-distance-correlations}b,d), the measured
dependence still decreases with distance, while the decay is no longer
described by a single propagation factor $\tanh(\beta J)$. The ordered
state in this case involves a non-zero magnetization, symmetry breaking in a finite system,
and cavity fields that depend on the graph (Section~\ref{app:ising}).

\begin{figure}
    \centering
    \includegraphics[width=0.8\linewidth]{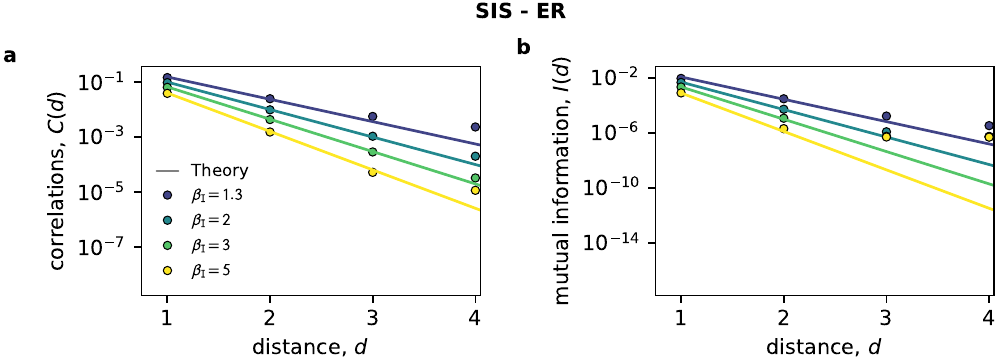}
\caption{\textbf{Distance dependence of correlations and mutual information in
SIS dynamics.}
\textbf{a,} Measured connected correlation $\widehat C(d)$ of pairs at graph
distance $d$, from stationary active SIS trajectories on the ER network of the
main text, for four values of the rescaled infectivity $\lambda$. Solid lines
show the prediction $C(d)=[(k-1)\lambda]^{-d}$ of the pair and path closure approximations in
Eq.~\eqref{eq:sis-distance-correlation-sm}.
\textbf{b,} Measured mutual information $\widehat I(d)$ for the same
trajectories. Solid lines show the leading order prediction
$I(d)\simeq C(d)^2/2$. Both quantities decrease with distance as well as with
$\lambda$, as the stationary fluctuations shrink when the prevalence approaches
saturation.}
\label{fig:sis-distance-correlations}
\end{figure}

For SIS dynamics, the analytical predictions give
$C(d)=[(k-1)\lambda]^{-d}$ from Eq.~\eqref{eq:sis-distance-correlation-sm} and
$I(d)\simeq C(d)^2/2$ from Eq.~\eqref{eq:sis-mi-expansion-sm}.
Comparing with the numerical results, Supplementary Fig.~\ref{fig:sis-distance-correlations} shows that the measured
correlation and mutual information decrease with distance throughout the whole endemic
phase and follow these predictions. Increasing $\lambda$ lowers both
$\widehat C(d)$ and $\widehat I(d)$, as the fluctuations of the stationary
state shrink when the prevalence approaches saturation.

\clearpage
\clearpage
\section{Ising reconstruction with degree heterogeneity}
\label{app:ising-heterogeneity}

We apply the reconstruction method to networks with tunable degree
heterogeneity generated from the model of G\'omez-Garde\~nes and
Moreno~\cite{gomez2006scale}, which interpolates between scale-free and
Erd\H{o}s--R\'enyi networks at fixed average degree. The parameter $\alpha=0$
gives the scale-free limit and $\alpha=1$ gives the Erd\H{o}s--R\'enyi limit,
and we use $N=2000$ and $\langle k\rangle\simeq6$ for the simulations. The reconstruction method is the
same for all $\alpha$, with the uniform structural prior of
Eq.~\eqref{eq:graph-description-length}, which depends only on the number
of edges and carries no information about hubs or the degree sequence. Any
heterogeneity in the reconstructed network must therefore come from the
dynamical correlations, which we assess with the reconstruction accuracy of
Eq.~\eqref{eq:accuracy-main}.

\begin{figure}[b]
    \centering
    \includegraphics[width=1\linewidth]{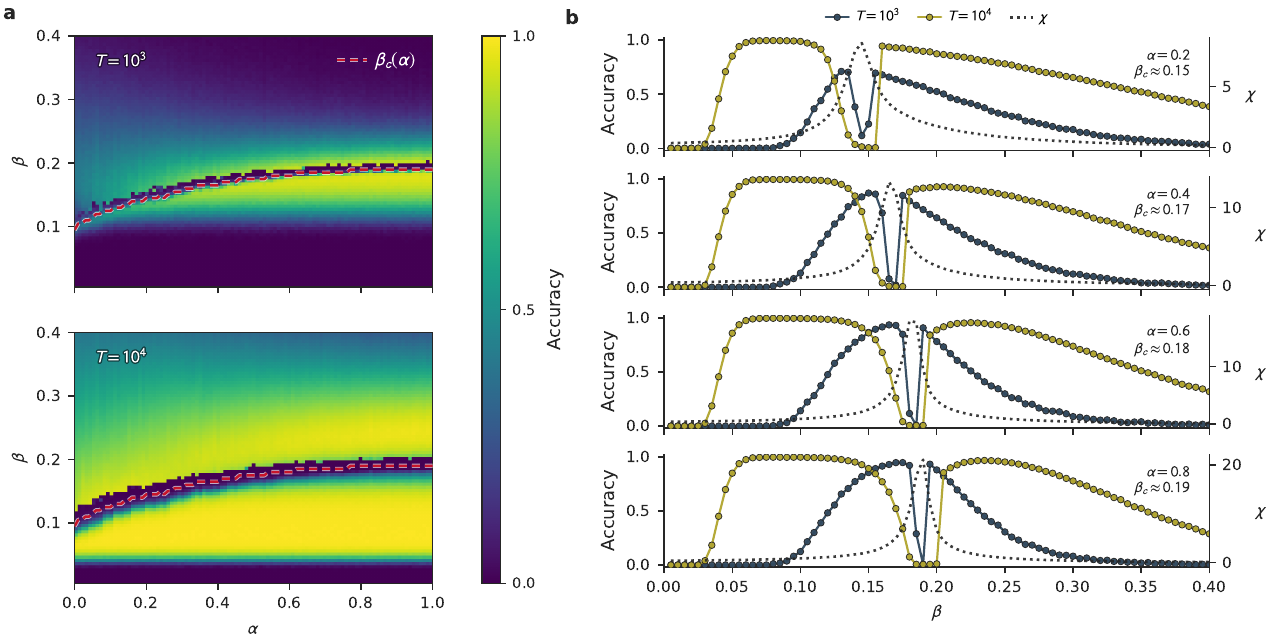}
\caption{\textbf{Ising reconstruction with degree heterogeneity.}
\textbf{a,} Reconstruction accuracy as a function of the inverse temperature
$\beta$ and of the heterogeneity parameter $\alpha$ of the
G\'omez-Garde\~nes and Moreno model, with $\alpha=0$ for the scale-free limit
and $\alpha=1$ for the Erd\H{o}s--R\'enyi limit at fixed average degree. The red dashed curve marks the maximum of
the measured magnetic susceptibility over the sampled values of $\beta$, which
is a finite size estimate of $\beta_c(\alpha)$.
\textbf{b,} Accuracy as a function of $\beta$ for selected values of $\alpha$,
for $T=10^3$ (blue) and $T=10^4$ (yellow). The dotted curve shows the magnetic
susceptibility. These results show how heterogeneity lowers $\beta_c(\alpha)$, while accurate
reconstruction remains possible in the paramagnetic regime even with a uniform structural prior.}
\label{fig:sm-ising-heterogeneity}
\end{figure}

Supplementary Fig.~\ref{fig:sm-ising-heterogeneity}a shows the accuracy as a
function of $\beta$ and $\alpha$ for $T=10^3$ and $T=10^4$. The red dashed
curve is the value of $\beta$ at which the measured magnetic susceptibility is
largest, which is a finite size estimate of the crossover $\beta_c(\alpha)$. Increasing heterogeneity lowers
$\beta_c(\alpha)$, since hubs increase the branching factor $\kappa-1$ of
Eq.~\eqref{eq:ising-bethe-threshold-sm} and promote ordering. Reconstruction is
accurate over a broad region of the paramagnetic phase, including strongly
heterogeneous networks, indicating that the uniform prior does not prevent the recovery of
heterogeneous structure as long as direct and indirect dependencies remain
separated by the threshold $\theta(T)$. Increasing $T$ enlarges the region of
accurate reconstruction, while accuracy is lost at weak coupling (where direct
interactions are not resolved), as well as close to $\beta_c(\alpha)$ (where
correlations propagate through hubs and long paths).

Supplementary Fig.~\ref{fig:sm-ising-heterogeneity}b shows a few example simulations at fixed
$\alpha$ in more detail. For $T=10^3$, accuracy first increases with $\beta$ as direct
correlations become stronger, while for $T=10^4$ the network is already
recovered at weaker coupling and indirect dependencies are resolved over a
broader range of $\beta$. Both sample sizes lose accuracy around
$\beta_c(\alpha)$, as in main Fig.~\ref{fig:fig3}a,b.

To identify which edges are lost in the most heterogeneous case $\alpha=0$, we
define hubs as the $3\%$ of nodes with the highest degree, which is 60 nodes for
$N=2000$, and call all other nodes peripheral. (The results are not sensitive to this arbitrary choice of cutoff.) We split the true edges into edges
between two peripheral nodes, edges between a hub and a peripheral node, and
edges between two hubs. For each class, we
compute the accuracy of Eq.~\eqref{eq:accuracy-main} restricted to the true
and inferred edges of that class.

\begin{figure}
    \centering
    \includegraphics[width=1\linewidth]{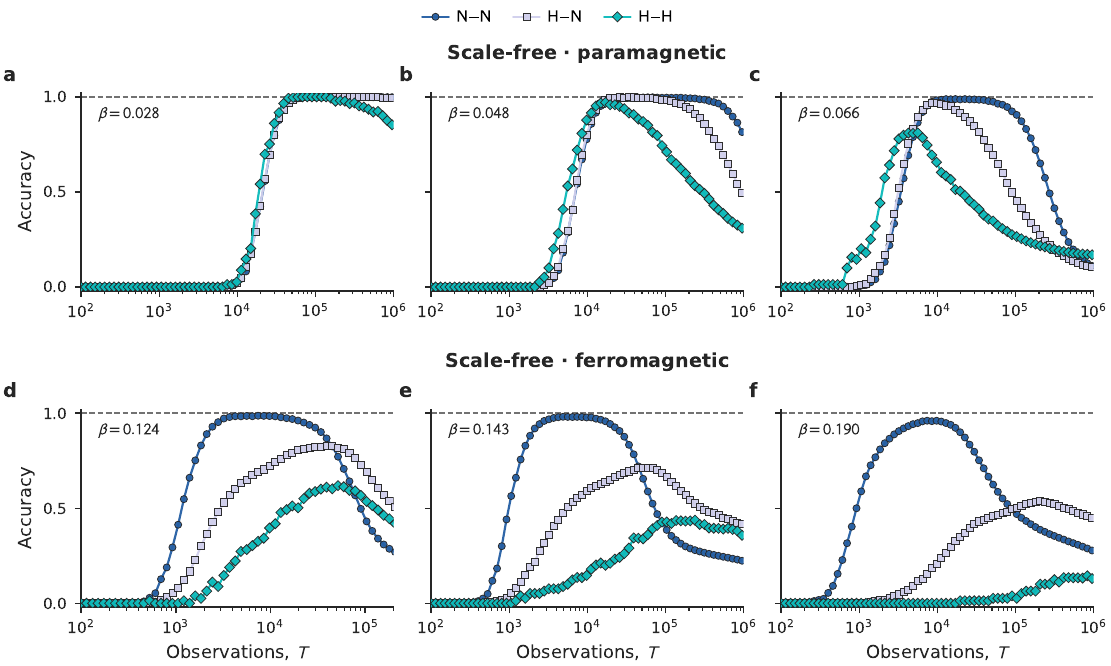}
\caption{\textbf{Reconstruction accuracy by edge class in the scale-free Ising
case.}
Accuracy for $\alpha=0$ as a function of $T$, computed separately for edges
between two peripheral nodes, between a hub and a peripheral node, and between
two hubs, where hubs are defined as the $3\%$ of nodes with the highest degree. The dashed horizontal line
marks perfect reconstruction.
\textbf{a--c,} Three values of $\beta$ in the paramagnetic regime. Far from the
transition, all classes are recovered over an intermediate range of $T$, while
edges involving hubs lose accuracy first as $\beta$ increases.
\textbf{d--f,} Three values of $\beta$ in the ferromagnetic regime. Edges
between two peripheral nodes are recovered over the range of $T$ with high accuracy, whereas edges
between two hubs are rarely recovered.}
\label{fig:sm-ising-sf-disentangled}
\end{figure}

Supplementary Fig.~\ref{fig:sm-ising-sf-disentangled} shows this decomposition
for three values of $\beta$ in each phase. Far from the transition, all classes
are recovered over an intermediate range of $T$. As $\beta$ increases, edges
between two peripheral nodes remain the easiest to recover, while edges involving hubs
lose accuracy first. Since a hub lies on many short paths, the dependence between a
hub and a neighbour competes with the indirect dependence mediated by the other
neighbours of the hub, and this effect is largest for hubs. In the ferromagnetic regime,
edges between two peripheral nodes can still be recovered across a range of $T$ with high accuracy,
whereas edges between two hubs are rarely recovered, because the fluctuations
around hubs become collective and the dependence generated by hubs is no longer
localized on individual edges. The scale-free case therefore shows the same
mechanism as the homogeneous networks, with reconstruction succeeding when
direct dependence can be resolved locally and failing when indirect dependence competes with the information carried by true edges.

\clearpage
\section{Extensions to multistate and continuous dynamics}
\label{app:extensions}

\subsection{Sampling bounds for multistate variables}
\label{app:finite-alphabet-corrections}

For two variables with alphabets (symbol sets) of sizes $S_i$ and $S_j$, the expansion of
Section~\ref{app:bethe} gives the coefficient
$(S_i-1)+(S_j-1)-(S_iS_j-1)=-(S_i-1)(S_j-1)$ for $\tfrac12\log T$, so that
\begin{align}
\RMI(\bm x_i,\bm x_j)
=
T I_{ij}
-
\frac{(S_i-1)(S_j-1)}{2}
\log T
+
a_{S_iS_j}
+
\mathcal O\!\left(T^{-1}\right),
\label{eq:rmi-finite-alphabet-general}
\end{align}
where $a_{S_iS_j}$ is the constant of Eq.~\eqref{eq:rmi-asymptotic-sm} for these
alphabets. For equal alphabets, Eq.~\eqref{eq:rmi-finite-alphabet-general} is
Eq.~\eqref{eq:rmi-asymptotic-sm} with $c_S=(S-1)^2/2$. The condition for
including a pair, $\RMI(\bm x_i,\bm x_j)>\mu(E)$, then becomes
\begin{align}
T I_{ij}
-
c_S\log T
+
a_S
>
\mu(E),
\label{eq:finite-alphabet-edge-condition}
\end{align}
so that the threshold on the information per observation is
\begin{align}
\theta_S(T)
=
\frac{
\mu(E)+c_S\log T-a_S
}{T}
\label{eq:finite-alphabet-resolution-scale}
\end{align}
in place of $\theta(T)=\mu(E)/T$. In this case, the reconstructability condition gives
\begin{align}
I_2
<
\theta_S(T)
<
I_1,
\label{eq:finite-alphabet-reconstructability-condition}
\end{align}
with the correction negligible only when $|c_S\log T-a_S|\ll\mu(E)$. 

Each sampling bound solves Eq.~\eqref{eq:finite-alphabet-edge-condition} with
equality,
\begin{align}
T I
-
c_S\log T
=
\mu(E)
-
a_S,
\label{eq:finite-alphabet-boundary-equation}
\end{align}
with $I=I_1$ for the lower bound and $I=I_2$ for the upper bound. Writing
$T=-(c_S/I)\,w$, Eq.~\eqref{eq:finite-alphabet-boundary-equation} becomes
\begin{align}
w\,e^{w}
=
-\frac{I}{c_S}
\exp\left[
-\frac{\mu(E)-a_S}{c_S}
\right],
\label{eq:finite-alphabet-lambert-step-sm}
\end{align}
which is solved by the Lambert function. The solution with $T>c_S/I$, which is
the large sample solution, is given by the branch $W_{-1}$,
\begin{align}
T_\star(I,S)
=
-
\frac{c_S}{I}
W_{-1}
\left\{
-
\frac{I}{c_S}
\exp\left[
-\frac{\mu(E)-a_S}{c_S}
\right]
\right\},
\label{eq:finite-alphabet-lambert-boundary}
\end{align}
and the sampling bounds are
\begin{align}
T_{\min}
=
T_\star(I_1,S),
\qquad
T_{\max}
=
T_\star(I_2,S).
\label{eq:finite-alphabet-corrected-window}
\end{align}
For $c_S\to0$ and $a_S\to0$, Eq.~\eqref{eq:finite-alphabet-boundary-equation}
reduces to $TI=\mu(E)$, and Eq.~\eqref{eq:sampling-window-sm} is recovered.

For a fixed pair of information scales $I_1$ and $I_2$, increasing $S$
increases the net cost $c_S\log T-a_S$ in the range of $T$ considered here, and
both sample bounds move to larger $T$. Thus, multistate variables with larger alphabet sizes $S$ can carry more dynamical
dependence, but resolving this dependence requires more observations. The
window itself persists in such cases, since direct interactions still cross the threshold
before indirect dependencies as in binary dynamics.

The constant $a_S$ has a substantial effect on the bounds. For the Potts information
scales of Section~\ref{app:potts}, with $q=S$ between $4$ and $16$ and couplings between
$0.5$ and $0.8$ times the stability limit of Eq.~\eqref{eq:potts-stability-sm},
setting $a_S=0$ in Eq.~\eqref{eq:finite-alphabet-boundary-equation}
overestimates $T_{\min}$ by a factor between $1.7$ and $3.4$ as well as
$T_{\max}$ by a factor between $1.3$ and $1.8$. These factors are measured
relative to the bounds obtained by setting the RMI of
Eq.~\eqref{eq:rmi-definition-sm}, evaluated exactly at the expected counts
$T\,p_d(s,s')$, equal to $\mu(E)$. This exact combinatorial evaluation is the
most accurate prediction, because Eq.~\eqref{eq:rmi-asymptotic-sm} also
requires $T\gg S^2$.

\subsection{Potts model}
\label{app:potts}

We consider the ferromagnetic $q$-state Potts model, with states
$\sigma_i\in\{1,\ldots,q\}$ and Hamiltonian
\begin{align}
H(\bm \sigma)
=
-J
\sum_{(i,j)\in\mathcal E}
\delta_{\sigma_i,\sigma_j},
\label{eq:potts-hamiltonian-sm}
\end{align}
with dimensionless coupling $K=\beta J$. We work in the symmetric phase, where
every single-node marginal is uniform, $p_i(s)=1/q$. On a tree in this phase,
the distribution of one end of an edge given the other end is
\begin{align}
Q_{ss'}
=
P(\sigma_j=s'\mid\sigma_i=s)
=
\frac{
e^{K\delta_{ss'}}
}{
e^K+q-1
}.
\label{eq:potts-edge-kernel-sm}
\end{align}
Defining
\begin{align}
r(K,q)
=
\frac{e^K-1}{e^K+q-1},
\label{eq:potts-propagation-factor-sm}
\end{align}
the matrix of Eq.~\eqref{eq:potts-edge-kernel-sm} can be written as
\begin{align}
Q
=
r\,I_{q\times q}
+
(1-r)\,\frac{\bm 1\bm 1^{\mathsf T}}{q},
\label{eq:potts-kernel-decomposition-sm}
\end{align}
where $I_{q\times q}$ is the $q\times q$ identity and $\bm 1$ is the vector with all
entries equal to one. The diagonal entries of
Eq.~\eqref{eq:potts-kernel-decomposition-sm} are $r+(1-r)/q=e^K/(e^K+q-1)$ and
the other entries are $(1-r)/q=1/(e^K+q-1)$, as in
Eq.~\eqref{eq:potts-edge-kernel-sm}. The vector $\bm 1$ is an eigenvector of $Q$
with eigenvalue one, while every vector orthogonal to $\bm 1$ is an eigenvector
with eigenvalue $r$, so that $r$ has multiplicity $q-1$. Since
$\bm 1\bm 1^{\mathsf T}/q$ is a projector, the $d$-th power of
Eq.~\eqref{eq:potts-kernel-decomposition-sm} is given by
\begin{align}
\left(Q^d\right)_{ss'}
=
\frac{1}{q}
+
r^d
\left(
\delta_{ss'}
-
\frac{1}{q}
\right).
\label{eq:potts-path-kernel-sm}
\end{align}
In the symmetric phase on a tree, the branches attached to a path carry uniform
messages, so the states along the path form the Markov chain of
Eq.~\eqref{eq:path-markov-sm}. The joint distribution of two nodes at
shortest-path distance $d$ is then
\begin{align}
p_d(s,s')
=
\frac{1}{q}\left(Q^d\right)_{ss'}
=
\frac{1}{q^2}
\left[
1
+
r^d
\left(
q\,\delta_{ss'}-1
\right)
\right].
\label{eq:potts-distance-joint-sm}
\end{align}
Equation~\eqref{eq:potts-distance-joint-sm} is exact on a tree in the symmetric
phase and approximate on sparse, locally tree-like networks, with corrections
from loops and from nonuniform cavity fields.

With $y=r^d$, the $q$ diagonal entries of
Eq.~\eqref{eq:potts-distance-joint-sm} equal $[1+(q-1)y]/q^2$ and the
$q(q-1)$ other entries equal $(1-y)/q^2$. Since the marginals are uniform, the
mutual information at distance $d$ is $I_q(d)=\Phi_q(r^d)$, with
\begin{align}
\Phi_q(y)
=
\frac{1+(q-1)y}{q}
\log\left[1+(q-1)y\right]
+
\frac{q-1}{q}
(1-y)
\log(1-y).
\label{eq:potts-distance-mi-sm}
\end{align}
The derivative
\begin{align}
\frac{d\Phi_q}{dy}
=
\frac{q-1}{q}
\log\frac{1+(q-1)y}{1-y}
\label{eq:potts-mi-derivative-sm}
\end{align}
is positive for $0<y<1$, and $0<r<1$ for ferromagnetic coupling, so that
\begin{align}
I_1^{(\mathrm{Potts})}
=
\Phi_q(r),
\qquad
I_2^{(\mathrm{Potts})}
=
\Phi_q(r^2).
\label{eq:potts-information-scales-sm}
\end{align}
For $q=2$, $r=\tanh(K/2)$ and Eq.~\eqref{eq:potts-distance-mi-sm} reduces to
the Ising result of Eq.~\eqref{eq:ising-distance-mi-sm} with Ising coupling
$J/2$. For weak coupling, $r=K/q+\mathcal O(K^2)$ and
\begin{align}
\Phi_q(y)
=
\frac{q-1}{2}y^2
+
\mathcal O\!\left(y^3\right),
\qquad
I_1^{(\mathrm{Potts})}
\simeq
\frac{q-1}{2}r^2,
\qquad
I_2^{(\mathrm{Potts})}
\simeq
\frac{q-1}{2}r^4,
\label{eq:potts-weak-information-scales-sm}
\end{align}
which agrees with Eq.~\eqref{eq:path-information-spectrum-sm} for $q-1$ modes
with eigenvalue $r$.

The symmetric solution on a locally tree-like network is stable only while
$(\kappa-1)r<1$, with $\kappa=\langle k^2\rangle/\langle k\rangle$ as in
Eq.~\eqref{eq:ising-bethe-threshold-sm}. Setting $(\kappa-1)r=1$ in
Eq.~\eqref{eq:potts-propagation-factor-sm} and solving for $K$ gives the
stability limit
\begin{align}
K_{\mathrm s}
=
\log\left(
1+\frac{q}{\kappa-2}
\right),
\label{eq:potts-stability-sm}
\end{align}
which equals $\log(1+q/5)$ for the Erd\H{o}s--R\'enyi network with
$\langle k\rangle=6$. On locally tree-like networks with finite
$\langle k^2\rangle$, the ferromagnetic transition is continuous for $q=2$ and
discontinuous for $q\ge3$~\cite{wu1982potts,peruggi1987phase,dorogovtsev2004potts},
in which case the ordered phase appears at a coupling below $K_{\mathrm s}$. The
paramagnetic prediction is therefore meaningful only before the onset of
ordering.

The Potts alphabet has $S=q$ states, so the bounds follow from
Section~\ref{app:finite-alphabet-corrections} with $c_q=(q-1)^2/2$ and
$a_q$ of Eq.~\eqref{eq:rmi-constant-uniform-sm},
\begin{align}
T_{\min}^{(\mathrm{Potts})}
=
T_\star\!\left(I_1^{(\mathrm{Potts})},q\right),
\qquad
T_{\max}^{(\mathrm{Potts})}
=
T_\star\!\left(I_2^{(\mathrm{Potts})},q\right).
\label{eq:potts-corrected-window-sm}
\end{align}
Increasing $q$ changes the problem in two opposite ways. A larger $q$ raises
$K_{\mathrm s}$, so the symmetric phase extends to stronger couplings and the
loss of reconstructability caused by ordering moves to larger $\beta$, while
a larger $q$ also increases $c_q$, so that more observations are needed to
exploit the larger state space.

To locate the ordering transition in finite systems, we use the standard Potts
order parameter. For a configuration $\bm\sigma$, let
$\omega_s(\bm\sigma)=N^{-1}\sum_{i}\mathbf 1[\sigma_i=s]$ be the fraction of nodes
in state $s$, and define the magnetization
\begin{align}
m(\bm\sigma)
=
\frac{
q\max_s \omega_s(\bm\sigma)-1
}{
q-1
}.
\label{eq:potts-magnetization-sm}
\end{align}
By construction $0\le m\le1$, with $m$ of order $N^{-1/2}$ in the symmetric
phase of a finite system and $m \approx 1$ when a single state dominates.

\begin{figure}[t]
    \centering
    \includegraphics[width=1\linewidth]{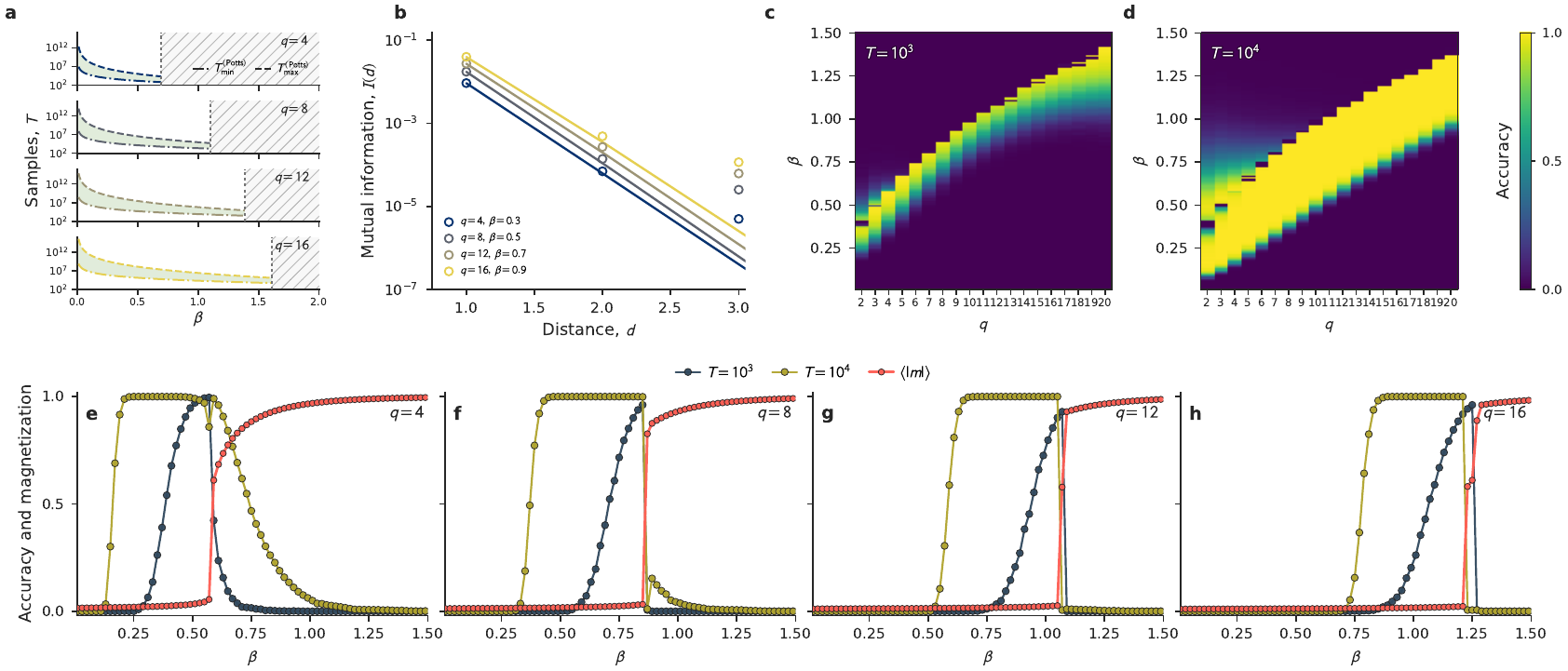}
\caption{\textbf{Reconstructability of equilibrium Potts dynamics.}
\textbf{a,} Predicted sampling bounds $T_{\min}^{(\mathrm{Potts})}$ and
$T_{\max}^{(\mathrm{Potts})}$ for $q=4,8,12,16$, from the information scales of
Eq.~\eqref{eq:potts-information-scales-sm} and the finite alphabet condition of
Eq.~\eqref{eq:finite-alphabet-boundary-equation} with $a_S=0$, which places
both bounds above the exact combinatorial bounds
(Section~\ref{app:finite-alphabet-corrections}). Reconstruction is expected
between the two bounds, and as $q$ increases the window extends over a broader
range of $\beta$ and moves to larger $T$. The grey hatched region marks
couplings beyond the stability limit $K_{\mathrm s}$ of the symmetric solution,
Eq.~\eqref{eq:potts-stability-sm}, where the paramagnetic prediction does not
apply.
\textbf{b,} Mutual information as a function of graph distance. Symbols show the
mutual information measured from stationary Potts configurations for selected
values of $q$ and $\beta$, and solid lines show
$I_q(d)=\Phi_q(r^d)$ of Eq.~\eqref{eq:potts-distance-mi-sm}. Here, direct neighbours
carry more information than pairs at distance two as predicted.
\textbf{c,d,} Reconstruction accuracy as a function of $\beta$ and $q$ for
$T=10^3$ (\textbf{c}) and $T=10^4$ (\textbf{d}). Accuracy is high within a
finite band, which moves when $T$ increases.
\textbf{e--h,} Reconstruction accuracy as a function of $\beta$ for
$q=4,8,12,16$, for $T=10^3$ (blue) and $T=10^4$ (yellow), together with the
average magnetization $\langle m\rangle$ of
Eq.~\eqref{eq:potts-magnetization-sm} (red). The drop in accuracy at large
$\beta$ follows the onset of ordering, and both become sharper as $q$
increases.}
\label{fig:sm-potts}
\end{figure}

We simulate equilibrium Potts dynamics on the Erd\H{o}s--R\'enyi network of the
main text, with $N=2000$, $\langle k\rangle\simeq6$ and $E=6000$, sample
configurations from the stationary regime, and reconstruct the network with the
method of the main text. Supplementary Fig.~\ref{fig:sm-potts}a shows the
predicted bounds for $q=4,8,12,16$. Increasing $q$ moves the window to larger
$T$, because the cost $c_q$ grows as $(q-1)^2$, while the window extends to
larger $\beta$, because $K_{\mathrm s}$ grows with $q$. A larger $q$ therefore
allows reconstruction over a wider range of couplings but requires more
observations.

Supplementary Fig.~\ref{fig:sm-potts}b compares the mutual information measured
from stationary configurations with Eq.~\eqref{eq:potts-distance-mi-sm}. In the
paramagnetic regime the agreement is good for all values of $q$ considered, and
the measured mutual information decreases with distance, with direct neighbours
carrying more information than pairs at distance two, which in turn carry more
than pairs at larger distances.

Supplementary Fig.~\ref{fig:sm-potts}c,d shows the reconstruction accuracy as a
function of $\beta$ and $q$ for $T=10^3$ and $T=10^4$. Accuracy is high within a
finite band in the plane of $q$ and $\beta$. As
the coupling grows, the propagation factor $r(K,q)$ of
Eq.~\eqref{eq:potts-propagation-factor-sm} grows, so that both bounds move to
smaller $T$ and the upper bound $T_{\max}^{(\mathrm{Potts})}$ eventually falls
below the fixed number of observations, at which point pairs at distance two
are admitted as edges. Close to the ordering transition, the information values
of pairs at the same distance also broaden, as for the Ising model in
Section~\ref{app:broadening_critical_ising}, while beyond the transition the single-node marginals
are no longer uniform and Eq.~\eqref{eq:potts-distance-mi-sm} no longer
describes the mutual information. Increasing $T$ moves the band, as
expected from Eq.~\eqref{eq:finite-alphabet-resolution-scale}.
Supplementary Fig.~\ref{fig:sm-potts}e--h shows simulations at fixed $q$ together with
the average magnetization $\langle m\rangle$, illustrating the loss of accuracy at large
$\beta$ coinciding with the rise of $\langle m\rangle$. For $q=4$, the
magnetization rises gradually and the accuracy decreases over a broad range of
$\beta$, while for larger $q$ the rise of the magnetization and the drop of the
accuracy both become sharper. Once the system leaves the symmetric phase, the
decrease of mutual information with distance no longer separates direct from
indirect pairs.

\subsection{Classical Heisenberg model}
\label{app:heisenberg}

We finally consider the classical Heisenberg model, in which each node carries a
unit vector $\bm s_i$ on the sphere $S^2$ and the Hamiltonian
is~\cite{joyce1967classical}
\begin{align}
H(\{\bm s_i\})
=
-J
\sum_{(i,j)\in\mathcal E}
\bm s_i\cdot \bm s_j,
\label{eq:heisenberg-hamiltonian-sm}
\end{align}
with dimensionless coupling $K=\beta J$. The mutual information as a function of
distance can be computed exactly on a tree in the isotropic paramagnetic phase,
where the distribution of a single spin is uniform on the sphere. The
reconstruction method, however, requires a finite alphabet, so the continuous
orientations must be discretized, and the resolution of this discretization
becomes part of the reconstructability problem.

We first derive the distribution of a spin given a neighbouring spin. On a tree
in the isotropic phase, the states along a path form a Markov chain
(Section~\ref{app:path-kernel-ordering}), because the branches attached to the
path are integrated out independently and, by rotational invariance, each branch
contributes a factor that does not depend on the orientation of the spin to
which the branch is attached. The distribution of a spin $\bm s'$ given a
neighbouring spin $\bm s$ is therefore proportional to the Boltzmann factor of
the edge between the two spins, $e^{K\bm s\cdot\bm s'}$. To normalize this
factor, we use spherical coordinates for $\bm s'$ with the polar axis along
$\bm s$, so that $\bm s\cdot\bm s'=\cos\vartheta=w$ and
$d\bm s'=d\varphi\,dw$ with $0\le\varphi<2\pi$ and $-1\le w\le1$. Then
\begin{align}
\int_{S^2}e^{K\bm s\cdot\bm s'}\,d\bm s'
=
2\pi\int_{-1}^{1}e^{Kw}\,dw
=
2\pi\,\frac{e^{K}-e^{-K}}{K}
=
\frac{4\pi\sinh K}{K},
\label{eq:heisenberg-normalization-sm}
\end{align}
and the conditional distribution is the von Mises--Fisher
distribution~\cite{fisher1953dispersion,mardia2009directional}
\begin{align}
Q(\bm s'\mid \bm s)
=
\frac{K}{4\pi\sinh K}
\exp\left(
K\,\bm s\cdot \bm s'
\right).
\label{eq:heisenberg-edge-kernel-sm}
\end{align}

We next find the eigenfunctions of $Q$, which play the role of the
eigenfunctions $f_r$ of Section~\ref{app:path-kernel-ordering}. Acting with $Q$
on a function $g$ on the sphere gives the average of $g(\bm s')$ over the
neighbour,
$(Qg)(\bm s)=\int_{S^2}Q(\bm s'\mid\bm s)\,g(\bm s')\,d\bm s'$. Since $Q$
depends on $\bm s$ and $\bm s'$ only through $\bm s\cdot\bm s'$, the
Funk--Hecke theorem~\cite{atkinson2012spherical} states that every spherical harmonic $Y_{\ell m}$ is an
eigenfunction,
\begin{align}
\int_{S^2}Q(\bm s'\mid\bm s)\,Y_{\ell m}(\bm s')\,d\bm s'
=
\nu_\ell(K)\,Y_{\ell m}(\bm s),
\label{eq:heisenberg-eigen-equation-sm}
\end{align}
with an eigenvalue that depends on $\ell$ but not on $m$,
\begin{align}
\nu_\ell(K)
=
2\pi\int_{-1}^{1}
\frac{K e^{Kw}}{4\pi\sinh K}\,P_\ell(w)\,dw
=
\frac{K}{2\sinh K}
\int_{-1}^{1}e^{Kw}P_\ell(w)\,dw,
\label{eq:heisenberg-funk-hecke-sm}
\end{align}
where $P_\ell$ are the Legendre polynomials. The integral in
Eq.~\eqref{eq:heisenberg-funk-hecke-sm} equals $2\,i_\ell(K)$, where $i_\ell$
are the modified spherical Bessel functions of the first kind, and
$i_0(K)=\sinh K/K$. Therefore
\begin{align}
\nu_\ell(K)
=
\frac{i_\ell(K)}{i_0(K)},
\qquad
\ell=0,1,2,\ldots
\label{eq:heisenberg-spectrum-sm}
\end{align}
For each $\ell$ there are $2\ell+1$ harmonics, $m=-\ell,\ldots,\ell$, so each
eigenvalue $\nu_\ell$ has multiplicity $2\ell+1$. The constant function
$Y_{00}=1/\sqrt{4\pi}$ has $\nu_0=1$, because $Q$ is normalized, and
$0<\nu_\ell(K)<1$ for $\ell\ge1$ and $K>0$.

The first nontrivial eigenvalue follows from
$P_1(w)=w$ in Eq.~\eqref{eq:heisenberg-funk-hecke-sm}. Integration by parts
gives $\int_{-1}^{1}we^{Kw}\,dw=2\cosh K/K-2\sinh K/K^2$, so that
\begin{align}
\nu_1(K)
=
\frac{K}{2\sinh K}
\left(
\frac{2\cosh K}{K}
-
\frac{2\sinh K}{K^2}
\right)
=
\coth K
-
\frac{1}{K}.
\label{eq:heisenberg-langevin-sm}
\end{align}
Since $\nu_1$ is the mean of $w=\bm s\cdot\bm s'$
under Eq.~\eqref{eq:heisenberg-edge-kernel-sm}, $\nu_1$ is also the
correlation of two neighbouring spins. The three Cartesian components of a
spin are combinations of the harmonics with $\ell=1$, so each step along a path
multiplies the conditional mean of the spin by $\nu_1$, such that
$\mathbb E[\bm s_r\mid\bm s_0]=\nu_1(K)^r\,\bm s_0$. Taking the scalar product
with $\bm s_0$ and using $|\bm s_0|=1$ gives the decay of the vector
correlation along a path,
\begin{align}
\langle\bm s_0\cdot\bm s_d\rangle
=
\nu_1(K)^d.
\label{eq:heisenberg-vector-correlation-sm}
\end{align}

We now write the joint distribution of two spins at distance $d$. The
eigenfunctions of Eq.~\eqref{eq:heisenberg-eigen-equation-sm} are orthonormal
on the sphere, so the power $Q^{d}$ has the spectral expansion
\begin{align}
Q^{d}(\bm s_d\mid\bm s_0)
=
\sum_{\ell=0}^{\infty}
\nu_\ell(K)^d
\sum_{m=-\ell}^{\ell}
Y_{\ell m}(\bm s_0)\,Y_{\ell m}^*(\bm s_d),
\label{eq:heisenberg-d-step-spectral-sm}
\end{align}
where $Q^{d}$ is the distribution of $\bm s_d$ given $\bm s_0$ after $d$ steps
of the chain. The addition theorem for spherical harmonics,
\begin{align}
\sum_{m=-\ell}^{\ell}Y_{\ell m}(\bm s)\,Y_{\ell m}^*(\bm s')
=
\frac{2\ell+1}{4\pi}\,P_\ell(\bm s\cdot\bm s'),
\label{eq:heisenberg-addition-theorem-sm}
\end{align}
removes the sum over $m$, so that with $w=\bm s_0\cdot\bm s_d$,
\begin{align}
Q^{d}(\bm s_d\mid\bm s_0)
=
\frac{1}{4\pi}
\sum_{\ell=0}^{\infty}
(2\ell+1)\,
\nu_\ell(K)^d\,
P_\ell(w).
\label{eq:heisenberg-d-step-legendre-sm}
\end{align}
In the isotropic phase each spin is uniform on the sphere with density
$1/(4\pi)$, so the joint density of the two spins is
$Q^{d}(\bm s_d\mid\bm s_0)/(4\pi)$ and the product of the two marginals is
$1/(4\pi)^2$. The ratio of the two is $4\pi\,Q^{d}(\bm s_d\mid\bm s_0)$, which
gives
\begin{align}
F_d(w)
=
\sum_{\ell=0}^{\infty}
(2\ell+1)\,
\nu_\ell(K)^d\,
P_\ell(w).
\label{eq:heisenberg-endpoint-density-sm}
\end{align}
The term with $\ell=0$ equals one and describes independent spins, while the
terms with $\ell\ge1$ describe the dependence, which decays with distance
through the factors $\nu_\ell(K)^d$, as in
Eq.~\eqref{eq:path-spectral-distribution-sm}.

The mutual information then follows from the distribution of $w$. For two
independent uniform spins, the same spherical coordinates as in
Eq.~\eqref{eq:heisenberg-normalization-sm} show that $w$ is uniform on
$[-1,1]$ with density $1/2$, because the area element $d\varphi\,dw$ does not
depend on $w$. For the joint distribution, the density of $w$ is therefore
$F_d(w)/2$. The mutual information is the average of $\log F_d$ under the joint
distribution, which using the above ratio $F_d$ of the densities gives
\begin{align}
I_{\mathrm H}(d)
=
\frac{1}{2}
\int_{-1}^{1}
F_d(w)\log F_d(w)\,dw.
\label{eq:heisenberg-distance-mi-sm}
\end{align}

For direct neighbours, Eq.~\eqref{eq:heisenberg-edge-kernel-sm} gives
$F_1(w)=4\pi Q=K e^{Kw}/\sinh K$, so that
$\log F_1(w)=\log(K/\sinh K)+Kw$. Averaging with the density $F_1(w)/2$, whose
mean is $\nu_1(K)$, gives
\begin{align}
I_1^{(\mathrm H)}
=
\log\frac{K}{\sinh K}
+
K\nu_1(K)
=
K\coth K
-
1
+
\log\frac{K}{\sinh K}.
\label{eq:heisenberg-direct-mi-sm}
\end{align}
For pairs at distance two, the conditional density is the convolution of two
kernels over the intermediate spin $\bm s_1$,
\begin{align}
\int_{S^2}
Q(\bm s_1\mid\bm s_0)\,Q(\bm s_2\mid\bm s_1)\,d\bm s_1
=
\left(\frac{K}{4\pi\sinh K}\right)^2
\int_{S^2}e^{K(\bm s_0+\bm s_2)\cdot\bm s_1}\,d\bm s_1
=
\frac{K\sinh(KR)}{4\pi R\sinh^2K},
\label{eq:heisenberg-convolution-sm}
\end{align}
where $R=|\bm s_0+\bm s_2|=\sqrt{2+2w}$. Multiplying by $4\pi$ gives
\begin{align}
F_2(w)
=
\frac{K\sinh\left(K\sqrt{2+2w}\right)}
{\sqrt{2+2w}\,\sinh^2K}.
\label{eq:heisenberg-distance-two-kernel-sm}
\end{align}
Substituting Eq.~\eqref{eq:heisenberg-distance-two-kernel-sm} into
Eq.~\eqref{eq:heisenberg-distance-mi-sm} and changing the variable to
$R=\sqrt{2+2w}$, with $dw=R\,dR$, gives
\begin{align}
I_2^{(\mathrm H)}
=
\frac{K}{2\sinh^2 K}
\int_0^2
\sinh(KR)\,
\log\left[
\frac{K\sinh(KR)}{R\sinh^2K}
\right]dR.
\label{eq:heisenberg-indirect-mi-sm}
\end{align}
Since the states along a path form a Markov chain, the data processing
inequality gives $I_2^{(\mathrm H)}\le I_1^{(\mathrm H)}$, and the inequality is
strict for every finite $K>0$ because the kernel is strictly positive and not
constant. The information of direct neighbours therefore exceeds that of pairs
at distance two throughout the isotropic phase.

For weak coupling, $\nu_1(K)=K/3+\mathcal O(K^3)$ and
$\nu_\ell(K)=\mathcal O(K^\ell)$, so that the $\ell=1$ term with multiplicity
three dominates Eq.~\eqref{eq:path-information-spectrum-sm},
\begin{align}
I_{\mathrm H}(d)
\simeq
\frac{3}{2}
\left(
\frac{K}{3}
\right)^{2d},
\qquad
I_1^{(\mathrm H)}
\simeq
\frac{K^2}{6},
\qquad
I_2^{(\mathrm H)}
\simeq
\frac{K^4}{54}.
\label{eq:heisenberg-weak-information-scales-sm}
\end{align}
If the orientations were observed exactly and encoded without a finite alphabet
cost, Eq.~\eqref{eq:sampling-window-sm} then gives the high temperature bounds
$T_{\min}^{(\mathrm H)}\simeq6\mu(E)/K^2$ and
$T_{\max}^{(\mathrm H)}\simeq54\mu(E)/K^4$.

However, in practice the reconstruction uses discretized observations, and while the alphabet size
$q$ of the Potts model is a property of the dynamics, the alphabet size here is
set by the resolution of the observations. We discretize each Cartesian
component $s_i^{x}$, $s_i^{y}$ and $s_i^{z}$ of every spin independently into $B$
bins of equal width,
\begin{align}
A_b
=
\left[
-1+\frac{2(b-1)}{B},\;
-1+\frac{2b}{B}
\right],
\qquad
b=1,\ldots,B.
\label{eq:heisenberg-component-bin-sm}
\end{align}
The three binned components form three observation matrices with alphabet size
$B$, which share one candidate graph. The score of a pair is the sum of the
three RMIs, one for each component, and the cost of an edge is $\mu(E)$ as
before. This score is not the RMI of the binned vectors, because the three
components of one spin are dependent through $|\bm s_i|=1$, but the score is a
valid description length of the three matrices.

In the isotropic phase, each component of a single spin is uniform on $[-1,1]$
with density $1/2$, so every bin has probability $1/B$. For the $z$ components
$z$ and $z'$ of two spins at distance $d$, averaging the addition theorem over
the two azimuthal angles keeps only the terms with $m=0$, so that the joint
density of $z$ and $z'$ is
$\tfrac14\sum_\ell(2\ell+1)\nu_\ell(K)^dP_\ell(z)P_\ell(z')$. The probability
that the two components fall in bins $A_b$ and $A_{b'}$ is therefore
\begin{align}
P_{bb'}^{(B)}(d)
=
\frac{1}{4}
\sum_{\ell=0}^{\infty}
(2\ell+1)\,
\nu_\ell(K)^d
\left[
\int_{A_b} P_\ell(z)\,dz
\right]
\left[
\int_{A_{b'}} P_\ell(z')\,dz'
\right],
\label{eq:heisenberg-component-binned-probability-sm}
\end{align}
and the mutual information of one binned component is
\begin{align}
I_B^{(1)}(d)
=
\sum_{b,b'=1}^{B}
P_{bb'}^{(B)}(d)
\log
\left[
B^2P_{bb'}^{(B)}(d)
\right].
\label{eq:heisenberg-component-binned-mi-sm}
\end{align}
By isotropy, the three components contribute equally, so the information per
observation of the score is
\begin{align}
I_B^{(\mathrm H)}(d)
=
3\, I_B^{(1)}(d).
\label{eq:heisenberg-binned-information-sm}
\end{align}

The score of a pair is the sum of three RMIs, one for each Cartesian component,
\begin{align}
\phi_{ij}^{(B)}
=
\sum_{c\in\{x,y,z\}}
\RMI\!\left(\bm x_i^{c},\bm x_j^{c}\right),
\label{eq:heisenberg-binned-score-sm}
\end{align}
where $\bm x_i^{c}$ is the binned sequence of component $c$ of spin $i$. Each
term has alphabet size $B$, so Eq.~\eqref{eq:rmi-asymptotic-sm} applies to each
term with $S=B$, and the three expansions add,
\begin{align}
\phi_{ij}^{(B)}
=
T I_B^{(\mathrm H)}(d_{ij})
-
c_B\log T
+
a_B
+
\mathcal O\!\left(T^{-1}\right),
\label{eq:heisenberg-binned-score-expansion-sm}
\end{align}
with $I_B^{(\mathrm H)}$ of Eq.~\eqref{eq:heisenberg-binned-information-sm} and
the constants
\begin{align}
c_B
=
3c_S\big|_{S=B}
=
\frac{3(B-1)^2}{2},
\qquad
a_B
=
3a_S\big|_{S=B}.
\label{eq:heisenberg-binned-constants-sm}
\end{align}
The cost of an edge is $\mu(E)$, as for a single RMI, so each sampling bound
solves
\begin{align}
T I
-
c_B\log T
=
\mu(E)
-
a_B,
\label{eq:heisenberg-binned-boundary-equation-sm}
\end{align}
which has the form of Eq.~\eqref{eq:finite-alphabet-boundary-equation} with
$c_S$ and $a_S$ replaced by $c_B$ and $a_B$. The same steps as in
Section~\ref{app:finite-alphabet-corrections} give the large sample solution
\begin{align}
T_\star^{(\mathrm H)}(I,B)
=
-
\frac{c_B}{I}
W_{-1}
\left\{
-
\frac{I}{c_B}
\exp\left[
-\frac{\mu(E)-a_B}{c_B}
\right]
\right\},
\label{eq:heisenberg-binned-lambert-sm}
\end{align}
and the sampling bounds
\begin{align}
T_{\min}^{(\mathrm H,B)}
=
T_\star^{(\mathrm H)}\!\left(I_B^{(\mathrm H)}(1),B\right),
\qquad
T_{\max}^{(\mathrm H,B)}
=
T_\star^{(\mathrm H)}\!\left(I_B^{(\mathrm H)}(2),B\right).
\label{eq:heisenberg-binned-window-sm}
\end{align}
The number of bins $B$ affects the bounds of
Eq.~\eqref{eq:heisenberg-binned-window-sm} in two opposite ways, through the
information $I_B^{(\mathrm H)}(d)$ and through the cost $c_B\log T$.

To understand the first effect, let $z$ and $z'$ be the same Cartesian component
of two spins at distance $d$, and let $b(z)$ be the index of the bin of
Eq.~\eqref{eq:heisenberg-component-bin-sm} that contains $z$. We denote by
$I_\infty^{(1)}(d)$ the mutual information of the continuous pair $(z,z')$. The
bin index $b(z)$ is a function of $z$, and $b(z')$ is a function of $z'$, so
the four variables form the Markov chain $b(z)\to z\to z'\to b(z')$. Since the data
processing inequality states that processing a variable cannot increase the information that the variable carries about another variable (i.e., information decays along the Markov chain), we have that
\begin{align}
I_B^{(1)}(d)
=
I\!\left[b(z);b(z')\right]
\le
I(z;z')
=
I_\infty^{(1)}(d).
\label{eq:heisenberg-binning-dpi-sm}
\end{align}
Binning can therefore only lose information. The same argument compares two
binnings when every bin of the coarser binning is a union of bins of the finer
binning, which holds when the finer $B$ is a multiple of the coarser $B$, as
for $B=2,4,8$. The coarse index is then a function of the fine index, so that
\begin{align}
I_{2}^{(1)}(d)
\le
I_{4}^{(1)}(d)
\le
I_{8}^{(1)}(d)
\le
I_\infty^{(1)}(d),
\label{eq:heisenberg-binning-nested-sm}
\end{align}
with $I_B^{(1)}(d)\to I_\infty^{(1)}(d)$ as $B\to\infty$. Since
$I_B^{(\mathrm H)}=3I_B^{(1)}$ by Eq.~\eqref{eq:heisenberg-binned-information-sm},
finer binning raises both $I_B^{(\mathrm H)}(1)$ and $I_B^{(\mathrm H)}(2)$
towards $3I_\infty^{(1)}(1)$ and $3I_\infty^{(1)}(2)$. (For a binning that is not
a refinement of the coarser one, such as $B=6$ compared with $B=4$, the ordering
in Eq.~\eqref{eq:heisenberg-binning-nested-sm} is not guaranteed.)

\begin{figure}
        \centering
        \includegraphics[width=\linewidth]{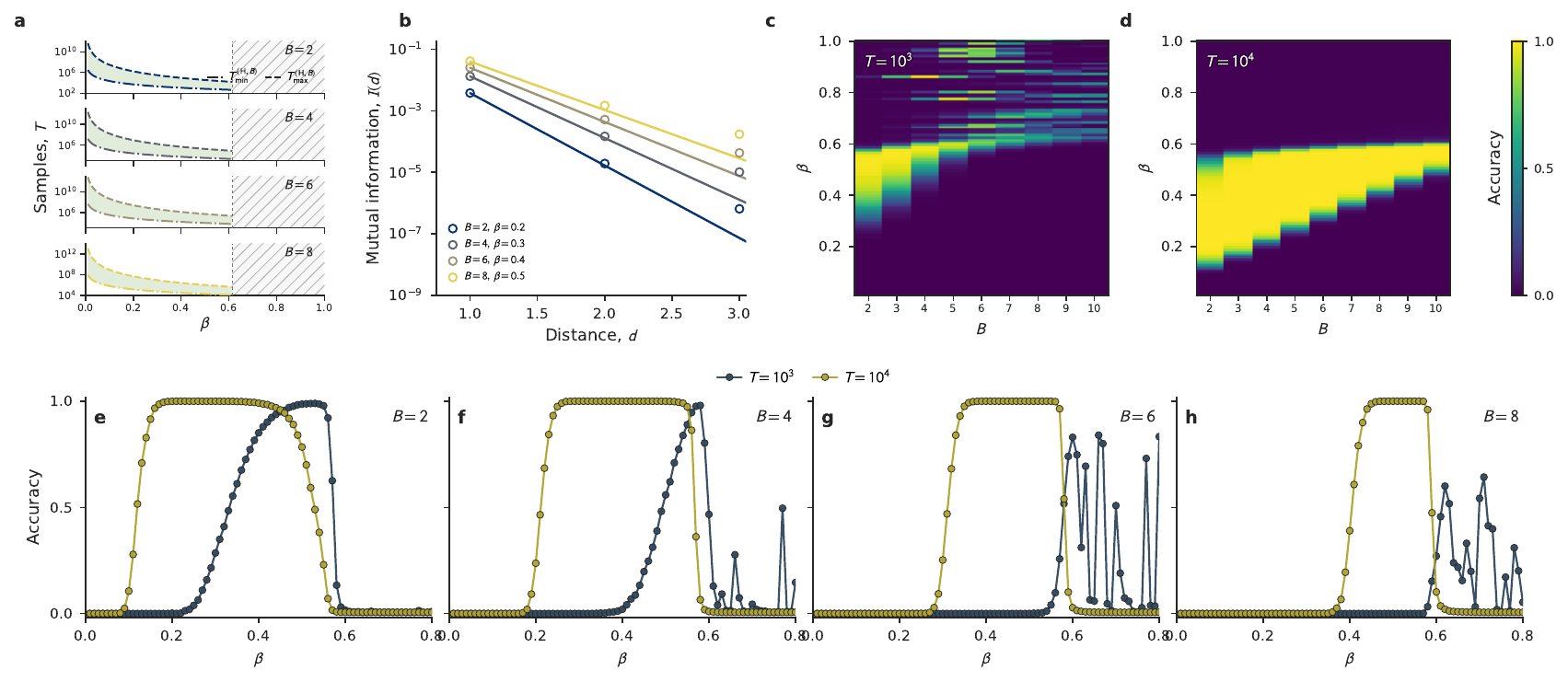}
\caption{\textbf{Reconstructability of equilibrium Heisenberg dynamics.}
\textbf{a,} Predicted sampling bounds $T_{\min}^{(\mathrm H,B)}$ and
$T_{\max}^{(\mathrm H,B)}$ for $B=2,4,6,8$ bins per Cartesian component, from
the binned information scales of Eq.~\eqref{eq:heisenberg-binned-information-sm}
and the finite alphabet condition of
Eq.~\eqref{eq:finite-alphabet-boundary-equation} with $a_B=0$. Reconstruction is expected
between the two bounds, and increasing $B$ retains more information from the
continuous orientations while moving the window to larger $T$. The grey hatched
region marks couplings beyond the stability limit of the
isotropic solution (Eq.~\eqref{eq:heisenberg-stability-sm}), where the isotropic prediction does not apply.
\textbf{b,} Mutual information as a function of graph distance. Symbols show the
mutual information measured from stationary configurations after binning, and
solid lines show the binned prediction of
Eq.~\eqref{eq:heisenberg-binned-information-sm}. Direct neighbours carry more
information than pairs at distance two as expected.
\textbf{c,d,} Reconstruction accuracy as a function of $\beta$ and $B$ for
$T=10^3$ (\textbf{c}) and $T=10^4$ (\textbf{d}). Accuracy is high within a
finite band, which moves when $T$ increases. For $T=10^3$, the accuracy
fluctuates at large $B$ close to the ordered regime.
\textbf{e--h,} Reconstruction accuracy as a function of $\beta$ for
$B=2,4,6,8$, for $T=10^3$ (blue) and $T=10^4$ (yellow). For coarse bins the
window is broad and smooth, while for finer bins the window moves to larger $T$
and the fluctuations seen in panel \textbf{c} appear.}
\label{fig:sm-heisenberg}
\end{figure}

The second effect follows from writing
Eq.~\eqref{eq:heisenberg-binned-boundary-equation-sm} as
\begin{align}
T_\star^{(\mathrm H)}
=
\frac{\mu(E)+c_B\log T_\star^{(\mathrm H)}-a_B}{I},
\label{eq:heisenberg-bound-ratio-sm}
\end{align}
with $I=I_B^{(\mathrm H)}(1)$ for the lower bound and
$I=I_B^{(\mathrm H)}(2)$ for the upper bound. Increasing $B$ changes both the
numerator and the denominator of Eq.~\eqref{eq:heisenberg-bound-ratio-sm}. The
denominator increases, but by Eq.~\eqref{eq:heisenberg-binning-nested-sm} the
denominator cannot exceed the continuous limit $3I_\infty^{(1)}(d)$. Meanwhile, the
numerator contains the net cost $c_B\log T-a_B$, which for a single component is
$c_S\log T-a_S$ with $S=B$, and the score of
Eq.~\eqref{eq:heisenberg-binned-score-sm} carries three times this value. The
net cost therefore keeps growing, approximately as $B^2$, as long as
$T\gg B^2$, which is the condition for the expansion of
Eq.~\eqref{eq:rmi-asymptotic-sm} to hold. At small $B$, a finer binning can
raise $I$ enough to offset the larger cost, while at large $B$ the information
has nearly reached the continuous limit and only the cost grows, so that both
bounds move to larger $T$. Supplementary Fig.~\ref{fig:sm-heisenberg}a shows
this shift for $B=2,4,6,8$.

Unlike $q$ in the Potts model, $B$ changes only the resolution at which the
dynamics is observed and not the dynamics itself. The range of couplings in
which reconstruction is possible is therefore set by the same correlations and
the same ordering transition for every $B$. On a locally tree-like network,
this transition lies where the isotropic solution loses stability,
\begin{align}
(\kappa-1)\,\nu_1(K)
=
1,
\label{eq:heisenberg-stability-sm}
\end{align}
which gives $K\simeq0.51$ for the Erd\H{o}s--R\'enyi network with
$\langle k\rangle=6$. We simulate equilibrium Heisenberg dynamics on the same Erd\H{o}s--R\'enyi
network with Metropolis--Hastings updates of single spins, where for each $\beta$ we
discard the transient, sample stationary configurations, bin the components as
described above, and reconstruct the network. Supplementary Fig.~\ref{fig:sm-heisenberg}a
shows the predicted bounds of Eq.~\eqref{eq:heisenberg-binned-window-sm} for
$B=2,4,6,8$. Finer bins retain more of the dependence between orientations,
while the larger cost $c_B$ moves the reconstructability window to larger $T$ around the same range
of $\beta$.

Supplementary Fig.~\ref{fig:sm-heisenberg}b shows that the measured mutual
information agrees with the binned prediction in the isotropic regime and
decreases with distance, so that the dependence relevant for reconstruction is
again ordered by graph distance after discretization.
Supplementary Fig.~\ref{fig:sm-heisenberg}c,d shows the accuracy as a function
of $\beta$ and $B$. For $T=10^4$, accuracy is high within a smooth band, and a
finer binning requires more observations without shifting the range of $\beta$
in which reconstruction is possible. This differs from the Potts case, where
changing $q$ changes the dynamics, while here the process is the same for all
$B$ and the loss of accuracy at large $\beta$ is set by the same ordering
transition. For $T=10^3$, the accuracy fluctuates at large $B$ close to the
ordered regime, and the same fluctuations appear as noisy peaks in the cuts of
Supplementary Fig.~\ref{fig:sm-heisenberg}e--h. A possible cause for these fluctuations is that fixed Cartesian bins are not rotationally invariant, so once
the rotational symmetry is broken, the orientation of the magnetization relative to the bin edges changes the binned dependence between neighbours. This asymmetric effect is not accounted for in the isotropic theory.

\clearpage
\section{Additional analytical remarks}
\label{app:additional-analysis}

\subsection{General structural priors and dependence scores}
\label{app:general-priors-scores}

Consider a structural code that depends on a candidate graph only through the
number of edges, $\mathcal L(G')=\mathcal L(E')$, with marginal cost
\begin{align}
\mu(E')
=
\mathcal L(E'+1)-\mathcal L(E').
\label{eq:general-marginal-cost-sm}
\end{align}
Assume also that the description length decomposes over the edges of the
candidate graph,
\begin{align}
\mathcal L_{\mathrm{tot}}(G')
=
\mathcal L_0(\mathbf X)
+
\mathcal L(E')
-
\sum_{(i,j)\in\mathcal E'}
\phi_{ij},
\label{eq:general-objective-sm}
\end{align}
where $\phi_{ij}$ is a pairwise dependence score. The RMI corresponds to
$\phi_{ij}=\RMI(\bm x_i,\bm x_j)$, while the argument below requires only that
the score grows linearly with the number of observations,
\begin{align}
\phi_{ij}
=
T\bar I_{ij}
+
o(T),
\label{eq:general-score-extensive-sm}
\end{align}
for some dependence per observation $\bar I_{ij}\ge0$. For the RMI,
$\bar I_{ij}$ is the large $T$ limit of the plug-in mutual information
$I_{ij}$, that is the mutual information of the stationary pair distribution
(Section~\ref{app:bethe}).

As in Section~\ref{app:reconstructability-window}, removing a true edge
$(i,j)\in\mathcal E$ from the true graph changes the description length by
\begin{align}
\Delta\mathcal L_{\mathrm{remove}}
=
\phi_{ij}
-
\mu(E-1),
\label{eq:general-remove-sm}
\end{align}
while adding a pair $(i,j)\notin\mathcal E$ changes the description length by
\begin{align}
\Delta\mathcal L_{\mathrm{add}}
=
\mu(E)
-
\phi_{ij}.
\label{eq:general-add-sm}
\end{align}
The true graph is stable against single edge changes when both quantities are
positive for every pair. Dividing by $T$ and keeping the leading terms of
Eq.~\eqref{eq:general-score-extensive-sm} gives
\begin{align}
\max_{(i,j)\notin\mathcal E} \bar I_{ij}
<
\frac{\mu(E)}{T},
\qquad
\frac{\mu(E-1)}{T}
<
\min_{(i,j)\in\mathcal E} \bar I_{ij}.
\label{eq:general-local-stability-sm}
\end{align}
For the uniform prior, $\mu(E-1)-\mu(E)=\mathcal O(E^{-1})$ by
Eq.~\eqref{eq:marginal-cost-difference-sm}, so that
Eq.~\eqref{eq:general-local-stability-sm} reduces to
Eq.~\eqref{eq:i1-i2-reconstructability-sm} in sparse networks. The prior enters
only through the marginal cost at the true number of edges, and the score
enters only through the dependence per observation $\bar I_{ij}$. If the
marginal cost were nondecreasing in $E'$, local stability would also imply
global optimality, because the description length of the best graph with $E'$
edges would then be a convex function of $E'$. The marginal cost of the uniform
prior decreases slowly with $E'$, so we use only the local condition.

The first consequence of Eq.~\eqref{eq:general-local-stability-sm} is that
the prior sets the position of the window but not the width of the window, since $T_{\min}=\mu(E)/I_1$ and $T_{\max}=\mu(E)/I_2$ give
$\log(T_{\max}/T_{\min})=\log(I_1/I_2)$, which is set by the dynamics.

A second consequence is that every score that satisfies Eq.~\eqref{eq:general-score-extensive-sm}
gives the same leading-order reconstructability window, even while the scores differ in their treatment of
independent pairs. For an independent pair, $2TI_{ij}$ follows asymptotically
a $\chi^2$ distribution with $(S-1)^2$ degrees of freedom. With the plug-in
score $\phi_{ij}=TI_{ij}$ and a cost $\mu(E)$ that does not grow with $T$, a statistically
independent pair is therefore included as an edge with the probability
$\Pr[\chi^2_{(S-1)^2}>2\mu(E)]$, which does not vanish as $T$ grows. Meanwhile, the RMI subtracts the cost
$c_S\log T$, so the expected RMI of an independent pair becomes negative
(Eq.~\eqref{eq:rmi-independent-sm}) and the probability of including the independent pair vanishes as $T$ grows.

A third consequence is that the same reconstruction window applies to methods that select pairs by a significance
test of independence. A test at significance level $\epsilon$ includes a pair $(i,j)$ in the graph when
$2TI_{ij}$ exceeds the quantile $\chi^2_{(S-1)^2,1-\epsilon}$, which
corresponds to the threshold
\begin{align}
\theta_{\mathrm{test}}(T)
=
\frac{\chi^2_{(S-1)^2,1-\epsilon}}{2T}
\label{eq:significance-threshold-sm}
\end{align}
on $I_{ij}$. In both cases above, the threshold
vanishes as $T$ grows, as is the case for $\theta(T)=\mu(E)/T$, so that pairs at distance $d=2$ are included as edges once $T > \chi^2_{(S-1)^2,1-\epsilon}/(2I_2)$.

The upper bound $T_{\max}$ arises from how the cost of an edge compares with its pairwise score as $T$ grows. Suppose that the cost of one edge is
$\mu_T(E)$, which may depend on the number of observations $T$. A pair $(i,j)$ with
dependence $\bar I_{ij}$ per observation is then included when
$T\bar I_{ij}>\mu_T(E)$, that is when
\begin{align}
\bar I_{ij}
>
\theta_T
=
\frac{\mu_T(E)}{T}.
\label{eq:general-threshold-T-sm}
\end{align}
For the uniform prior of the main text, $\mu_T(E)=\mu(E)$ does not depend on
$T$, so $\theta_T=\mu(E)/T$ tends to zero as $T$ grows. Every pair with
$\bar I_{ij}>0$, including every pair at distance two, therefore eventually
lies above the threshold, which gives $T_{\max}$.

Now, consider an edge cost term that grows as a power of the
number of observations,
\begin{align}
\mu_T(E)
\propto
T^{\zeta},
\qquad
\theta_T
\propto
T^{\zeta-1}.
\label{eq:general-power-cost-sm}
\end{align}
For $\zeta<1$, the threshold still tends to zero, so pairs at distance two are
eventually included and $T_{\max}$ remains. This case contains the penalty
$c_S\log T$ of the Bayesian information criterion, which grows more slowly than
any power of $T$, as well as the RMI itself, whose cost
$\mu(E)+c_S\log T-a_S$ of Eq.~\eqref{eq:finite-alphabet-resolution-scale}
grows only logarithmically. For $\zeta>1$, the threshold grows without bound, so
true edges are also eventually excluded. Only for $\zeta=1$, with
$\mu_T(E)=T\widetilde\mu$ for a constant $\widetilde\mu$, does the threshold
$\theta_T=\widetilde\mu$ not depend on $T$, and the reconstructability
condition becomes
\begin{align}
I_2
<
\widetilde\mu
<
I_1.
\label{eq:general-fixed-threshold-window-sm}
\end{align}
When $\widetilde\mu$ satisfies Eq.~\eqref{eq:general-fixed-threshold-window-sm},
increasing $T$ only narrows the distributions of the empirical $I_{ij}$ around
$I_1$ and $I_2$, so that the reconstruction improves with $T$ and no upper
bound appears. This case corresponds to methods that keep the pairs whose
estimated mutual information exceeds a fixed value. The window in $T$ is then
replaced by a window in $\widetilde\mu$, and choosing $\widetilde\mu$ inside
the window requires knowing $I_1$ and $I_2$, which depend on the dynamics.

But it is important to note that a cost proportional to $T$ is also no longer a structural prior. In this case, the
structural description length of a graph with $E'$ edges would grow as
$T\widetilde\mu E'$, so the prior probability $e^{-\mathcal L(G')}$ of the
graph would then depend on the number of observations rather than on the graph alone.

Finally, the criterion above applies to methods that depend on
unconditional pairwise dependence scores, while methods that score conditional
dependence behave differently. For example, the graphical lasso identifies edges
through the nonzero entries of a penalized precision
matrix~\cite{friedman2008sparse}, while nodewise regression, including the
logistic version for Ising models, identifies edges through conditional regression
coefficients~\cite{meinshausen2006high,ravikumar2010high}. To compare these methods with the criterion above, let $\widehat w_{ij}$ be the
estimated conditional coefficient of the pair $(i,j)$, that is the entry of the
precision matrix or the regression coefficient, and let $\bar w_{ij}$ be the
value to which $\widehat w_{ij}$ converges as $T\to\infty$. The coefficient
$\bar w_{ij}$ plays the role that $\bar I_{ij}$ plays for unconditional scores.
The estimate fluctuates around $\bar w_{ij}$ by an amount of order $T^{-1/2}$,
and a pair is included when $|\widehat w_{ij}|$ exceeds a penalty $\lambda_T$.
Typical choices of the penalty decrease with $T$ more slowly than the
fluctuations, for example $\lambda_T\propto\sqrt{\log N/T}$, so that
\begin{align}
T^{-1/2}
\ll
\lambda_T
\to
0.
\label{eq:conditional-penalty-scaling-sm}
\end{align}

When the assumed conditional model is correct, every non-edge has
$\bar w_{ij}=0$, because two nodes that do not interact are independent once
the states of the other nodes are known. The estimate $|\widehat w_{ij}|$ of a
non-edge is then of order $T^{-1/2}$, which by
Eq.~\eqref{eq:conditional-penalty-scaling-sm} stays below $\lambda_T$ for every
large $T$, while every true edge has $|\bar w_{ij}|>0$ and eventually exceeds
$\lambda_T$. Non-edges are therefore never mistakenly included as edges at large $T$, and no upper
bound on the number of samples arises.

When the assumed model is misspecified, however, the estimator converges to the distribution within this assumed family that is closest to the true distribution in terms of
Kullback--Leibler divergence~\cite{white1982maximum}. The coefficients
$\bar w_{ij}$ for this closest distribution are in general not zero for non-edges,
as the assumed family cannot represent the true conditional structure.
Since $\lambda_T\to0$, the penalty eventually falls below $|\bar w_{ij}|$ for
such a non-edge, which is then included incorrectly once $T$ is large enough that
$\lambda_T<|\bar w_{ij}|$. The upper bound can therefore reappear at a value of
$T$ which is set by the size of $|\bar w_{ij}|$ for the strongest non-edges.

The lower bound $T_{\min}$ is present in all cases, since every method needs
enough observations for the dependence of true edges to exceed statistical
fluctuations and the threshold. Conditional methods therefore avoid $T_{\max}$
through an assumption on the form of the process that generates the data,
while the MDL method built purely based on correlations does not require such an assumption. Meanwhile, pruning steps based on the data processing inequality, such as
ARACNE~\cite{margolin2006aracne}, remove the weakest edge of every triangle of
selected pairs, which removes indirect dependence without a model of the
dynamics. This pruning is asymptotically exact when the effect of cycles is
negligible~\cite{margolin2006aracne}, but on networks with short cycles the
pruning necessarily removes true edges. When two nodes share several
neighbours, their indirect dependence can also exceed that of a true edge within the
same triangle, so that the true edge is removed while the indirect pair is kept. Pruning in this manner therefore trades the upper reconstructability bound for an assumption on the local structure of the network, and we do not treat the impact of such assumptions here, as they correspond to an informative prior on the network structure.

\subsection{Accuracy, separability and exact recovery}
\label{app:accuracy-separability-recovery}

Equation~\eqref{eq:i1-i2-reconstructability-sm} is written in terms of the
typical scales $I_1$ and $I_2$, but in finite networks and at finite $T$, the
values of $I_{ij}$ are distributed with some variability over the node pairs at each distance. We denote by
$f_d(I)$ and $F_d(I)$ the probability density and the cumulative distribution of
$I_{ij}$ over pairs at shortest-path distance $d$ (and, where relevant, over
sampling realizations). We let $n_d$ be the number of pairs at distance $d$, with
$n_1=E$ and $\sum_dn_d=\Omega$.

A rule that selects all pairs with $I_{ij}>\theta$ has the expected numbers of
true positives, false negatives and false positives
\begin{align}
\mathrm{TP}
=
E\left[1-F_1(\theta)\right],
\qquad
\mathrm{FN}
=
E\,F_1(\theta),
\qquad
\mathrm{FP}
=
\sum_{d\ge2}
n_d\left[1-F_d(\theta)\right].
\label{eq:tp-fn-fp-sm}
\end{align}
The fraction of correctly classified pairs is then
\begin{align}
\mathrm{Acc}_{\mathrm{raw}}(\theta)
=
1
-
\frac{\mathrm{FN}+\mathrm{FP}}{\Omega}
=
1
-
\frac{E}{\Omega}F_1(\theta)
-
\sum_{d\ge2}
\frac{n_d}{\Omega}\left[1-F_d(\theta)\right],
\label{eq:raw-pairwise-accuracy-sm}
\end{align}
which is dominated by true negatives in sparse networks, as in other strongly
imbalanced classification
problems~\cite{davis2006relationship,saito2015precision}. The reconstruction
accuracy of Eq.~\eqref{eq:accuracy-main} is chosen so as to ignore pairs that are absent from
both graphs, avoiding this issue. The number of differing entries of the two adjacency matrices is
$\mathrm{FP}+\mathrm{FN}$ and the total number of edges in the two graphs is
$2\,\mathrm{TP}+\mathrm{FP}+\mathrm{FN}$, so that the accuracy equals the F1
score $2\,\mathrm{TP}/(2\,\mathrm{TP}+\mathrm{FP}+\mathrm{FN})$. With
Eq.~\eqref{eq:tp-fn-fp-sm},
\begin{align}
\mathrm{Acc}(\theta)
=
\frac{2\left[1-F_1(\theta)\right]}
{2-F_1(\theta)+\sum_{d\ge2}(n_d/E)\left[1-F_d(\theta)\right]}.
\label{eq:accuracy-distributions-sm}
\end{align}
For $T>T_{\max}$, true edges and pairs at distance two are all
included as edges, so $F_1(\theta)\simeq F_2(\theta)\simeq0$, while pairs at larger
distances are still rejected, so that the accuracy approaches
$2E/(2E+n_2)$. On a locally tree-like network, the number of pairs at distance
two is $n_2\simeq\sum_ik_i(k_i-1)/2$, so that
\begin{align}
\frac{n_2}{E}
\simeq
\frac{\langle k^2\rangle-\langle k\rangle}{\langle k\rangle}
=
\kappa-1,
\label{eq:distance-two-count-sm}
\end{align}
and the accuracy approaches $2/(\kappa+1)$, which is $0.25$ for the
Erd\H{o}s--R\'enyi network with $\langle k\rangle=6$.

Since the mutual information decreases with distance, the dominant false
positives are pairs at distance two, and the error is determined by the
overlap of $f_1(I)$ and $f_2(I)$. We quantify this overlap by the separability
\begin{align}
\mathcal D
=
\frac{
I_1-I_2
}{
\sqrt{\sigma_1^2+\sigma_2^2}
},
\label{eq:separability-sm}
\end{align}
where $I_d$ and $\sigma_d^2$ are the mean and variance of $f_d(I)$. If $X$ and
$Y$ are independent draws from $f_1$ and $f_2$, the area under the receiver
operating characteristic curve (AUC) for ranking edges above pairs at distance
two is $\mathrm{AUC}=\Pr[X>Y]$~\cite{fawcett2006introduction}. The difference
$Z=X-Y$ has mean $I_1-I_2$ and variance $\sigma_1^2+\sigma_2^2$, and the
Cantelli inequality~\cite{boucheron2013concentration}
gives $\Pr[Z\le0]\le(\sigma_1^2+\sigma_2^2)/[\sigma_1^2+\sigma_2^2+(I_1-I_2)^2]$,
so that
\begin{align}
\mathrm{AUC}
\ge
\frac{\mathcal D^2}{1+\mathcal D^2}.
\label{eq:auc-bound-sm}
\end{align}
The above bound is conservative, but indicates that a good ranking of the node pairs requires the gap
$I_1-I_2$ to be large compared with the widths of the two distributions.

For the paramagnetic Ising case at zero magnetization, the empirical correlation
$\widehat C=T^{-1}\sum_ts_i^{(t)}s_j^{(t)}$ of $T$ independent samples has
variance $(1-C^2)/T$, because $s_is_j=\pm1$ has mean $C$. The derivative of
Eq.~\eqref{eq:ising-distance-mi-sm} is
\begin{align}
\frac{d\Psi}{dC}
=
\frac12\log\frac{1+C}{1-C}
=
\operatorname{artanh}C,
\label{eq:ising-mi-derivative-sm}
\end{align}
so the delta method~\cite{van2000asymptotic} gives
\begin{align}
\sigma_{d,\mathrm{stat}}^2
\simeq
\operatorname{artanh}^2[C(d)]\,
\frac{1-C(d)^2}{T}
\simeq
\frac{C(d)^2\left[1-C(d)^2\right]}{T},
\label{eq:ising-information-variance-sm}
\end{align}
where the second form holds for weak correlation. The delta method requires
$C(d)\sqrt T\gg1$, and correlated samples, such as successive configurations of
a Markov chain, increase the variance by the integrated autocorrelation time.
With $I(d)\simeq C(d)^2/2$ and $C(2)=C(1)^2$, the separability is
\begin{align}
\mathcal D
\simeq
\frac{\sqrt T}{2}
\,
\frac{
C^2-C^4
}{
\sqrt{
C^2\left(1-C^2\right)+C^4\left(1-C^4\right)
}
},
\label{eq:ising-separability-sm}
\end{align}
where $C=C(1)$. At weak coupling we have that $\mathcal D\simeq\sqrt T\,C/2$, so the gap is
small compared with the sampling noise unless $T\gg4/C^2$.

Equation~\eqref{eq:ising-separability-sm} grows as $\sqrt T$, so that the AUC
approaches one and, at large $T$, almost every true edge has a larger $I_{ij}$
than almost every pair at distance two. A method that keeps exactly the $E$
pairs with the largest $I_{ij}$ would therefore recover the network at large
$T$. The MDL method, however, does not know the true value of $E$, and keeps every pair
whose RMI exceeds the marginal cost
(Eq.~\eqref{eq:rmi-edge-condition-methods}). Thus, to leading order,
the number of selected pairs is given by
\begin{align}
\widehat E
\simeq
E\left[1-F_1(\theta)\right]
+
n_2\left[1-F_2(\theta)\right],
\qquad
\theta
=
\frac{\mu(E)}{T}.
\label{eq:selected-edge-count-sm}
\end{align}
Below $T_{\max}$, the threshold $\theta$ lies above $I_2$, so
$F_2(\theta)\simeq1$ and $\widehat E\simeq E$. Meanwhile, above $T_{\max}$ the threshold
lies below $I_2$, so $F_2(\theta)\simeq0$ and $\widehat E\simeq E+n_2$. The
extra $n_2$ pairs are the pairs at distance two, which are ranked below the
true edges in terms of correlation but still share enough information to be included as edges. The upper bound of the reconstructability window is
therefore set by the number of edges that the threshold allows for, and not by the
ranking of the pairs (which remains correct).

We can also consider exact recovery, which is a stronger assumption than high accuracy, since every true edge must lie
above the threshold and every non-edge below the threshold. Treating the values of
$I_{ij}$ of different pairs as independent, the probability of exact recovery is
\begin{align}
P_\star(\theta)
=
\left[1-F_1(\theta)\right]^E
\prod_{d\ge2}
\left[F_d(\theta)\right]^{n_d},
\label{eq:exact-recovery-probability-sm}
\end{align}
which has the structure of Poisson approximations for rare dependent
events~\cite{arratia1989two}. For small error probabilities,
$\log(1-x)\simeq-x$ gives
\begin{align}
\log P_\star(\theta)
\simeq
-
E\,F_1(\theta)
-
\sum_{d\ge2}
n_d\left[1-F_d(\theta)\right],
\label{eq:exact-recovery-log-sm}
\end{align}
which is the negative of the expected number of misclassified pairs. Exact recovery
therefore requires this expected number to be much smaller than one, which is
a stronger requirement than the small error rate above. A similar distinction between
high average accuracy and exact recovery of the support appears for sparse model
selection and graphical model
recovery~\cite{wainwright2009sharp,santhanam2012information}.

Keeping only the false positives at distance two and setting the derivative of
Eq.~\eqref{eq:exact-recovery-log-sm} with respect to $\theta$ to zero gives the
threshold $\theta^\star$ that maximizes $P_\star$,
\begin{align}
E\,f_1(\theta^\star)
=
n_2\,f_2(\theta^\star).
\label{eq:optimal-threshold-sm}
\end{align}
Dividing Eq.~\eqref{eq:optimal-threshold-sm} by $E\,f_2(\theta^\star)$ and
using $n_2\simeq(\kappa-1)E$ from Eq.~\eqref{eq:distance-two-count-sm} gives
\begin{align}
\frac{f_1(\theta^\star)}{f_2(\theta^\star)}
=
\frac{n_2}{E}
\simeq
\kappa-1,
\label{eq:optimal-threshold-ratio-sm}
\end{align}
so that at the optimal threshold the density of true edges is $\kappa-1$ times
the density of pairs at distance two. Without the factor $\kappa-1$ (i.e., for equal numbers of true edges and competing distance two pairs), the condition gives
$f_1=f_2$. Since $f_1$ is centered at the larger value $I_1$, the ratio
$f_1/f_2$ increases with $\theta$ between $I_2$ and $I_1$, and the condition
$f_1/f_2=\kappa-1>1$ is met at a larger threshold than the condition $f_1=f_2$.
For Gaussian distributions with equal variance $\sigma^2$, for example, we have that
\begin{align}
\log\frac{f_1(\theta)}{f_2(\theta)}
=
\frac{I_1-I_2}{\sigma^2}
\left(
\theta-\frac{I_1+I_2}{2}
\right),
\qquad
\theta^\star
=
\frac{I_1+I_2}{2}
+
\frac{\sigma^2\log(\kappa-1)}{I_1-I_2}.
\label{eq:optimal-threshold-gaussian-sm}
\end{align}
The optimal threshold therefore lies above the midpoint between $I_2$ and $I_1$
by an amount that grows with the branching factor. Because pairs at distance
two outnumber true edges, a slightly higher threshold will remove many more false
positives than the number of false negatives it allows, which causes exact recovery to favour
the elimination of false positives.

\end{document}